\documentclass[12pt]{article}
\usepackage{graphicx} 
\usepackage[textwidth=12em,textsize=small]{todonotes}
\usepackage[utf8]{inputenc}
\usepackage{mathbbol}
\usepackage{bm}
\usepackage{url}
\usepackage{amsmath}
\usepackage{natbib}
\usepackage[utf8]{inputenc}
\usepackage{xcolor}
\usepackage{graphicx}
\usepackage{enumerate}
\usepackage{amsthm}
\usepackage{amsmath}
\usepackage{amssymb}
\usepackage{marginnote}
\usepackage{mathtools}
\usepackage{float}

\usepackage{booktabs} 
\usepackage{changepage}
\usepackage{color}
\usepackage{setspace}
\usepackage{lscape}
\usepackage{algorithm}
\usepackage{algpseudocode}

\usepackage[top=0.7in, bottom=0.7in, left=1in, right=1in]{geometry}

\usepackage{tikz}
\usetikzlibrary{positioning, arrows.meta}
\usepackage{xcolor}
\definecolor{airforceblue}{rgb}{0.36, 0.54, 0.66}
\usepackage{bbm}
\usepackage{multirow}

\begin{document}
\begin{center}
{\Large Forecasting Healthcare Utilization by Integrating Wastewater and Hospitalization Surveillance Data
}\\ \ \\

Christian O. Bernal Zelaya$^1$,
Athanasios G. Bakis$^1$,
Isaac H. Goldstein$^2$,
Lauren A. White$^3$,
H\'ector M. S\'anchez C.$^3$,
Mugdha Thakur$^3$,
Tom\'as M. Le\'on$^3$,
Volodymyr M. Minin$^{1,*}$\\
$^1$Department of Statistics, University of California, Irvine \\[2pt]
$^2$Department of Statistics, Stanford University \\[2pt]
$^3$California Department of Public Health, Center for Infectious Diseases \\[2pt]
{\footnotesize*Corresponding author: Volodymyr M. Minin (vminin@uci.edu)}\\
\end{center}
\begin{abstract}{
    Forecasting the number of hospitalizations caused by respiratory virus infections is important for managing limited healthcare resources during transmission surges of pathogens such as influenza virus, respiratory syncytial virus, and SARS-CoV-2. 
    Various statistical methods have been used for this task: time series models, machine learning methods, and Bayesian semi-mechanistic models.  
    These methods usually use clinical testing data that is prone to sampling biases and hard-to-estimate changes in the reporting rates.  
    Wastewater pathogen surveillance offers a complementary, albeit noisier, assessment of pathogen transmission dynamics. 
    However, this data source has not been extensively tested in the context of Bayesian semi-mechanistic forecasting.  
    In this work, we develop a Bayesian semi-mechanistic model that integrates wastewater surveillance and hospitalization data to produce probabilistic forecasts of hospital demand.  
    As a bonus, the model also infers the effective reproduction number ($R_{eff}(t)$).  
    The methods we develop employ both compartmental-based processes to describe  latent transmission dynamics and Bayesian nonparametrics to infer time-varying quantities: $R_{eff}(t)$ and hospitalization probability.  
    We validate the $R_{eff}(t)$ inference using a simulation study.  
    We apply our model to both incidence and prevalence COVID-19 hospitalization data from three representative California counties, retrospectively compare performance of our new forecasting method against the state-of-the-art, and show that our new method is competitive with the state-of-the-art approaches and improves ensemble forecasts in many cases.
}
\end{abstract}

\section{Introduction}
\label{s:intro}
Accurate forecasting of hospitalizations caused by an infectious disease is critical for public health response and resource allocation \citep{polonsky2019outbreak}.
During the COVID-19 pandemic, short-term forecasts of hospitalizations and deaths supported situational awareness and resource allocation planning at national, regional, and state levels \citep{cramer2022evaluation}.  
Most forecasting methods rely on clinical surveillance data: reported cases, hospitalizations, and mortality. 
Reported cases --- positive tests of pathogen presence --- are leading indicators of hospitalizations because testing usually takes place prior to hospitalization, making it ideal for forecasting purposes. 
However, case data suffers from underreporting, sampling biases, and variability across time due to changes in testing procedures, particularly during times of rapid transmission \citep{beesley2022addressing}.  
Wastewater pathogen surveillance has recently gained popularity as an alternative data source, providing a population-level signal of pathogen concentrations that is complementary to traditional testing or clinical reporting data streams \citep{chen2024wastewater}. 
By capturing viral shedding from infected individuals, wastewater pathogen surveillance can provide early indicators of transmission and has been used to infer transmission trends in real time \citep{goldstein2024semiparametric,huisman2022wastewater}.  
Wastewater viral RNA trends can provide several days to weeks of early warning relative to cases and healthcare visits \citep{karthikeyan2022wastewater, shah2022wastewater}.  
However, we should note that this may not be true for all pathogens and demographic groups \citep{burnor2026correlations}.
In this paper, we develop a Bayesian semi-mechanistic model that integrates both wastewater and hospitalization surveillance data to forecast hospitalizations and infer epidemiological quantities of interest, such as the effective reproduction number, defined as the average number of secondary infections produced by a single infective, and hospitalization probability, defined as the fraction of infected individuals who require hospitalization.
Keeping the hospitalization probability time varying also guards us against a potential model misspecification caused by changes in hospitalization reporting practices over time.
\par

While many models for infectious disease forecasting have shown strong performance, it is crucial to recognize that no single method fully captures the complex dynamics of disease spread.  
Instead, forecast ensembles incorporate a diverse range of methodologies such as mechanistic, semi-mechanistic, and phenomenological approaches, each contributing unique strengths and perspectives to the ensemble forecast \citep{mathis2024evaluation, cramer2022evaluation}.
Mechanistic and semi-mechanistic models---including compartmental-based, renewal equation-based, and agent-based models---explicitly represent the underlying biological processes of disease transmission \citep{gibson2023real, venkatramanan2018using}. 
Phenomenological models---autoregressive time-series, neural networks, and other non-parametric methods---use historical data, and occasionally seasonality or lagging covariates, to identify local trends and extrapolate them into the future \citep{ray2017infectious,sesti2021integrating}.
Diversity in data sources is also helpful for ensemble forecasting, and the integration of wastewater surveillance contributes to this diversity. 
\par

Wastewater virus surveillance relies on detection of viral RNA, shed in feces by infected individuals, at wastewater treatment plants using quantitative Polymerase Chain Reaction (qPCR) and other related techniques to detect and quantify specific genetic material in a sample \citep{song2021detection}.
Wastewater can capture infections early, before testing, case reporting, or hospitalizations, due to shedding of pathogen genomes before symptom onset \citep{hoffmann2023faecal}.  
As an added benefit, contribution to wastewater happens regardless of health seeking behaviors.  
However, the temporal relationship between wastewater and clinical surveillance depends on the pathogen, population, and clinical indicator being considered \citep{burnor2026correlations}.  
Even in cases where wastewater does not consistently precede clinical indicators it remains a valuable complementary surveillance stream because of its population-level nature and independence from healthcare-seeking behavior.  
Researchers have only begun to explore the use of wastewater surveillance for forecasting of clinical outcomes.
A team from the United States Centers for Disease Control and Prevention (CDC) Center for Forecasting and Outbreak Analytics (CFA) recently developed a Bayesian semi-mechanistic model for forecasting hospitalizations using both wastewater and hospitalization data, implemented in an \texttt{R} package \texttt{wwinference} \citep{johnson2026bayesian}.
As wastewater surveillance becomes more widespread, there is a need for the development and refinement of forecasting methods that integrate wastewater surveillance with clinical surveillance.
\par

Our framework builds upon the nowcasting model of \citet{goldstein2024semiparametric}, which used ordinary differential equations (ODEs) coupled with Bayesian non-parametric techniques to flexibly infer the effective reproduction number from wastewater surveillance data.  
Similar Bayesian semi-mechanistic models have been shown to be competitive with other time-series methods in forecasting outcomes of pathogen transmission \citep{gibson2023real}.  
A key advantage of the method of \citet{goldstein2024semiparametric}, which we retain in our model, is that it bypasses the need to explicitly model the number of susceptible individuals by non-parametrically estimating the rate of new infections over time.  
Susceptible individuals are often difficult to estimate in real time, due to waning immunity, vaccination, and the emergence of immune escape variants.
We non-parametric techniques to model the complex, and time-varying, relationship between infected and hospitalized individuals.\par

We conduct several analyses to demonstrate the effectiveness of our new methodology in both inference of the effective reproduction number and forecasting hospitalizations.
Since the effective reproduction number is unobserved, we conduct a simulation study to assess our model's ability to recover the truth.
In a case study of COVID-19 hospitalization prevalence (total census counts of hospitalized patients) and incidence (new hospital admissions) in three California counties (Orange, San Diego, and San Francisco), we conduct a retrospective ``real-time" forecasting analysis to assess how well our model would have performed in an actual real-time setting.
We compare our model's forecasting ability to several baseline models used in the California Department of Public Health's (CDPH) California Communicable diseases Assessment Tool (CalCAT): autoregressive integrated moving average (ARIMA), exponential smoothing, and neural network autoregressive models \citep{thakur2025keeping, hyndman2018forecasting}.  
We also include several ARIMA with exogenous inputs (ARIMAX) models that use lagged wastewater as predictors.  
We create forecasting ensembles to assess the ability of our new model and other competing methods that use wastewater data to improve ensemble forecasts.  
For our analysis of hospitalization incidence, we additionally compare our model to the CDC's \texttt{wwinference} package.  
Finally, we show that, because of our non-parametric approach, our model can adapt to undocumented changes in mandatory hospitalization reporting policies.
\par

\section{Methods}
\label{s:methods}
\subsection{Data}
\label{ss:data}
We start with two time series: pathogen genome concentrations in wastewater and hospitalization counts. 
We assume that wastewater pathogen RNA concentrations, denoted by $\mathbf{W}=(W_{t_1},...,W_{t_m})$, are averaged across multiple treatment plants that serve the population of interest (e.g., a US county). 
These averages could be unweighted or weighted by the population size to upscale less volatile observations from treatment plants that serve large populations.
Hospitalization counts are aggregated across hospitals that serve approximately the same population as the wastewater treatment plants.
These counts represent either prevalence (census hospitalization counts at time points $\tau_1, \dots, \tau_n$), denoted by $\mathbf{Z}=(Z_{\tau_1},...,Z_{\tau_n})$, or incidence (new hospital admissions), denoted by $\tilde{\mathbf{Z}} = (\tilde{Z}_{\tau_{1}},...,\tilde{Z}_{\tau_n})$, where $\tilde{Z}_{\tau_i}$ is the number of new hospital admissions during a period that ends at time point $\tau_i$.
Integers $m$ and $n$ are the numbers of observations in the wastewater and hospitalization time series respectively.
We allow situations where $m \neq n$ to account for the possibility for the two time series to have different lengths.  
Time can be measured in any units: days, weeks, etc.  
Note that observed times in $\mathbf{W}$ and $\mathbf{Z}$ (or $\tilde{\mathbf{Z}}$) may not coincide, so we allow discrepancies between the time points of the two series.  
For example, wastewater samples may be collected three times a week, while hospitalization data may be reported daily or weekly.
Our primary objective is to forecast using the last available observations from either the wastewater or hospitalization time series, with a secondary goal of inferring latent pathogen transmission dynamics.\par

\subsection{Latent pathogen transmission dynamics}
\label{ss:ode}
\begin{figure}
    \centering
    \begin{tikzpicture}[auto, node distance=1.5cm and 4cm, on grid, semithick,
                    state/.style={circle, top color=white, bottom color=airforceblue!20, draw=airforceblue, text=black, minimum width=1cm}]
        \node (S) {};
        \node[state] (E) [right=of S] {E};
        \node[state] (I) [right=of E] {I};
        \node[state] (H) [below right=of I] {H};
        \node[state] (R) [above right=of I] {R};
        \path[-{Triangle[length=3mm,width=3mm]}, shorten >=1mm, shorten <=1mm] (S) edge node[midway] {$\alpha(t)$} (E);
        \path[-{Triangle[length=3mm,width=3mm]}, shorten >=1mm, shorten <=1mm](E) edge node[midway] {$\gamma$} (I);
        \path[-{Triangle[length=3mm,width=3mm]}, shorten >=1mm, shorten <=1mm] (I) edge node[midway] {$\nu\cdot(1-\omega(t))$} (R);
        \path[-{Triangle[length=3mm,width=3mm]}, shorten >=1mm, shorten <=1mm] (I) edge node[midway] {$\nu\cdot\omega(t)$} (H);
        \path[-{Triangle[length=3mm,width=3mm]}, shorten >=1mm, shorten <=1mm] (H) edge node[midway] {$\epsilon$} (R);
    \end{tikzpicture}
    \caption{Diagram of the EIHR compartmental model. The compartments are Exposed (E), Infectious (I), Hospitalized (H), and Recovered (R). Time-varying parameter $\alpha(t)$ is the transmission rate per-infectious-individual, such that $\alpha(t) I$ is the total exposure flow.  The time-varying parameter $\omega(t)$ probability of hospitalization; $1/\gamma$, $1/\nu$, and $1/\epsilon$ represent the average duration of latent, infectious, and hospitalization periods, respectively.}
    \label{f:EIHRvis}
\end{figure}
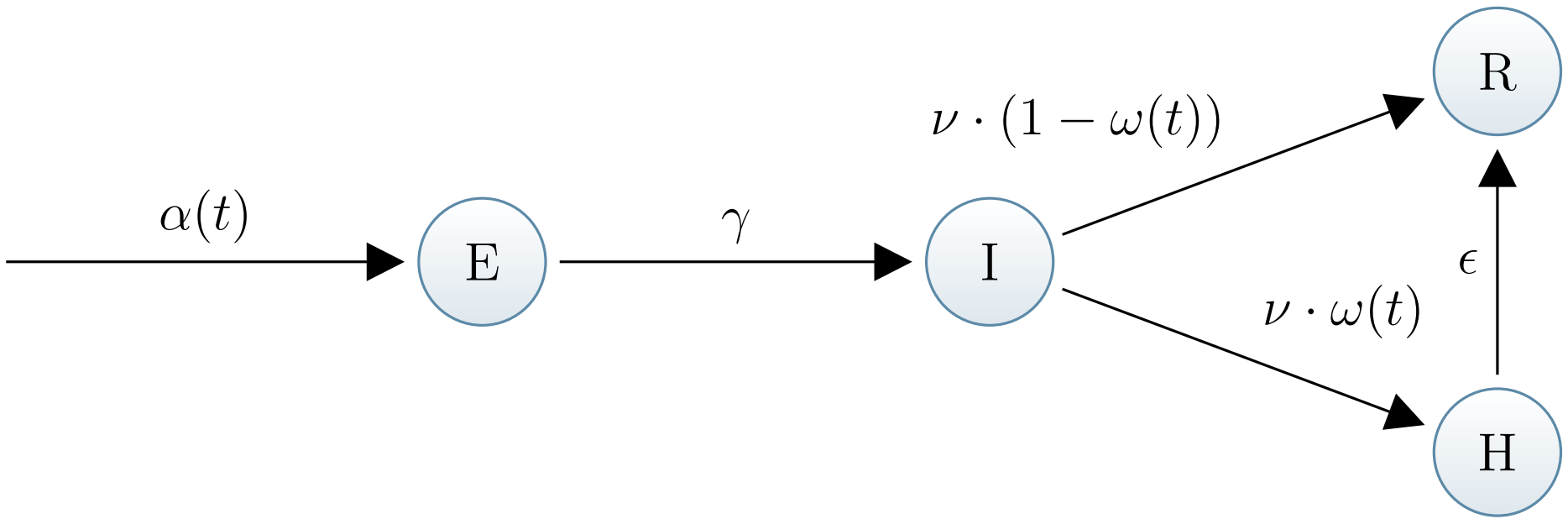

We model pathogen transmission dynamics using a system of ODEs inspired by \citet{goldstein2024semiparametric}, which is a variation of the classic SIR compartmental system of ODEs developed by \citet{kermack1927contribution}.  
We use the EIHR (E - Exposed, I - Infectious, H - Hospitalized, R - Recovered) ODE system to estimate latent parameters, such as the expected number of infected individuals (latent infections) and the expected hospitalization counts (latent hospitalizations), visualized in Figure \ref{f:EIHRvis}.  
Our ODE system will be connected to the observation model for hospitalizations to be introduced in Section \ref{ss:surveillance} to account for the fact that observed hospitalization data may not perfectly reflect the underlying process due to missing data or mistakes in reporting.  
The system of ODEs is described by the following equations: 
\begin{equation}
    \begin{aligned}
        \frac{dE}{dt} &= \alpha(t) I - \gamma E; & \frac{dI}{dt} &= \gamma E - \nu I; & \frac{dH}{dt} &= \nu\omega(t) I - \epsilon H;\\
        \frac{dR}{dt} &= \nu(1 - \omega(t)) I + \epsilon H; & \frac{dN_{IH}}{dt} &= \nu\omega(t)I.
    \end{aligned}
    \label{eq:EIHR}
\end{equation}
The Recovered compartment is not numerically tracked in the ODE solver due to its absorbing nature, but we include its equation for completeness.  
The cumulative number of individuals hospitalized is denoted by $N_{IH}$, which serves as the basis for modeling hospitalization incidence (number of new admissions over time).\par

We define the time-varying per-infectious-individual transmission rate $\alpha(t)$ and hospitalization probability $\omega(t)$ as piecewise constant functions over a regularly spaced grid in time.  
Specifically, the time axis is partitioned into $s_{\alpha}$ and $s_{\omega}$ consecutive intervals of equal length, and each parameter is assigned a constant value within each interval: 
$\alpha(t) = \sum_{k=1}^{s_{\alpha}} \alpha_k \times \mathbbm{1}[t \in (t_{k-1}^{\alpha}, t_k^{\alpha}]], \quad \omega(t) = \sum_{j=1}^{s_{\omega}} \omega_j \times \mathbbm{1}[t \in (t_{j-1}^{\omega}, t_j^{\omega}]]$,
where $\mathbbm{1}[\cdot]$ denotes the indicator function.
Thus, for each interval $(t_{k-1}^{\alpha}, t_k^{\alpha}]$ and $(t_{j-1}^{\omega}, t_j^{\omega}]$, the parameters take fixed values $\alpha_k$ and $\omega_j$, which may change across intervals to capture temporal variation.
Typically, the intervals are chosen to be one week long, so $k$, or $j$, represents the week number, and $s_{\alpha}$ and $s_{\omega}$ are the total number of weeks in the time series for $\alpha(t)$ and $\omega(t)$, respectively.
The parameters $1/\gamma$, $1/\nu$, and $1/\epsilon$ represent the average duration of latent, infectious, and hospitalization periods, respectively \citep{blackwood2018introduction}.  
Notice that if we replace $\alpha(t)$ in our ODE system with $\beta(t)S$, where $\beta(t)$ is a time varying per capita transmission rate and $S$ is the number of susceptibles, then our model becomes a standard SEIHR model, in which the effective reproduction number would be $R_{eff}(t) = \beta(t)S/\nu$.
Since we are not considering inferring $\beta(t)$ and $S$ separately, instead defining the compound parameter $\alpha(t) = \beta(t) S$, the effective reproduction number in our EIHR model becomes $R_{eff}(t) = \alpha(t)/\nu$.
This gives us the piecewise form $R_{eff}(t) = \sum_{k=1}^{s_{\alpha}} R_k \times \mathbbm{1}[t \in (t_{k-1}^{\alpha}, t_k^{\alpha}]]$, where $R_k = \alpha_k / \nu$ represents the effective reproduction number in interval $k$.\par
The ODE solution requires initial conditions: $E_0, I_0, H_0$. 
We define the ODE solution vector at time t as $\textbf{X}(t,\mathbf{\Theta},\textbf{R},\boldsymbol{\omega}) =(E(t,\mathbf{\Theta},\textbf{R},\boldsymbol{\omega}), I(t,\mathbf{\Theta},\textbf{R},\boldsymbol{\omega}), H(t,\mathbf{\Theta},\textbf{R},\boldsymbol{\omega}), N_{IH}(t,\mathbf{\Theta}, \textbf{R}, \boldsymbol{\omega}))$, where $\mathbf{\Theta} = (\gamma, \nu, \epsilon, E_0, I_0, H_0)$ represents the ODE parameters and initial conditions, the vector of effective reproduction numbers is denoted by $\textbf{R} = (R_1,...,R_{s_{\alpha}})$, and $\boldsymbol{\omega} = (\omega_1,..., \omega_{s_{\omega}})$ is the hospitalization probability vector. Initial value for $N_{IH}$ is set to zero.  
We now proceed to connect the ODE compartmental model to pathogen surveillance data.\par

\subsection{Surveillance models}
\label{ss:surveillance}
For our wastewater surveillance model, we use the following normal distribution for the log of the wastewater concentration: $\log W_{t_i}|\mathbf{\Theta},\textbf{R},\boldsymbol{\omega},\rho,\sigma_{ww} \sim \text{Normal}(\log I(t_i,\mathbf{\Theta},\textbf{R},\boldsymbol{\omega}) + \log\rho, \sigma_{ww}^2)$,
where the sum $\log I(t_i,\mathbf{\Theta},\textbf{R},\boldsymbol{\omega}) + \log\rho$ represents the mean of the normal distribution, $I(t_i,\mathbf{\Theta},\textbf{R},\boldsymbol{\omega})$ is the number of infectious individuals at time $t_i$, and $\rho$ is the average detected contribution to the concentration of pathogen genetic material by one infected individual.  
Parameter $\sigma_{ww}$ represents the standard deviation of the normal distribution.  
We have $m$ observations of wastewater data, so the joint likelihood of the wastewater data is: $P(\log \textbf{W}|\mathbf{\Theta},\textbf{R},\boldsymbol{\omega},\rho,\sigma_{ww}) = \prod_{i = 1}^{m}P(\log W_{t_i}|\mathbf{\Theta},\textbf{R},\boldsymbol{\omega},\rho,\sigma_{ww})$, where we assume independence of wastewater samples conditional on the ODE trajectories and other model parameters.\par  

To model hospitalization prevalence, or total census counts, we use a negative binomial distribution, to account for overdispersion often present in clinical data, $Z_{\tau_j}|\mathbf{\Theta},\textbf{R},\boldsymbol{\omega},\psi \sim \text{Negative-Binomial}(H(\tau_j,\mathbf{\Theta},\textbf{R},\boldsymbol{\omega}), \psi)$, where $H(\tau_j,\mathbf{\Theta},\textbf{R},\boldsymbol{\omega})$ represents the mean of our negative binomial at time $\tau_j$.  
Parameter $1/\psi$ is the overdispersion of the negative binomial, $\psi$ being the size parameter.  
Specifically, if $H(\tau_j,\mathbf{\Theta},\textbf{R},\boldsymbol{\omega}) = \mu$, then the variance of $Z_{\tau_j}$ is $\mu + \mu^2/\psi$, allowing for relaxation of the Poisson assumption of equal mean and variance.
We have $n$ observations of hospitalizations, so the joint likelihood of the hospitalization data is: $P(\textbf{Z}|\mathbf{\Theta},\textbf{R},\boldsymbol{\omega},\psi) = \prod_{j = 1}^{n}P(Z_{\tau_j}|\mathbf{\Theta},\textbf{R},\boldsymbol{\omega},\psi)$, where again, we assume conditional independence across time.\par

In the case where we instead have hospitalization incidence, or new admissions, we form new hospital admissions in the interval $(\tau_{j-1},\tau_j]$ as $\Delta N_{IH}(\tau_j,\mathbf{\Theta}, \textbf{R}, \boldsymbol{\omega}) = N_{IH}(\tau_j,\mathbf{\Theta}, \textbf{R}, \boldsymbol{\omega}) - N_{IH}(\tau_{j-1},\mathbf{\Theta}, \textbf{R}, \boldsymbol{\omega})$.  
We proceed to define this surveillance model as\\
$\tilde{Z}_{\tau_j} | \mathbf{\Theta}, \textbf{R}, \boldsymbol{\omega}, \psi \sim \text{Negative-Binomial}(\Delta N_{IH}(\tau_j, \mathbf{\Theta}, \textbf{R}, \boldsymbol{\omega}), \psi)$.
The joint likelihood of the incidence hospitalization data is: $P(\tilde{\textbf{Z}}|\mathbf{\Theta},\textbf{R},\boldsymbol{\omega},\psi) = \prod_{j = 1}^{n}P(\tilde{Z}_{\tau_j}|\mathbf{\Theta},\textbf{R},\boldsymbol{\omega},\psi)$.\par

\subsection{Priors}
\label{ss:prior}
We assume that the ODE parameters are \textit{a priori} independent. For each parameter $\theta \in \mathbf{\Theta}$ required to solve the ODE, we assume $\log\theta \sim \text{Normal}(\log\mu_\theta, \sigma_\theta^2)$, where $\mu_\theta$ and $\sigma_\theta$ are set to reflect prior knowledge of the pathogen of interest \citep{goldstein2024semiparametric,bayer2024semi}.  
For our main parameter of interest $\mathbf{R}$, we define a Gaussian random walk prior on the log scale.  
Let $\tilde{R}_k = \log R_k$ for $k = 1, \dots, s_{\alpha}$. We specify the prior as $\tilde{R}_1 \sim \text{Normal}(\log \mu_{R_1}, \sigma_{R_1}^2), \quad \sigma_{Rt} \sim \text{Log-Normal}(\mu_{\sigma_{Rt}}, \sigma_{\sigma_{Rt}}^2), \quad \tilde{R}_k \mid \tilde{R}_{k-1}, \sigma_{Rt} \sim \text{Normal}(\tilde{R}_{k-1}, \sigma_{Rt}^2)$, where $\sigma_{R_1}$ is the standard deviation of the initial $\tilde{R}_1$ and $\sigma_{Rt}$ is the standard deviation of the random walk.  
Using properties of the random walk, we have $\text{Var}[\tilde{R}_{s_{\alpha}} | \tilde{R}_1, \sigma_{Rt}] = (s_{\alpha}-1)\sigma^2_{Rt}$. 
Since $\tilde{R}_{s_{\alpha}}$ has the largest prior variance among the components of the random vector $\tilde{\mathbf{R}}$, controlling this variance from above allows us to control prior variance of all components of $\tilde{\mathbf{R}}$. 
In practice, we choose a prior for $\sigma_{Rt}$, denoted $P(\sigma_{Rt})$, to keep $\text{Var}[\tilde{R}_{s_{\alpha}} | \tilde{R}_1, \sigma_{Rt}]$, and $R_{eff}(s_{\alpha})$ as a result, in a reasonable range (e.g., $R_{eff}(s_{\alpha}) < 10.0$ with probability 0.95).
The resulting joint density can be written explicitly as $P(\tilde{\mathbf{R}} \mid \sigma_{Rt}) = P(\tilde{R}_1) \prod_{k=2}^{s_{\alpha}} P(\tilde{R}_k \mid \tilde{R}_{k-1}, \sigma_{Rt})$, where each term corresponds to specified Gaussian density priors.  
The original scale can be recovered as $R_k = \exp(\tilde{R}_k)$ for $k = 1, \dots, s_{\alpha}$.  
The hyperparameters $\mu_{R_1}$ and $\sigma_{R_1}$ are constants chosen based on prior knowledge of the pathogen of interest \citep{goldstein2024semiparametric}.  \par
Similarly, for the hospitalization probability vector $\boldsymbol{\omega}$, we define a Gaussian random walk on the logit scale.  
Let $\tilde{\omega}_k = \log \left[\omega_k/(1 - \omega_k)\right]$ for $k = 1, \dots, s_{\omega}$, and specify the same type of Gaussian random walk prior as for $\tilde{R}_k$, but with its own set of hyperparameters $\mu_{\omega_1}$, $\sigma_{\omega_1}$, and $\sigma_{\omega}$.  
The prior on $\sigma_{\omega}$, $P(\sigma_{\omega})$, is chosen to reflect reasonable variability in the hospitalization probability over time.
The joint density is specified similarly to $\tilde{\mathbf{R}}$'s joint density, with $\omega_k = \text{expit}(\tilde{\omega}_k)$ on the original scale.  
The hyperparameters $\mu_{\omega_1}$ and $\sigma_{\omega_1}$ are constants chosen based on prior knowledge of the pathogen of interest \citep{bayer2024semi}.
\par
For the surveillance parameters, we use Log-Normal distributions. 
The means and standard deviations of $\rho$ are based on prior literature \citep{goldstein2024semiparametric}.  
Priors for the parameters $\sigma_{ww}$ and $\psi$ are difficult to specify since these highly dataset-dependent  parameters quantify observation noise in wastewater and hospitalization data.  
To inform these priors, we use the procedure proposed by \citet{goldstein2024semiparametric}: during a prespecified tuning period we fit separately a negative binomial B-Spline model to hospitalization data and a Gaussian B-Spline model to wastewater data.  
Posterior mean and variances of the log-transformed standard deviation and size parameter from the prespecified tuning period are used to define the priors for $\sigma_{ww}$ and $\psi$, respectively, see Supplementary Material Section \ref{appx:splineproc}.    
The priors for $\rho$, $\sigma_{ww}$, and $\psi$ are denoted by $P(\rho)$, $P(\sigma_{ww})$, and $P(\psi)$, respectively.
\par

\subsection{Posterior Inference and Forecasting}
\label{ss:posterior}
\subsubsection{EIHR-h-ww}
For the model that incorporates hospitalization prevalence and wastewater data, the posterior is $P(\mathbf{\Theta},\tilde{\textbf{R}},\tilde{\boldsymbol{\omega}},\sigma_{Rt},\sigma_{{\omega}},\rho,\sigma_{ww},\psi \mid \log \textbf{W},\textbf{Z}) \propto P(\log \textbf{W} \mid \mathbf{\Theta},\tilde{\textbf{R}},\tilde{\boldsymbol{\omega}},\rho,\sigma_{ww}) \times P(\textbf{Z} \mid \mathbf{\Theta},\tilde{\textbf{R}},\tilde{\boldsymbol{\omega}},\psi) \times P(\mathbf{\Theta}) \times P(\tilde{\textbf{R}} \mid \sigma_{Rt}) \times P(\tilde{\boldsymbol{\omega}} \mid \sigma_{{\omega}}) \times P(\sigma_{Rt}) \times P(\sigma_{{\omega}}) \times P(\rho) \times P(\sigma_{ww}) \times P(\psi)$.

\subsubsection{EIHR-h}
For the model that incorporates only hospitalization prevalence data, the posterior is\\
$P(\mathbf{\Theta},\tilde{\textbf{R}}, \sigma_{Rt},\omega, \psi \mid \textbf{Z}) \propto P(\textbf{Z} \mid \mathbf{\Theta},\tilde{\textbf{R}},\omega,\psi) \times P(\mathbf{\Theta})\times P(\tilde{\textbf{R}} \mid \sigma_{Rt}) \times P(\sigma_{Rt}) \times P(\omega) \times P(\psi)$.
We assume a constant hospitalization probability, $\omega$, with prior $\text{logit~} \omega \sim P(\omega) = \text{Normal}(\text{logit~} \mu_\omega, \sigma_\omega^2)$. 
Without additional data, a time-varying $\omega$ is not identifiable.

\subsubsection{EIHR-h-inc-ww}
For the model informed by  hospitalization incidence and wastewater data, the posterior is $P(\mathbf{\Theta},\tilde{\textbf{R}},\tilde{\boldsymbol{\omega}},\sigma_{Rt},\sigma_{{\omega}},\rho,\sigma_{ww},\psi \mid \log \textbf{W},\tilde{\textbf{Z}}) \propto P(\log \textbf{W} \mid \mathbf{\Theta},\tilde{\textbf{R}},\tilde{\boldsymbol{\omega}},\rho,\sigma_{ww}) \times P(\tilde{\textbf{Z}} \mid \mathbf{\Theta},\tilde{\textbf{R}},\tilde{\boldsymbol{\omega}},\psi) \times P(\mathbf{\Theta}) \times P(\tilde{\textbf{R}} \mid \sigma_{Rt})  \times P(\tilde{\boldsymbol{\omega}} \mid  \sigma_{{\omega}}) \times P(\sigma_{Rt}) \times P(\sigma_{{\omega}}) \times P(\rho) \times P(\sigma_{ww}) \times P(\psi)$.

\subsubsection{EIHR-h-inc}
Additionally, for the model informed by hospitalization incidence alone, the posterior is $P(\mathbf{\Theta},\tilde{\textbf{R}},\sigma_{Rt},\omega,\psi \mid \tilde{\textbf{Z}}) \propto P(\tilde{\textbf{Z}} \mid \mathbf{\Theta},\tilde{\textbf{R}},\omega,\psi) \times P(\mathbf{\Theta}) \times P(\tilde{\textbf{R}} \mid \sigma_{Rt})  \times P(\sigma_{Rt}) \times P(\omega) \times P(\psi)$.  
Again, we assume a constant hospitalization probability, $\omega$, with prior $P(\omega)$ that assumes $\text{logit~} \omega \sim \text{Normal}(\text{logit~} \mu_\omega, \sigma_\omega^2)$.

\subsubsection{Forecasting}
To generate hospitalization prevalence and incidence probabilistic $f$-step-ahead forecasts, we draw samples from the following conditional distributions:
$$
P(\textbf{Z}_{\max\{\tau_{n+1}, t_{m+1}\}:\max\{\tau_{n+1}, t_{m+1}\}+f}| \textbf{Z}_{\tau_{1}:\tau_{n}}, \textbf{W}_{t_{1}:t_{m}}, \tilde{\textbf{R}}_{s_{\alpha}+1:s_{\alpha}+f} = \tilde{R}_{s_{\alpha}}, \tilde{\boldsymbol{\omega}}_{s_{\omega}+1:s_{\omega}+f} = \tilde{\omega}_{s_{\omega}}).
$$
For incidence, $\tilde{\textbf{Z}}$ is used instead of $\textbf{Z}$ and $\textbf{W}_{t_1:t_{m}}$ is removed in hospitalization only models.  
Notice that we keep $R(t)$ and $\omega(t)$ constant during the forecasting window. 
As a result, strictly speaking, we are not using the regular posterior predictive distribution of unobserved hospitalizations but rather a modified version of it.

\subsubsection{Implementation}
\label{ss:implementation}
We approximate the posteriors above using the No-U-Turn sampler, implemented in \texttt{Julia}'s \texttt{Turing} package \citep{hoffman2014no, turinglang, fjelde2025turing}.  
The number of iterations were chosen such that the sampler achieves convergence and provides sufficient effective sample size for all parameters.  
The Supplementary Material, Section \ref{appx:example}, contains MCMC diagnostic plots for the illustrative example in our results.  
Similar MCMC diagnostics were seen for other examples and simulations presented in this work, but are not shown here or in the Supplementary Material for reducing redundancy.
A \texttt{Julia} package is available at \url{https://github.com/cbernalz/ComModeForecasting.jl}.  
All code and public data used are to reproduce the results are available on GitHub at https://github.com/cbernalz/ComModeForecasting-paper-repo.

\section{Results}
\label{s:results}
\subsection{An illustrative example}
\label{ss:example}
\begin{figure}
    \includegraphics[width=\textwidth]{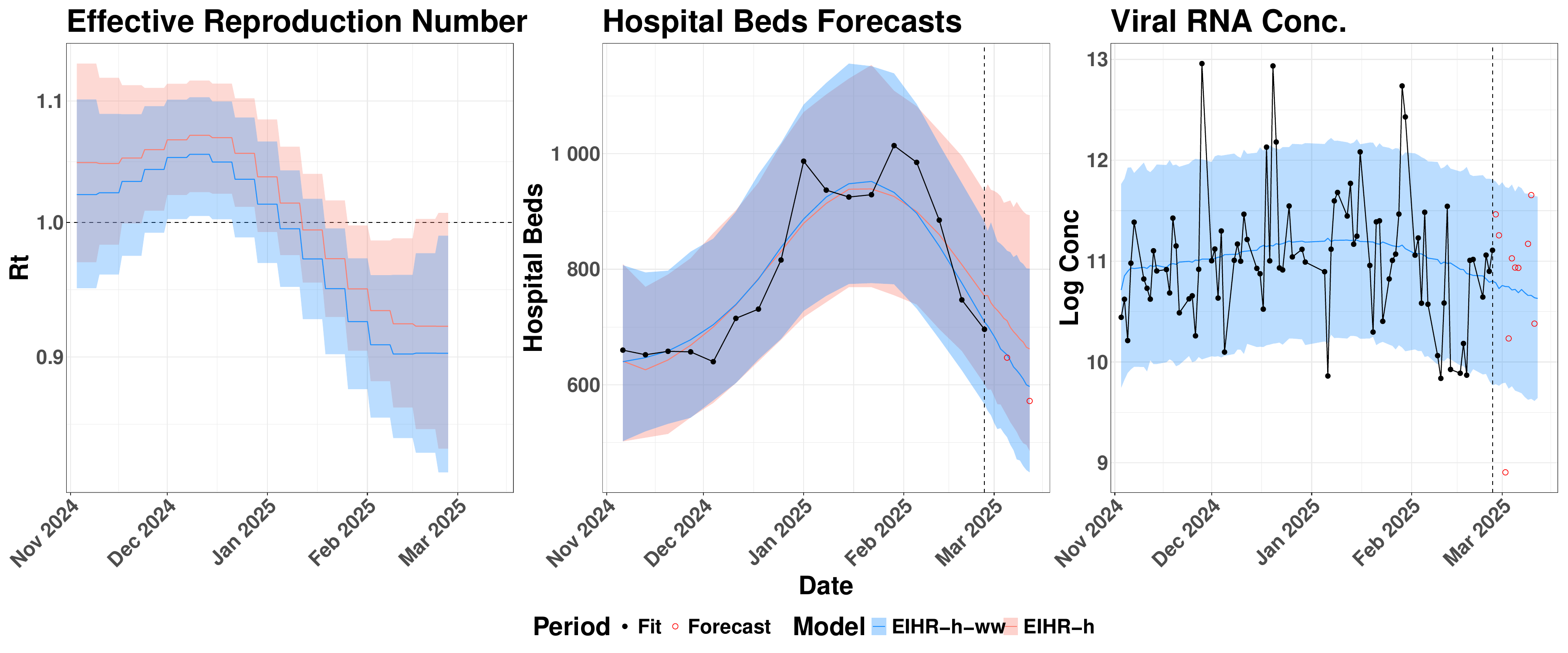}
    \caption{An illustrative example of our models' output using California COVID-19 data.    
    Plots show results from the EIHR-h-ww (blue) and EIHR-h (salmon) models fit to data collected between November 6, 2024 and February 26, 2025, with two-week-ahead forecasts extending to March 12, 2025.  
    Black dots represent observed wastewater and hospitalization data points, with red open circles showing observed data points in the forecasting period.  
    The first plot on the left shows posterior medians (solid lines) and 95\% Bayesian credible intervals (shaded regions) for the effective reproduction number, $R_{\mathrm{eff}}(t)$.  
    The horizontal dashed line at $R_{\mathrm{eff}}(t) = 1$ indicates the epidemic threshold that distinguishes increasing and decreasing transmission.
    Posterior predictive distribution of observed and unobserved/forecasted hospital bed numbers are shown in the middle plot, together with observed hospital bed numbers.  
    Solid lines represent median forecasts, while shaded regions indicate 95\% predictive intervals.  
    Posterior predictive medians (solid blue line) and 95\% intervals (blue shaded area) of log-transformed SARS-CoV-2 wastewater concentrations are shown in the last plot on the right. Observed wastewater log-concentrations are shown in black.}
    \label{fig:ca-showcase-result-fig}
\end{figure}

To demonstrate our model capabilities, consider COVID-19 wastewater and hospitalization prevalence data in California collected between November 6, 2024 and February 26, 2025.  
We fit the EIHR-h-ww and EIHR-h models to this data and then forecast hospitalization using these models two weeks ahead up to March 12, 2025.  
The left plot of Figure \ref{fig:ca-showcase-result-fig} shows inferred effective reproduction number, the middle plot shows the posterior predictive and probabilistic forecasts of hospital beds for both EIHR-h-ww and EIHR-h models, and the right plot shows the posterior predictive distribution of the wastewater surveillance data used in the EIHR-h-ww model.
EIHR-h-ww showed a faster decline in the effective reproduction number and better alignment with the observed hospitalization data compared to the EIHR-h model.
Supplementary Material Section \ref{appx:example} contains additional results for this example.

\vspace{-0.5cm}
\subsection{Simulation study}
\label{ss:simstudy}
To examine our models' abilities to recover the effective reproduction number, we generate synthetic data based on a SEI(7)H(7)R(3)S ODE compartmental model.  
This model allows us to test our methodology under model misspecification, with multiple sequential infectious and hospitalization stages allowing for pathogen genetic material shedding to depend on the time since infection.  
None of our models take into account this shedding mechanism.  
In this simulation framework, individuals move according to transition rates through the following compartments: susceptible (S), exposed (E), seven sequential infectious stages (I1--I7), seven hospitalization stages (H1--H7), and three recovery-related stages (R1, R2, R).      
Recovery stages include loss of viral shedding after individuals leave R2 compartment and an eventual loss of immunity rate, permitting re-entry into the susceptible pool (R$\rightarrow$S transition).  
We include time-varying transmission rate changes to induce changes in the effective reproduction number, which is our main parameter of interest.
With this framework, we can get the effective reproduction number for each simulation using the next-generation matrix method \citep{diekmann2010construction}.
A detailed description of this model, including how observed wastewater concentrations and hospitalizations are generated, is in the Supplementary Material Section \ref{appx:simulation}.\par

\begin{figure}
    \includegraphics[width=\textwidth]{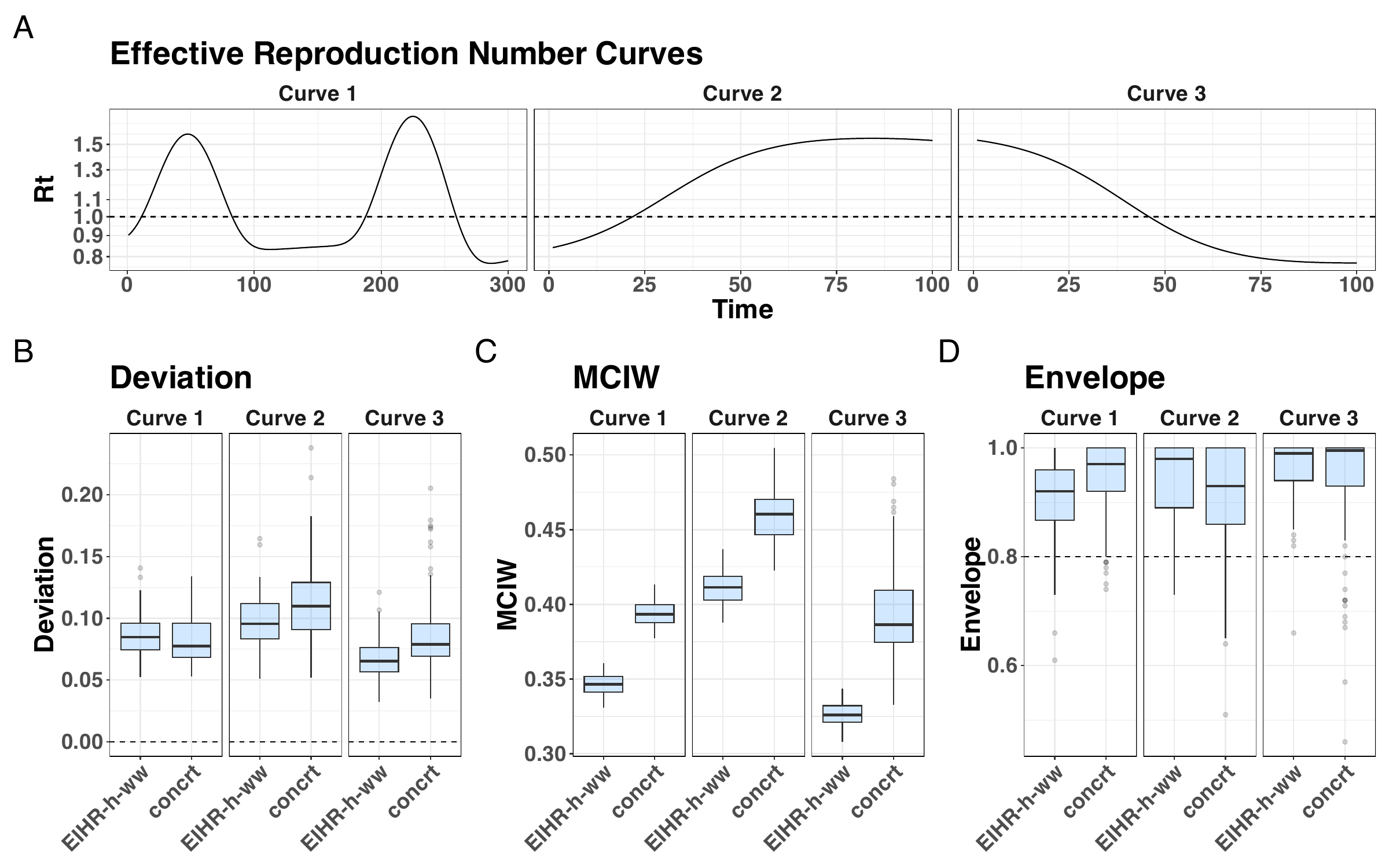}
    \caption{Simulation study evaluating model performance in recovering the effective reproduction numbers under three epidemic scenarios (Curves 1, 2, and 3). 
    Plot A shows the true effective reproduction number trajectories for one illustrative simulation replicate.  
    Plot B shows the box-plots of absolute deviation (Deviation) between estimated and true effective reproduction number values. 
    Plot C shows the box-plots of mean credible interval widths (MCIW).
    Plot D shows the box-plots of the 80\% credible interval coverage (Envelope), defined as the proportion of time points where the true effective reproduction number falls within the 80\% credible intervals.
    In plots B--D, results are shown for each epidemic scenario, indicated by the curve name, and for both the EIHR-h-ww model and the \citet{goldstein2024semiparametric} \texttt{concRt} model, which uses only wastewater data.  
    }
    \label{fig:simulation-main-plot}
\end{figure}
Figure \ref{fig:simulation-main-plot} shows results of our simulation study.  
Plot A shows the chosen effective reproduction number trajectories for one of our simulation replicates.  
Curve 1 was chosen to emulate a multi-wave epidemic scenario, while curves 2 and 3 mimic a simple increase and a decrease of the effective reproduction number respectively.  
We fit all simulated data with our EIHR-h-ww model and \texttt{concRt} model developed by \citet{goldstein2024semiparametric}. 
The latter model uses only the wastewater data to infer the effective reproduction number.
Plot B quantifies the absolute deviation between the posterior median ($\hat{R}_{eff}(t)$) and the true effective reproduction number value ($R_{eff}(t)$), averaged across all $T$ time points: $Deviation = (1/T)\sum_{t=1}^{T}\left|R_{eff}(t) - \hat{R}_{eff}(t)\right|$.
Plot C shows the mean credible interval width (MCIW) --- the average width of the 80\% credible intervals for the effective reproduction number across all time points: $MCIW = (1/T)\sum_{t = 1}^{T} \left(\hat{R}_{eff,0.9}(t) - \hat{R}_{eff,0.1}(t)\right)$, where $\hat{R}_{eff,0.9}(t)$ and $\hat{R}_{eff,0.1}(t)$ are the 90th and 10th percentiles of the posterior distribution of the effective reproduction number at time $t$, respectively.  
Panel D presents the 80\% credible interval coverage, envelope, which measures the proportion of time points where the true effective reproduction number value falls within the 80\% credible interval: $Envelope = (1/T)\sum_{t=1}^{T} \mathbbm{1}\left(\hat{R}_{eff,0.1}(t) \leq R_{eff}(t) \leq \hat{R}_{eff,0.9}(t)\right)$. 
We chose 80\% credible intervals, because they are more stable with respect to Monte Carlo simulation error than their 95\% counterparts.
Both models achieved similar accuracy, with the EIHR-h-ww model showing slightly better accuracy in curves 2 and 3.  
Intervals for the effective reproduction number are generally narrower for the EIHR-h-ww model, indicating better precision.
For both models, the 80\% pointwise posterior credible intervals contained the true effective reproduction number at more than 80\% of the evaluated time points in nearly all simulation replicates.

\subsection{Forecasting of COVID-19 hospitalizations in California}
\label{ss:casestudy}
\begin{figure}
    \includegraphics[width=\textwidth]{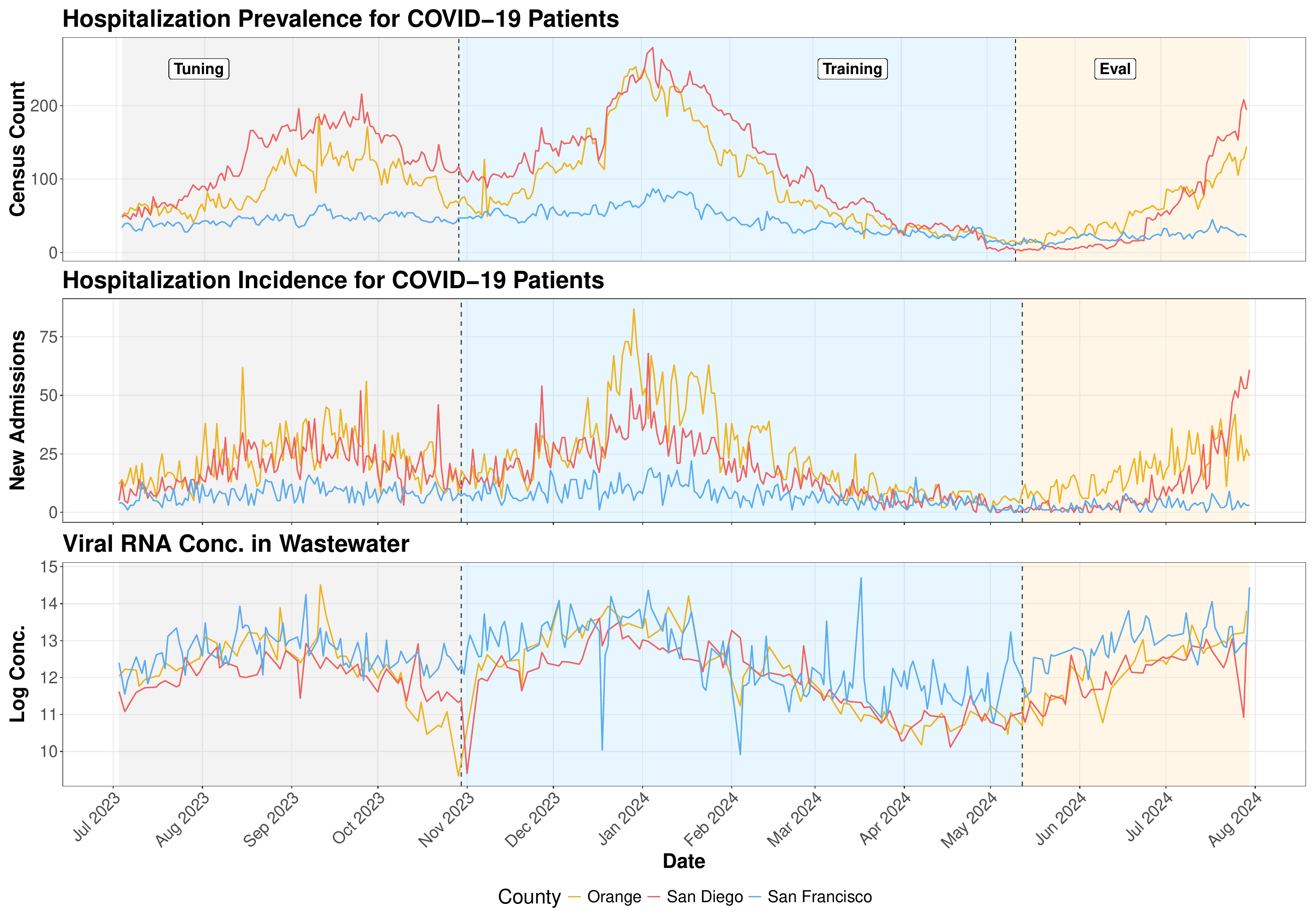}
    \caption{
        Plots of hospitalization and wastewater datasets used for retrospective ``real-time'' forecasting analyses.  
        Panels display the hospitalization and wastewater surveillance data used for evaluating model performance in retrospective ``real-time'' forecasting analysis.
        Hospitalization prevalence data (top), hospitalization incidence data (middle), and wastewater surveillance data (bottom) are shown for three California counties (Orange, San Diego, and San Francisco).
        Vertical dashed lines indicate the tuning, training, and evaluation periods of the analysis.  
    }
    \label{fig:retro-forecast-anal-data-plot}
\end{figure}

In order to validate forecasting performance, we conducted a retrospective ``real-time'' forecasting analysis using real COVID-19 data from the state of California from July 3, 2023 to July 31, 2024, a period where mandatory hospitalization reporting was discontinued.  
See Supplementary Material Subsection \ref{subappx:fullforecastresults-hosp-prev-new-period} for an additional analysis of an additional period, during which this reporting was mandatory.  
We analyzed separately both hospitalization prevalence and incidence data.
We chose to analyze data from three California counties, Orange, San Diego, and San Francisco, because these counties exhibited  different hospitalization dynamics during the COVID-19 surge within the evaluation period (Figure \ref{fig:retro-forecast-anal-data-plot}).  
Hospitalization prevalence data was obtained from the California Open Data Portal \citep{caopendataportal}.  
Hospitalization incidence data was obtained directly from our California Department of Public Health (CDPH) collaborators.  
In both cases, the hospitalization data were paired with unweighted wastewater surveillance data obtained from the California Health and Human Services Open Data Portal \citep{chhsopendataportal}.
Supplementary Material Section \ref{appx:weightunweightedlogww} has a visual comparison of the weighted and unweighted average concentrations for the three counties.\par

Figure \ref{fig:retro-forecast-anal-data-plot} shows the time-series used in both our hospitalization prevalence and incidence analyses.  
Vertical dashed lines and color of shading delineate the three distinct phases of the analysis: the tuning period, the training period, and the evaluation period.  
Using the tuning period data, July 3, 2023 to October 29, 2023, we set prior distributions for the variance and dispersion parameters $\sigma_{ww}$ and $\psi$, as described in Section \ref{ss:prior}.  
These distributions can be seen in the Supplementary Material Section \ref{subappx:tuningperiodexploration}.
We proceeded to train our model during the designated training period, October 30, 2023 to May 11, 2024, and then conducted a retrospective ``real-time'' forecasting analysis within the evaluation period, May 12, 2024 to July 31, 2024. 
For this retrospective ``real-time" forecasting analysis, forecasts were generated using the most recent available data, after which the analysis advanced by one week and the forecasting process was repeated after refitting the model to the updated data.  \par

We compare our proposed models against several standard time-series models used in both public health forecasting and other time-series settings.  
These standard models include ARIMA, a Holt exponential smoothing, neural network autoregression, random walk/persistence, and ARIMAX model with lagged wastewater data as an exogenous covariate, where either one-, two-, or three-week lag was chosen separately for hospitalization prevalence and incidence based on the forecasting performance using the tuning period data. 
More details about these forecasting methods are available in Supplementary Subsection~\ref{subappx:baselinemodels}. 
We generated forecasts for each of these models with hospitalizations being on the natural and log scales.  
We formed the following ensemble forecasts: an ensemble of all baseline hospitalization only models (ARIMA, Holt, and random walk/persistence), an ensemble of the ARIMAX and all baseline hospitalization only models, an ensemble of the EIHR-h-ww model and all baseline hospitalization only models, and an ensemble of all considered models.
The neural network model is not included in the baseline hospitalization only model ensemble because of its poor performance as a standalone forecasting method in both hospitalization prevalence and incidence forecasting.  
For each ensemble, we computed prediction intervals by averaging the quantiles of the predictive intervals of individual forecasts giving equal weight to each model, which is a common approach for ensemble forecasting.  
Performance is evaluated using the weighted interval score (WIS), which is a proper scoring rule for evaluating probabilistic forecasts and scores based on several factors, including precision and calibration while also penalizing for over- and under-prediction, lower values indicating better performance \citep{gneiting2007strictly}. 
We do not compare WIS across different counties because WIS magnitude depends on the magnitude of the forecasting target, so larger counties with higher hospitalization counts will usually have larger WIS values.  
Average relative error and empirical coverage of the 80\% prediction intervals are also reported.

\subsubsection{Forecasting hospitalization prevalence in three California counties}
\begin{figure}
    \includegraphics[width=\textwidth]{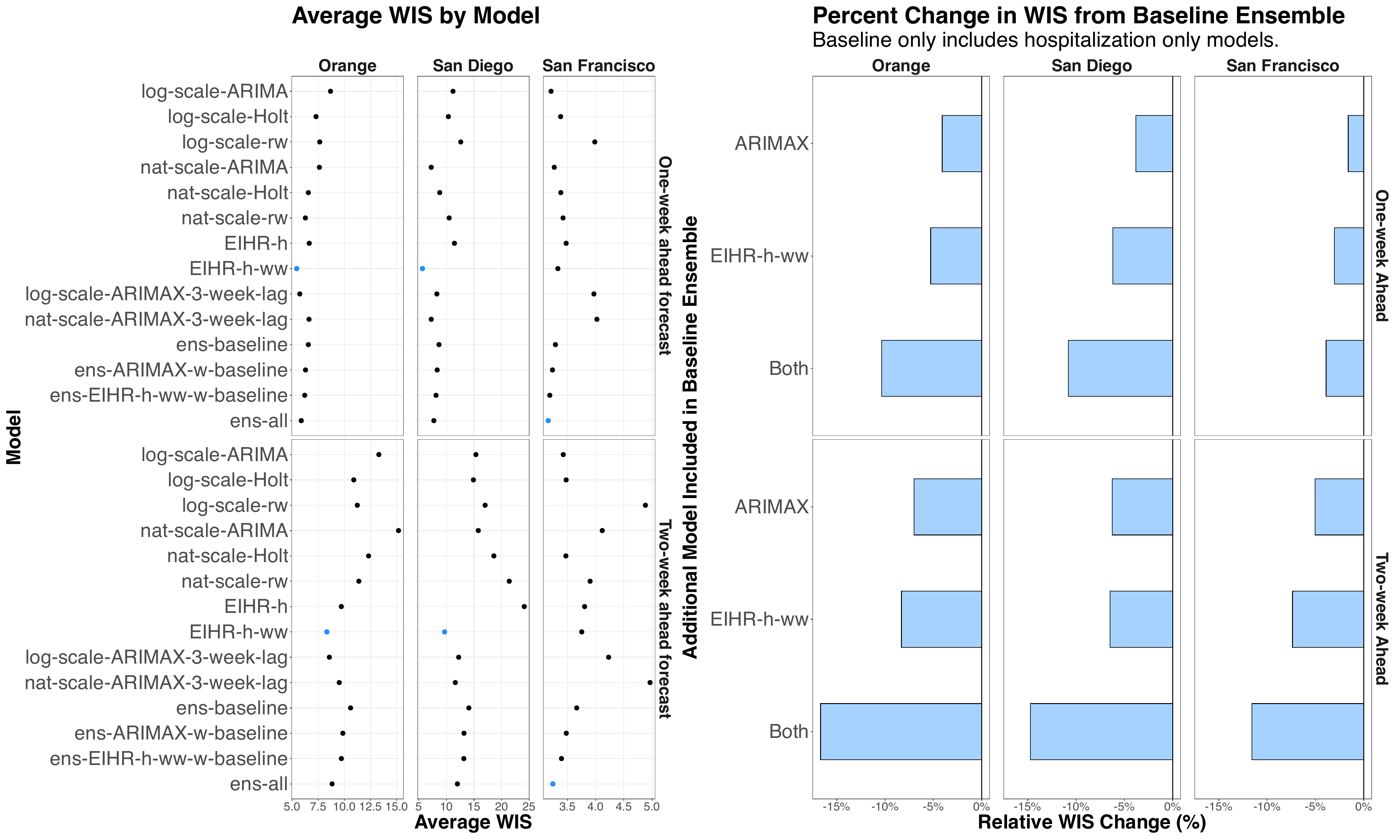}
    \caption{
        Forecasting \textbf{hospitalization prevalence} in California. The left column shows the average WIS for all models and ensemble specifications across the three counties and two forecast horizons; best performing models are highlighted with a blue point.
        The right column shows the percent change in WIS when compared to a baseline ensemble of hospitalization-only models (ARIMA, Holt, and RW) with the y-axis being which models are then included in the ensemble, and the x-axis being the percent change in WIS; negative values indicate improved performance compared to the baseline ensemble; percents are computed as $(\mathrm{WIS}_{\text{baseline~w/~model}} - \mathrm{WIS}_{\text{baseline}}) / \mathrm{WIS}_{\text{baseline}} \times 100$.
    }
    \label{fig:rtf-main-avg-wis-plot}
\end{figure}

Table \ref{tab:forecastperformance-wis-re} in the Supplementary Material Subsection \ref{subappx:fullforecastresults-hosp-prev} summarizes the forecasting performance of the five most consistently well performing models across the three counties.  
Table \ref{tab:forecastperformance-ours-only} in the same subsection summarizes the forecasting performance of our proposed models.  
The left plot in Figure \ref{fig:rtf-main-avg-wis-plot} shows the WIS scores for one-week and two-week ahead forecasts produced by all considered models and ensembles.  
Across both horizons, EIHR-h-ww consistently ranks among the top-performing models.  
Notably, all the top-performing models across the three counties and two forecast horizons incorporate wastewater data in some form, highlighting the value of wastewater surveillance in improving forecast performance.  
Inclusion of the proposed EIHR-h-ww model in ensembles enhances their performance, particularly for the two-week horizon.  
Additionally, due to San Francisco's low and stable hospitalization counts, differences in WIS across models are smaller compared to Orange and San Diego counties, which potentially allows the ensemble to perform better than any individual model.
Relative error patterns, shown in Supplementary Material Section \ref{subappx:fullforecastresults-hosp-prev} Figure \ref{fig:rtf-sup-rel-error-plot}, are consistent with the WIS results.  \par

A complete set of empirical coverages of the 80\% prediction intervals for all models are provided in Supplementary Material Section \ref{subappx:fullforecastresults-hosp-prev} Figure \ref{fig:rtf-sup-interval-coverage-plot}, 0.8 indicating the nominal coverage level.  
Coverage varied considerably across models, counties, and forecast horizons, with most models exhibiting undercoverage.  
The EIHR-h-ww model generally exhibited undercoverage, with empirical coverage ranging from 0.583 to 0.750 across counties and forecast horizons.
The ensemble models generally produced wider, more conservative intervals.  
At the one-week horizon, empirical coverage for the ensemble models was typically between 0.750 and 1.000.
The log-scale ARIMAX model showed more variable calibration across counties and horizons, with coverage ranging from 0.500 to 0.833.  
These results highlight the trade-off between sharpness and calibration: the EIHR-h-ww model generally achieved better WIS but with narrower intervals and some undercoverage, whereas the ensemble forecasts tended to provide greater coverage at the cost of precision.  

Next, we examine potential improvements of wastewater-based forecasts that result from using them in ensembles with hospitalization-only forecasts. 
The right column of Figure \ref{fig:rtf-main-avg-wis-plot} shows the percent reduction in WIS when including either ARIMAX three week lag model, our proposed EIHR-h-ww model, or both in the ensemble compared to a baseline ensemble of hospitalization-only models.  
In all cases, inclusion of ARIMAX, EIHR-h-ww, or both in the ensemble leads to improved performance compared to the baseline ensemble, with the magnitude of improvement varying across counties and forecast horizons.  
Figure \ref{fig:rtf-main-hosp-prev-plot} in Supplementary Material Section \ref{subappx:fullforecastresults-hosp-prev} shows the one- and two-week ahead forecasts of three models: EIHR-h-ww, log-scale-ARIMAX-3-week-lag, and log-scale-ARIMA.  
This was done to visually compare the forecasts of ARIMA models that include wastewater data and those that do not.  
Our model was also added as it was the most consistent performing model across the three counties and two forecast horizons, while the log-scale-ARIMAX-3-week-lag model was the second most consistent performing model.  
Prediction intervals of the log-scaled ARIMA model are wider and less accurate compared to the log scale ARIMAX model, which is consistent with the WIS results.  
Across both horizons, the EIHR-h-ww model closely tracks observed hospitalization dynamics, particularly during periods of rapid growth in late June and July.  
The advantage of incorporating wastewater information becomes increasingly evident as the EIHR-h-ww and log-scale-ARIMAX-3-week-lag models show more accurate median forecasts and narrower prediction intervals compared to the log-scale-ARIMA, the hospitalization-only model.  

\subsubsection{Forecasting hospitalization incidence in three California counties}
For our retrospective ``real-time'' forecasting analysis of hospitalization incidence, we use data shown in the bottom two rows of Figure \ref{fig:retro-forecast-anal-data-plot}. 
We used the same baseline models as in the hospitalization prevalence analysis, but with a two-week lag for the ARIMAX model, which was chosen based on the forecasting performance during the tuning period data.  
Additionally, we included results produced by the \texttt{wwinference} Bayesian method that uses wastewater data to forecast hospitalization incidence \citep{johnson2026bayesian}.  
The ensembles were formed in the same way as previously stated, with the exception of the ensemble of all models, which included \texttt{wwinference} in addition to the other models.  
An additional ensemble was formed that included the \texttt{wwinference} model and the baseline hospitalization-only models, but not the ARIMAX or EIHR-h-inc-ww models.\par

\begin{figure}
    \includegraphics[width=\textwidth]{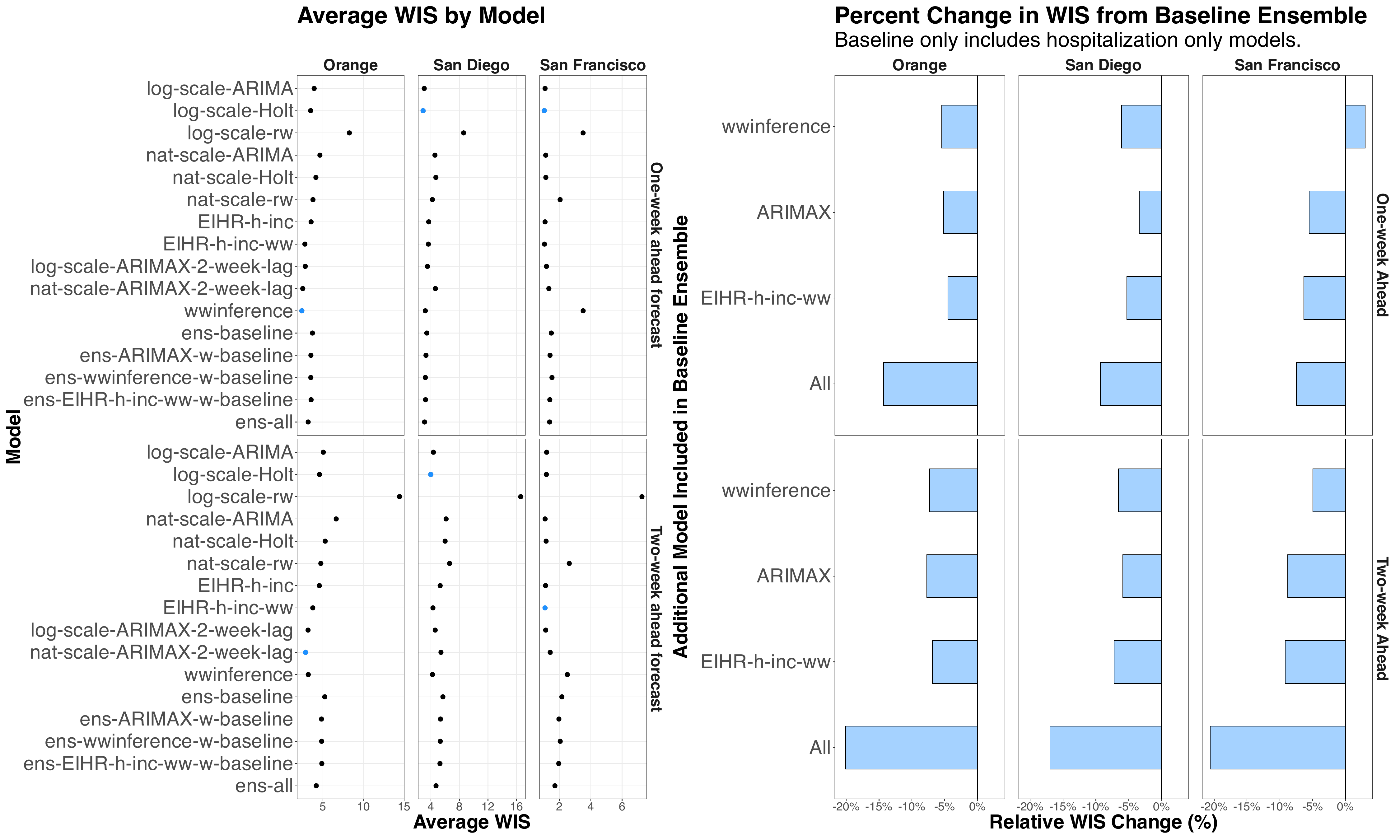}
    \caption{
        Forecasting \textbf{hospitalization incidence} in California. The left column shows the average WIS for all models and ensemble specifications across the three counties and two forecast horizons; best performing models are highlighted with a blue point.
        The right column shows the percent change in WIS when compared to a baseline ensemble of hospitalization-only models (ARIMA, Holt, and RW) with the y-axis being which models are then included in the ensemble, and the x-axis being the percent change in WIS; negative values indicate improved performance compared to the baseline ensemble; percents are computed as $(\mathrm{WIS}_{\text{baseline~w/~model}} - \mathrm{WIS}_{\text{baseline}}) / \mathrm{WIS}_{\text{baseline}} \times 100$.
    }
    \label{fig:rtf-inc-main-avg-wis-plot}
\end{figure}

Metrics to evaluate forecast performance are displayed for the five most consistently well performing models across the three counties in Table \ref{tab:forecastperformance-comparison-inc} in the Supplementary Material Section \ref{subappx:fullforecastresults-hosp-inc}.  
Top models included the proposed EIHR-h-inc-ww model, the ARIMAX-two-week-lag model on the log scale, the \texttt{wwinference} model, the log-scale Holt model, and the ensemble of all models.  
Table \ref{tab:eihr-wastewater-comparison-inc} in the Supplementary Material section \ref{subappx:fullforecastresults-hosp-inc} compares metrics for EIHR-h-inc-ww and EIHR-h-inc.  
Overall, the top performer was the Holt exponential smoothing, although both EIHR-h-inc-ww and \texttt{wwinference} were competitive with their average WIS. 
Figure \ref{fig:rtf-inc-main-avg-wis-plot} shows the average WIS for each model on the left plot.  
Empirical coverages of the 80\% prediction intervals varied across top performing models and all other models.
Figure \ref{fig:rtf-inc-main-interval-coverage-plot-new-period} in the Supplementary Material section \ref{subappx:fullforecastresults-hosp-inc} displays all scores of this metric.  
Empirical coverages for the 80\% prediction intervals for top models stayed close to the nominal value across counties and forecast horizons, with some exceptions mainly attributed to rapidly changing hospitalizations.  
Ensemble 80\% prediction intervals stayed above the nominal values. 
Average relative errors were drastically higher than values seen in the hospitalization prevalence analysis, highlighting the difficulty of forecasting smaller and noisier incidence counts.  
Average relative errors are shown in Figure \ref{fig:rtf-inc-main-rel-error-plot-new-period} in the Supplementary Material Section \ref{subappx:fullforecastresults-hosp-inc}.  
Figure \ref{fig:rtf-main-hosp-inc-plot} in the Supplementary Material Section \ref{subappx:fullforecastresults-hosp-inc} displays prediction intervals of EIHR-h-inc-ww, log-scale-ARIMAX-2-week-lag, and \texttt{wwinference}.  
This figure highlights problems seen with achieving nominal coverage and achieving small relative error: the stochastic nature of hospitalization incidence causes quick changes that all three models have hard time detecting.\par

Nonetheless, it is clear that using wastewater surveillance improves ensemble forecasts of hospitalization incidence.  
The right plot in Figure \ref{fig:rtf-inc-main-avg-wis-plot} displays the percent change in WIS from our baseline ensemble when we include \texttt{wwinference}, ARIMAX-two-week-lag on the log scale, EIHR-h-inc-ww, or all three to the ensemble.  
For all counties and forecast horizons, with the exception of \texttt{wwinference} in the one-week forecast horizon of San Francisco, there is a reduction in the WIS in the ensembles that use wastewater surveillance data.  

\subsubsection{Exploring the effects of changes in hospitalization reporting}
\begin{figure}
    \includegraphics[width=\textwidth]{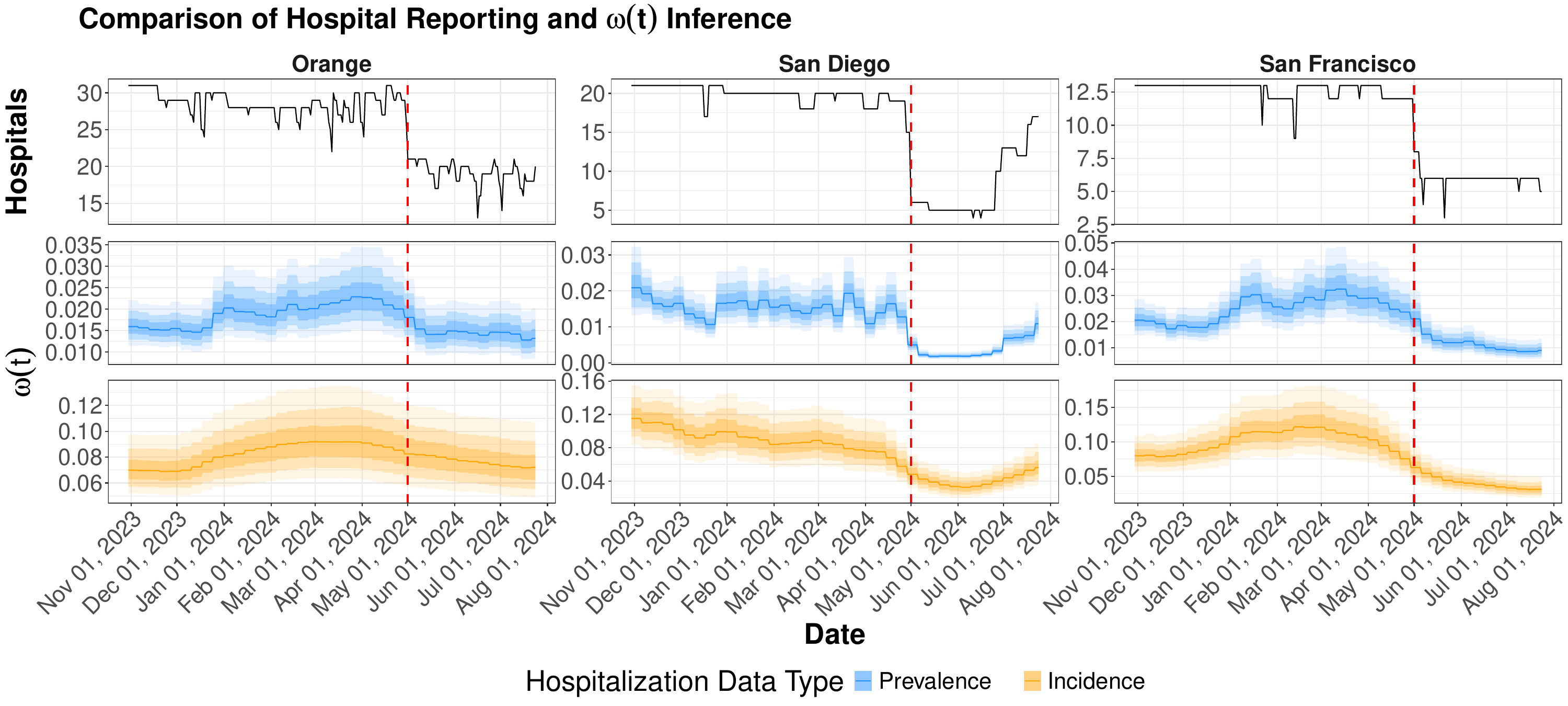}
    \caption{
        The first row shows the number of hospitals reporting hospitalization data to the California Department of Public Health (CDPH) for Orange, San Diego, and San Francisco counties.
        Posterior estimates of the hospitalization probability $\omega(t)$ for the EIHR-h-ww model across Orange, San Diego, and San Francisco counties for both hospitalization prevalence and incidence data are shown in the next two rows.  
        The vertical dashed line indicates the date when mandatory reporting of hospitalizations was dropped in California.  
        The shaded region represents the 95\%, 80\%, and 50\% credible interval for the posterior estimates of $\omega(t)$.  
    }
    \label{fig:omega-hosp-reporting-plot}
\end{figure}

An important feature of the EIHR-h-ww and EIHR-h-inc-ww models is the nonparametrically estimated time-varying hospitalization probability. 
We assume that hospital reporting on average stays constant, but when changes in reporting happen in practice our models will infer changes in the probability of hospitalization. 
So our time-varying hospitalization probability $\omega(t)$ can be thought of as a scaling factor that determines the relationship between the appropriately lagged pathogen wastewater concentration and the number of hospital beds.
In California, mandatory reporting of hospitalizations stopped on May 1, 2024, which occurs slightly before our defined evaluation period for both the hospitalization prevalence and incidence analyses.  
So the hospitalization probability $\omega(t)$ should effectively account for this change in hospitalization reporting over time.
In our dataset, we do have the number of hospitals reporting on each day, shown in the first row of Figure \ref{fig:omega-hosp-reporting-plot}. 
However, we do not use these data during retrospective ``real-time'' forecasting on purpose because this detailed information is typically not publicly available.   
The bottom two rows of Figure \ref{fig:omega-hosp-reporting-plot} show the posteriors of the hospitalization probability $\omega(t)$ for the EIHR-h-ww model across Orange, San Diego, and San Francisco counties for both hospitalization prevalence and incidence data.
When the mandatory hospitalization reporting stopped, we see a sharp decrease in the number of hospitals reporting hospitalization data to CDPH for all three counties.
This decrease in reporting is reflected in the posterior estimates of the hospitalization probability $\omega(t)$, which shows a corresponding decline for both hospitalization prevalence and incidence data.  
In San Diego County, we see a slight increase in the number of hospitals reporting hospitalization data after the initial drop, which is also reflected in the posterior estimates of $\omega(t)$ obtained from both hospitalization prevalence and incidence data.  
Overall, we conclude that our EIHR-h-ww and EIHR-h-inc-ww models behave as expected in the presence of changes in hospitalization reporting and adapt well to this challenging situation. 

\section{Discussion}
\label{s:discussion}
We developed and validated novel Bayesian semi-mechanistic models that integrate wastewater and hospitalization surveillance data to forecast healthcare utilization and infer key epidemiological quantities.  
Our simulation study shows that our hospitalization prevalence model accurately recovers the true effective reproduction number under a model misspecification and various epidemic scenarios.  
Even when hospitalization reporting rate changes occur, our data integration method improves forecast accuracy compared to models that use hospitalization data alone, baseline persistence models, a CDC model that also integrates wastewater and hospitalization data, and several ARIMAX models that use lagged wastewater data as predictors.  
Our model's contribution to improved forecasting performance is further supported by the superior performance of ensembles that include our proposed model.    
Together, these results highlight the promise of wastewater surveillance as a complementary data source for enhancing pathogen surveillance and public health response planning.\par

Our findings speak directly to the role of methodological diversity within ensemble forecasting.  
Consistent with literature demonstrating that ensembles can benefit from combining complementary methods, ensembles incorporating wastewater-informed models generally outperform their counterparts that exclude it. 
This suggests that the inclusion of wastewater information provides unique and valuable insights that are not fully captured by other models in the ensemble.
Diversity within an ensemble is valuable because it allows the combination of models that capture different aspects of the underlying dynamics, leading to more robust and accurate forecasts.  
Previous work has shown that the inclusion of a poor-performing model can sometimes improve overall ensemble performance \citep{fox2024optimizing}. 
However, our models, and more generally models that integrate wastewater and hospitalization data, perform well both individually and as part of an ensemble, so our models and wastewater-informed approaches should be a useful addition to the hospitalization forecasting toolbox.\par

Our model provides a framework for the integration of multiple data streams, but several extensions and improvements are possible.  
One potential extension is the incorporation of geographic correlations in transmission dynamics and wastewater signals, helping situations where data may be sparse or noisy \citep{riley2007large,buckee2021thinking}.  
Additionally, a more accurate representation of the wastewater signal could improve model performance.
Although our model accurately recovers key epidemiological quantities, a key assumption is that the relationship between wastewater concentration and infection is linear and time-invariant.  
This simplification may not fully capture the true relationship, which could vary over time and infection age \citep{hoffmann2023faecal}.  \par

Although not tracked formally here, fitting our models required several hours on standard computing hardware.  
Comparing to simpler ARIMAX or models used in CalCAT and even \texttt{wwinference}, our approach is more computationally intensive.  
However, the improved forecasting accuracy and uncertainty quantification provided by our semi-mechanistic Bayesian model may justify the additional computational cost.  
This limitation may be reduced by approximate Bayesian methods or variational inference techniques that reduce computation time while retaining key inferential properties \citep{kingma2013auto}.  
Computational budget is an important factor, but hospitalization forecasts are typically updated on a weekly basis, so a model that takes several hours to fit is still feasible for real-time use.\par

In this study, we have not considered the effects of reporting delays on the quality of hospitalization forecasts and performed our validation analysis based on hospitalization data that were fully reported at the time of analysis. 
Ignoring reporting delays is convenient when comparing forecasting methods because different methods may be amenable to different strategies for dealing with this missing data issue.  
Nonetheless, to use our method in prospective real-time forecasting, an additional mechanism is needed to account for reporting delays \citep{beesley2022addressing}. 
For example, if historic data on reporting delays are available, we can estimate reporting delay distribution and use it to decrease the hospitalization mean in our hospitalization surveillance models in Section \ref{ss:surveillance}, during a time period immediately preceding the time of analysis. 
We leave these extensions for future research. \par

\section*{Acknowledgments}
COBZ was supported by the National Science Foundation Graduate Research Fellowship Program.  
Any opinions, findings, and conclusions or recommendations expressed in this material are those of the authors and do not necessarily reflect the views of the National Science Foundation.  
This work was funded in part by Centers for Disease Control and Prevention, Epidemiology and Laboratory Capacity for Infectious Diseases, Cooperative Agreement Number 6 NU50CK000539.
\section*{Disclaimer}
The findings and conclusions in this article are those of the authors and do not necessarily represent the views or opinions of the California Department of Public Health or the California Health and Human Services Agency.

\bibliographystyle{abbrvnat}
\bibliography{references.bib}

\begin{thebibliography}{38}
\providecommand{\natexlab}[1]{#1}
\providecommand{\url}[1]{\texttt{#1}}
\expandafter\ifx\csname urlstyle\endcsname\relax
  \providecommand{\doi}[1]{doi: #1}\else
  \providecommand{\doi}{doi: \begingroup \urlstyle{rm}\Url}\fi

\bibitem[Bayer et~al.(2024)Bayer, Goldstein, Fintzi, Lumbard, Ricotta, Warner, Strich, Chertow, Busch, Parker, Boden-Albala, Chhuon, Zahn, Quick, Dratch, and Minin]{bayer2024semi}
D.~Bayer, I.~H. Goldstein, J.~Fintzi, K.~Lumbard, E.~Ricotta, S.~Warner, J.~R. Strich, D.~S. Chertow, L.~M. Busch, D.~M. Parker, B.~Boden-Albala, R.~Chhuon, M.~Zahn, N.~Quick, A.~Dratch, and V.~M. Minin.
\newblock {Semiparametric modeling of SARS-CoV-2 transmission using tests, cases, deaths, and seroprevalence data}.
\newblock \emph{The Annals of Applied Statistics}, 18\penalty0 (3):\penalty0 2307 -- 2325, 2024.
\newblock \doi{10.1214/24-AOAS1882}.
\newblock URL \url{https://doi.org/10.1214/24-AOAS1882}.

\bibitem[Beesley et~al.(2022)Beesley, Osthus, and Del~Valle]{beesley2022addressing}
L.~J. Beesley, D.~Osthus, and S.~Y. Del~Valle.
\newblock Addressing delayed case reporting in infectious disease forecast modeling.
\newblock \emph{PLOS Computational Biology}, 18\penalty0 (6):\penalty0 e1010115, 2022.

\bibitem[Blackwood and Childs(2018)]{blackwood2018introduction}
J.~C. Blackwood and L.~M. Childs.
\newblock An introduction to compartmental modeling for the budding infectious disease modeler.
\newblock \emph{Letters in Biomathematics}, 5\penalty0 (1):\penalty0 195--221, 2018.

\bibitem[Buckee et~al.(2021)Buckee, Noor, and Sattenspiel]{buckee2021thinking}
C.~Buckee, A.~Noor, and L.~Sattenspiel.
\newblock Thinking clearly about social aspects of infectious disease transmission.
\newblock \emph{Nature}, 595\penalty0 (7866):\penalty0 205--213, 2021.

\bibitem[Burnor et~al.(2026)Burnor, Rane, Donnelly, White, Hoover, Sun, Collins, Abram, Otstot, et~al.]{burnor2026correlations}
E.~Burnor, M.~S. Rane, M.~A. Donnelly, L.~A. White, C.~Hoover, M.~Sun, C.~Collins, A.~Abram, M.~Otstot, et~al.
\newblock {Correlations between Wastewater Concentrations of Influenza A and Respiratory Syncytial Viruses and Clinical Laboratory Testing and Hospitalization Data, California, USA}.
\newblock \emph{{Emerging Infectious Diseases}}, 32\penalty0 (13):\penalty0 53--65, 2026.
\newblock \doi{10.3201/eid3213.260306}.

\bibitem[Bürkner(2017)]{burkner2017anrpackage}
P.-C. Bürkner.
\newblock {brms}: An {R} package for {Bayesian} multilevel models using {Stan}.
\newblock \emph{{Journal of Statistical Software}}, 80\penalty0 (1):\penalty0 1--28, 2017.
\newblock \doi{10.18637/jss.v080.i01}.

\bibitem[Bürkner(2018)]{burkner2018advanced}
P.-C. Bürkner.
\newblock {Advanced {Bayesian} Multilevel Modeling with the {R} Package {brms}}.
\newblock \emph{{The R Journal}}, 10\penalty0 (1):\penalty0 395--411, 2018.
\newblock \doi{10.32614/RJ-2018-017}.

\bibitem[Bürkner(2021)]{burkner2021bayesian}
P.-C. Bürkner.
\newblock {Bayesian Item Response Modeling in {R} with {brms} and {Stan}}.
\newblock \emph{{Journal of Statistical Software}}, 100\penalty0 (5):\penalty0 1--54, 2021.
\newblock \doi{10.18637/jss.v100.i05}.

\bibitem[{California Health \& Human Services Agency}(2026)]{chhsopendataportal}
{California Health \& Human Services Agency}.
\newblock {CHHS} {O}pen {D}ata {P}ortal.
\newblock https://data.chhs.ca.gov/, 2026.
\newblock Accessed: 2025-11-07.

\bibitem[Chen et~al.(2024)Chen, Wang, Kaur, Adiga, Espinoza, Venkatramanan, Warren, Lewis, Crow, Singh, et~al.]{chen2024wastewater}
C.~Chen, Y.~Wang, G.~Kaur, A.~Adiga, B.~Espinoza, S.~Venkatramanan, A.~Warren, B.~Lewis, J.~Crow, R.~Singh, et~al.
\newblock {Wastewater-based epidemiology for COVID-19 surveillance and beyond: A survey}.
\newblock \emph{Epidemics}, 49:\penalty0 100793, 2024.

\bibitem[Cramer et~al.(2022)Cramer, Ray, Lopez, Bracher, Brennen, Castro~Rivadeneira, Gerding, Gneiting, House, Huang, et~al.]{cramer2022evaluation}
E.~Y. Cramer, E.~L. Ray, V.~K. Lopez, J.~Bracher, A.~Brennen, A.~J. Castro~Rivadeneira, A.~Gerding, T.~Gneiting, K.~H. House, Y.~Huang, et~al.
\newblock {Evaluation of individual and ensemble probabilistic forecasts of COVID-19 mortality in the United States}.
\newblock \emph{Proceedings of the National Academy of Sciences}, 119\penalty0 (15):\penalty0 e2113561119, 2022.

\bibitem[Diekmann et~al.(2010)Diekmann, Heesterbeek, and Roberts]{diekmann2010construction}
O.~Diekmann, J.~A.~P. Heesterbeek, and M.~G. Roberts.
\newblock The construction of next-generation matrices for compartmental epidemic models.
\newblock \emph{Journal of the royal society interface}, 7\penalty0 (47):\penalty0 873--885, 2010.

\bibitem[Fjelde et~al.(2025)Fjelde, Xu, Widmann, Tarek, et~al.]{fjelde2025turing}
T.~E. Fjelde, K.~Xu, D.~Widmann, M.~Tarek, et~al.
\newblock {Turing.jl: a general-purpose probabilistic programming language}.
\newblock \emph{ACM Trans. Probab. Mach. Learn.}, Feb. 2025.
\newblock \doi{10.1145/3711897}.
\newblock URL \url{https://doi.org/10.1145/3711897}.
\newblock Just Accepted.

\bibitem[Fox et~al.(2024)Fox, Kim, Meyers, Reich, and Ray]{fox2024optimizing}
S.~J. Fox, M.~Kim, L.~A. Meyers, N.~G. Reich, and E.~L. Ray.
\newblock {Optimizing disease outbreak forecast ensembles}.
\newblock \emph{{Emerging Infectious Diseases}}, 30\penalty0 (9):\penalty0 1967, 2024.

\bibitem[Gibson et~al.(2023)Gibson, Reich, and Sheldon]{gibson2023real}
G.~C. Gibson, N.~G. Reich, and D.~Sheldon.
\newblock {Real-time mechanistic Bayesian forecasts of COVID-19 mortality}.
\newblock \emph{{The Annals of Applied Statistics}}, 17\penalty0 (3):\penalty0 1801, 2023.

\bibitem[Gneiting and Raftery(2007)]{gneiting2007strictly}
T.~Gneiting and A.~E. Raftery.
\newblock Strictly proper scoring rules, prediction, and estimation.
\newblock \emph{Journal of the American Statistical Association}, 102\penalty0 (477):\penalty0 359--378, 2007.

\bibitem[Goldstein et~al.(2024)Goldstein, Parker, Jiang, and Minin]{goldstein2024semiparametric}
I.~H. Goldstein, D.~M. Parker, S.~Jiang, and V.~M. Minin.
\newblock Semiparametric inference of effective reproduction number dynamics from wastewater pathogen surveillance data.
\newblock \emph{Biometrics}, 80\penalty0 (3):\penalty0 ujae074, 2024.

\bibitem[Hoffman et~al.(2014)Hoffman, Gelman, et~al.]{hoffman2014no}
M.~D. Hoffman, A.~Gelman, et~al.
\newblock {The No-U-Turn sampler: adaptively setting path lengths in Hamiltonian Monte Carlo.}
\newblock \emph{J. Mach. Learn. Res.}, 15\penalty0 (1):\penalty0 1593--1623, 2014.

\bibitem[Hoffmann and Alsing(2023)]{hoffmann2023faecal}
T.~Hoffmann and J.~Alsing.
\newblock {Faecal shedding models for SARS-CoV-2 RNA among hospitalised patients and implications for wastewater-based epidemiology}.
\newblock \emph{Journal of the Royal Statistical Society Series C: Applied Statistics}, 72\penalty0 (2):\penalty0 330--345, 2023.

\bibitem[Huisman et~al.(2022)Huisman, Scire, Caduff, Fernandez-Cassi, Ganesanandamoorthy, Kull, Scheidegger, Stachler, Boehm, Hughes, et~al.]{huisman2022wastewater}
J.~S. Huisman, J.~Scire, L.~Caduff, X.~Fernandez-Cassi, P.~Ganesanandamoorthy, A.~Kull, A.~Scheidegger, E.~Stachler, A.~B. Boehm, B.~Hughes, et~al.
\newblock {Wastewater-based estimation of the effective reproductive number of SARS-CoV-2}.
\newblock \emph{Environmental Health Perspectives}, 130\penalty0 (5):\penalty0 057011, 2022.

\bibitem[Hyndman et~al.(2025)Hyndman, Athanasopoulos, Bergmeir, Caceres, Chhay, O'Hara-Wild, Petropoulos, Razbash, Wang, and Yasmeen]{forecastRpackage}
R.~Hyndman, G.~Athanasopoulos, C.~Bergmeir, G.~Caceres, L.~Chhay, M.~O'Hara-Wild, F.~Petropoulos, S.~Razbash, E.~Wang, and F.~Yasmeen.
\newblock \emph{{forecast}: Forecasting functions for time series and linear models}, 2025.
\newblock URL \url{https://pkg.robjhyndman.com/forecast/}.
\newblock R package version 8.24.0.9000.

\bibitem[Hyndman and Athanasopoulos(2018)]{hyndman2018forecasting}
R.~J. Hyndman and G.~Athanasopoulos.
\newblock \emph{Forecasting: principles and practice}.
\newblock OTexts, 2018.

\bibitem[Hyndman and Khandakar(2008)]{hyndman2008automatic}
R.~J. Hyndman and Y.~Khandakar.
\newblock Automatic time series forecasting: the forecast package for {R}.
\newblock \emph{Journal of Statistical Software}, 27\penalty0 (3):\penalty0 1--22, 2008.
\newblock \doi{10.18637/jss.v027.i03}.

\bibitem[Johnson et~al.(2026)Johnson, Yon, Brand, Bernal~Zelaya, Bayer, Volkov, Susswein, Magee, Gostic, English, et~al.]{johnson2026bayesian}
K.~E. Johnson, G.~V. Yon, S.~P. Brand, C.~O. Bernal~Zelaya, D.~Bayer, I.~Volkov, Z.~Susswein, A.~F. Magee, K.~M. Gostic, K.~M. English, et~al.
\newblock Bayesian generative modeling for heterogeneous wastewater data applied to {COVID}-19 forecasting.
\newblock \emph{PloS One}, 21\penalty0 (11):\penalty0 e0363541, 2026.

\bibitem[Karthikeyan et~al.(2022)Karthikeyan, Levy, De~Hoff, Humphrey, Birmingham, Jepsen, Farmer, Tubb, Valles, Tribelhorn, et~al.]{karthikeyan2022wastewater}
S.~Karthikeyan, J.~I. Levy, P.~De~Hoff, G.~Humphrey, A.~Birmingham, K.~Jepsen, S.~Farmer, H.~M. Tubb, T.~Valles, C.~E. Tribelhorn, et~al.
\newblock {Wastewater sequencing reveals early cryptic SARS-CoV-2 variant transmission}.
\newblock \emph{Nature}, 609\penalty0 (7925):\penalty0 101--108, 2022.

\bibitem[Kermack and McKendrick(1927)]{kermack1927contribution}
W.~O. Kermack and A.~G. McKendrick.
\newblock A contribution to the mathematical theory of epidemics.
\newblock \emph{Proceedings of the royal society of london. Series A, Containing papers of a mathematical and physical character}, 115\penalty0 (772):\penalty0 700--721, 1927.

\bibitem[Kingma and Welling(2013)]{kingma2013auto}
D.~P. Kingma and M.~Welling.
\newblock Auto-encoding variational bayes.
\newblock \emph{arXiv preprint arXiv:1312.6114}, 2013.

\bibitem[Mathis et~al.(2024)Mathis, Webber, Le{\'o}n, Murray, Sun, White, Brooks, Green, Hu, Rosenfeld, et~al.]{mathis2024evaluation}
S.~M. Mathis, A.~E. Webber, T.~M. Le{\'o}n, E.~L. Murray, M.~Sun, L.~A. White, L.~C. Brooks, A.~Green, A.~J. Hu, R.~Rosenfeld, et~al.
\newblock {Evaluation of FluSight influenza forecasting in the 2021--22 and 2022--23 seasons with a new target laboratory-confirmed influenza hospitalizations}.
\newblock \emph{Nature Communications}, 15\penalty0 (1):\penalty0 6289, 2024.

\bibitem[Polonsky et~al.(2019)Polonsky, Baidjoe, Kamvar, Cori, Durski, Edmunds, Eggo, Funk, Kaiser, Keating, et~al.]{polonsky2019outbreak}
J.~A. Polonsky, A.~Baidjoe, Z.~N. Kamvar, A.~Cori, K.~Durski, W.~J. Edmunds, R.~M. Eggo, S.~Funk, L.~Kaiser, P.~Keating, et~al.
\newblock Outbreak analytics: a developing data science for informing the response to emerging pathogens.
\newblock \emph{Philosophical Transactions of the Royal Society B}, 374\penalty0 (1776):\penalty0 20180276, 2019.

\bibitem[Ray et~al.(2017)Ray, Sakrejda, Lauer, Johansson, and Reich]{ray2017infectious}
E.~L. Ray, K.~Sakrejda, S.~A. Lauer, M.~A. Johansson, and N.~G. Reich.
\newblock Infectious disease prediction with kernel conditional density estimation.
\newblock \emph{{Statistics in Medicine}}, 36\penalty0 (30):\penalty0 4908--4929, 2017.

\bibitem[Riley(2007)]{riley2007large}
S.~Riley.
\newblock Large-scale spatial-transmission models of infectious disease.
\newblock \emph{Science}, 316\penalty0 (5829):\penalty0 1298--1301, 2007.

\bibitem[Sesti et~al.(2021)Sesti, Garau-Luis, Crawley, and Cameron]{sesti2021integrating}
N.~Sesti, J.~J. Garau-Luis, E.~Crawley, and B.~Cameron.
\newblock {Integrating LSTMS and GNNS for COVID-19 forecasting}.
\newblock \emph{arXiv preprint arXiv:2108.10052}, 2021.

\bibitem[Shah et~al.(2022)Shah, Gwee, Ng, Lau, Koh, and Pang]{shah2022wastewater}
S.~Shah, S.~X.~W. Gwee, J.~Q.~X. Ng, N.~Lau, J.~Koh, and J.~Pang.
\newblock {Wastewater surveillance to infer COVID-19 transmission: A systematic review}.
\newblock \emph{{Science of The Total Environment}}, 804:\penalty0 150060, 2022.

\bibitem[Song et~al.(2021)Song, Reinke, Hoxsey, Jackson, Krikorian, Melitas, Rosso, and Jiang]{song2021detection}
Z.~Song, R.~Reinke, M.~Hoxsey, J.~Jackson, E.~Krikorian, N.~Melitas, D.~Rosso, and S.~Jiang.
\newblock Detection of {SARS-CoV-2} in wastewater: Community variability, temporal dynamics, and genotype diversity.
\newblock \emph{ACS EST Water}, 1\penalty0 (8):\penalty0 1816--1825, 2021.

\bibitem[{State of California, Government Operations Agency}(2026)]{caopendataportal}
{State of California, Government Operations Agency}.
\newblock data.ca.gov.
\newblock https://data.ca.gov/, 2026.
\newblock Open data portal. Accessed: 2025-11-07.

\bibitem[Thakur et~al.(2025)Thakur, White, Pugliese, Crow, Lu, Linton, McCorvie, Ravuri, S{\'a}nchez~C, Siegel, et~al.]{thakur2025keeping}
M.~Thakur, L.~A. White, J.~Pugliese, D.~Crow, P.~Lu, N.~Linton, R.~McCorvie, S.~Ravuri, H.~M. S{\'a}nchez~C, B.~Siegel, et~al.
\newblock {Keeping a modeling-driven public health dashboard relevant—lessons learned from the California Communicable diseases Assessment Tool}.
\newblock \emph{{Frontiers in Public Health}}, 13:\penalty0 1658645, 2025.

\bibitem[{Turing Language Team}(2025)]{turinglang}
{Turing Language Team}.
\newblock Turing language.
\newblock https://turinglang.org/, 2025.
\newblock Accessed: 2025-04-11.

\bibitem[Venkatramanan et~al.(2018)Venkatramanan, Lewis, Chen, Higdon, Vullikanti, and Marathe]{venkatramanan2018using}
S.~Venkatramanan, B.~Lewis, J.~Chen, D.~Higdon, A.~Vullikanti, and M.~Marathe.
\newblock Using data-driven agent-based models for forecasting emerging infectious diseases.
\newblock \emph{Epidemics}, 22:\penalty0 43--49, 2018.

\end{thebibliography}

\clearpage

\appendix

\setcounter{table}{0}
\setcounter{equation}{0}
\setcounter{section}{0}
\setcounter{figure}{0}

\renewcommand\thefigure{\thesection\-\arabic{figure}}
\renewcommand\thetable{\thesection\-\arabic{table}}

\section{Appendix}

\section{Bayesian B-Spline Models for Estimating Observation Noise Priors}
\label{appx:splineproc}
Before fitting the full Bayesian transmission model, we first empirically construct priors for the observation noise parameters associated with each surveillance source:
$$
\psi \text{ (hospitalization shape)},
$$
$$
\sigma_{\text{ww}} \text{ (wastewater observation standard deviation)}.
$$
To obtain these priors, we fit separate Bayesian spline regression models to a designated tuning period for each data source.  
These spline models provide flexible and smooth temporal trends without assuming a specific parametric form.  
Posterior draws of the noise parameters from these models are then used to define Normal priors on the log scale, which are subsequently applied in the full model.
\subsection{Modeling Framework}
Let $f(t)$ represent a smooth latent mean function modeled with cubic B-splines:
$$
f(t) = \beta_0 + \sum_{k=1}^{K} \beta_k B_k(t),
$$
where $B_k(t)$ are cubic B-spline basis functions and $\beta_k$ are the associated coefficients.  
We use the default specifications implemented in the \texttt{brms} package in \texttt{R}, with a basis dimension of $K=10$ \citep{burkner2017anrpackage,burkner2018advanced,burkner2021bayesian}.
\subsubsection{Hospitalization Model}
For the hospitalization data, denoted by $Z_t$, we assume a Negative Binomial likelihood:
$$
\begin{aligned}
    Z_t &\sim \text{NegBinomial}(\mu_t, \psi), \\
    \log \mu_t &= f(t), \\
    \psi &\sim \text{Gamma}(1, 0.001),
\end{aligned}
$$
where $\psi$ is the shape parameter.  
Posterior draws of $\log \psi$ are summarized as
$$
\log \psi \sim \text{Normal}(\mu_{\log \psi}, \sigma_{\log \psi}),
$$
providing an empirical prior for the hospitalization noise in the full model.
\subsubsection{Wastewater Model}
For wastewater observations, denoted by $W_t$, we assume a Gaussian likelihood:
$$
\begin{aligned}
    W_t &\sim \text{Normal}(\mu_t, \sigma), \\
    \mu_t &= f(t), \\
    \sigma &\sim t_3^+(0, 10),
\end{aligned}
$$
where $\sigma$ captures observation noise.  
Posterior draws of $\log \sigma$ are summarized as
$$
\log \sigma_{\text{ww}} \sim \text{Normal}(\mu_{\log \sigma}, \sigma_{\log \sigma}),
$$
yielding an informed prior for wastewater measurement variability.
\subsubsection{Posterior Distributions from the Tuning Period}
The empirical posterior distributions of $\log \psi$ and $\log \sigma_{\text{ww}}$ estimated from the tuning period inform the priors used in the full joint model.  
This data-driven calibration step is essential because suitable priors for observational noise are highly dependent on both the surveillance system and the regional data characteristics, making general prior choices difficult to specify.  
Data from the tuning period is excluded from the subsequent full model fitting to prevent double counting of information.  
\begin{figure}[H]
    \centering
    \includegraphics[width=\textwidth]{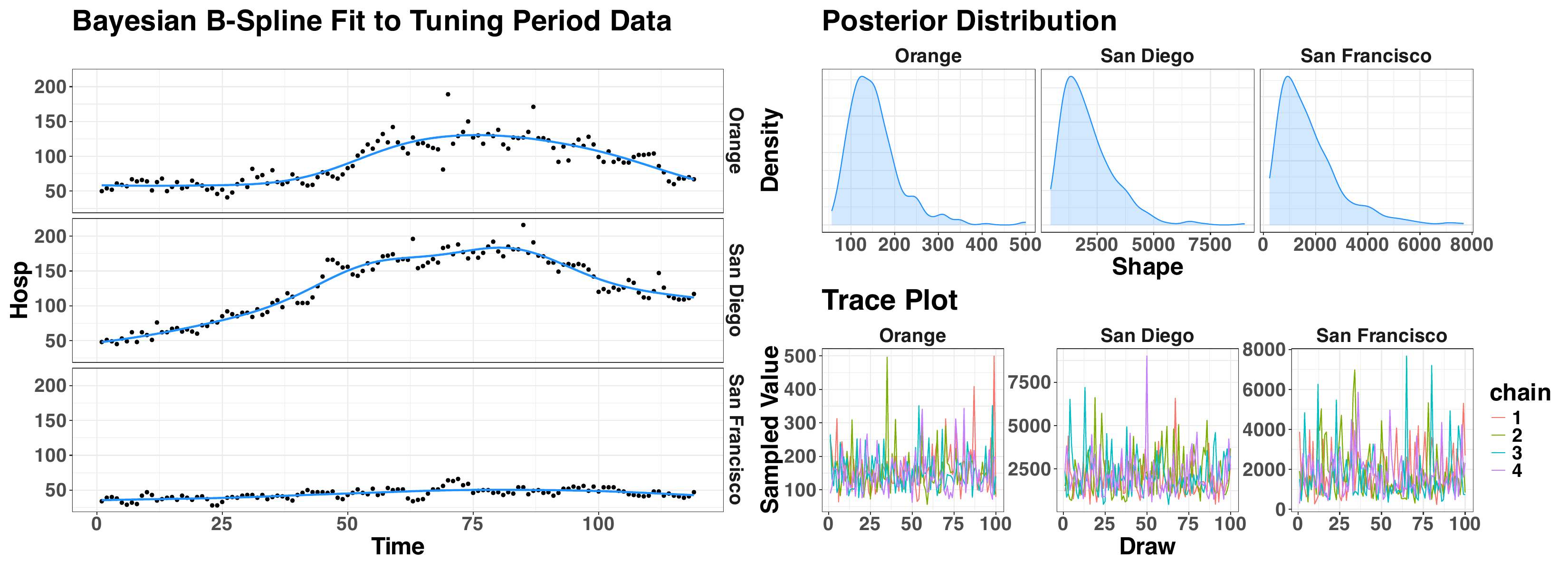}
    \caption{
        Blue solid line represents the $f(t)$ latent mean function estimated by the Bayesian spline model over the tuning period for the hospitalization time-series.  
        Posterior distributions of observation noise parameters obtained from Bayesian spline models fit to the tuning period for the hospitalization time-series. 
        These empirical posteriors define the priors for $\psi$ (hospitalization shape) in the full forecasting model.}
\end{figure}
\begin{figure}[H]
    \centering
    \includegraphics[width=\textwidth]{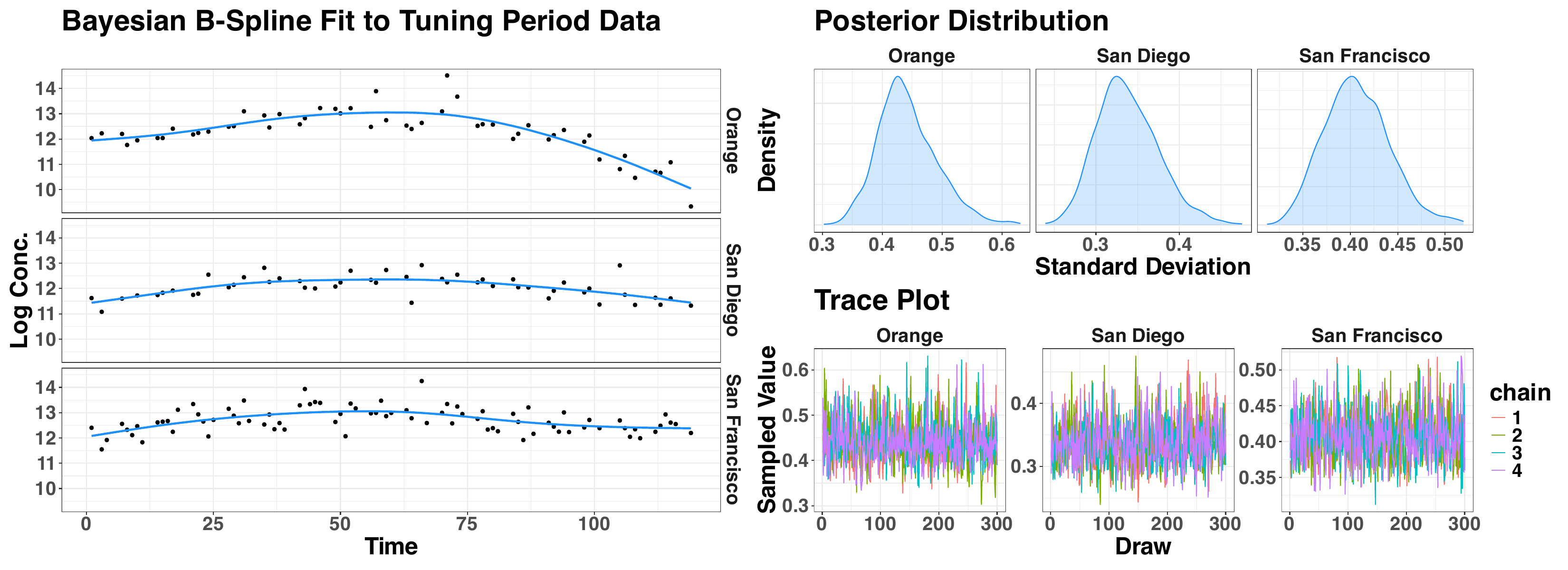}
    \caption{
        Blue solid line represents the $f(t)$ latent mean function estimated by the Bayesian spline model over the tuning period for the wastewater time-series.
        Posterior distributions of observation noise parameters obtained from Bayesian spline models fit to the tuning period for the wastewater time-series. 
        These empirical posteriors define the priors for $\sigma_{\text{ww}}$ in the full forecasting model.}
\end{figure}

\newpage
\section{An Illustrative Example Details}
\label{appx:example}
\begin{figure}[H]
    \includegraphics[width=\textwidth]{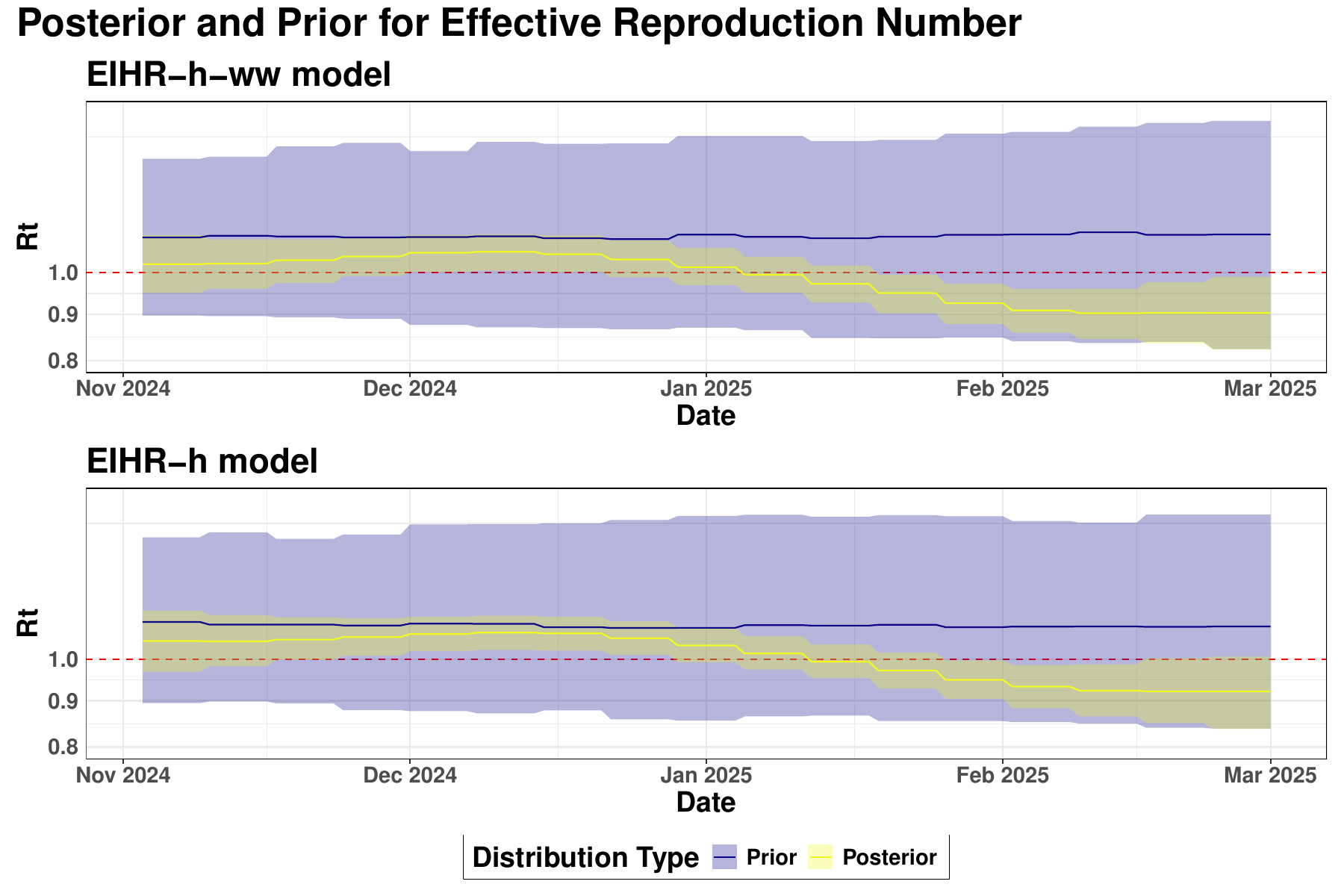}
    \caption{
        Posterior and prior distributions for the effective reproduction number in California state illustrative example section 3.1.
        Posterior median and 95\% credible intervals (yellow) for the effective reproduction number, $R_{eff}(t)$, inferred from the EIHR-h-ww (top) and EIHR-h (bottom) models.  
        Priors for both models are shown in blue.  
        Epidemic threshold at $R_{eff}(t) = 1$ is indicated by the horizontal dashed line.
    }
    \label{fig:ca-rt-dist-plot}
\end{figure}
\begin{figure}[H]
    \includegraphics[width=\textwidth]{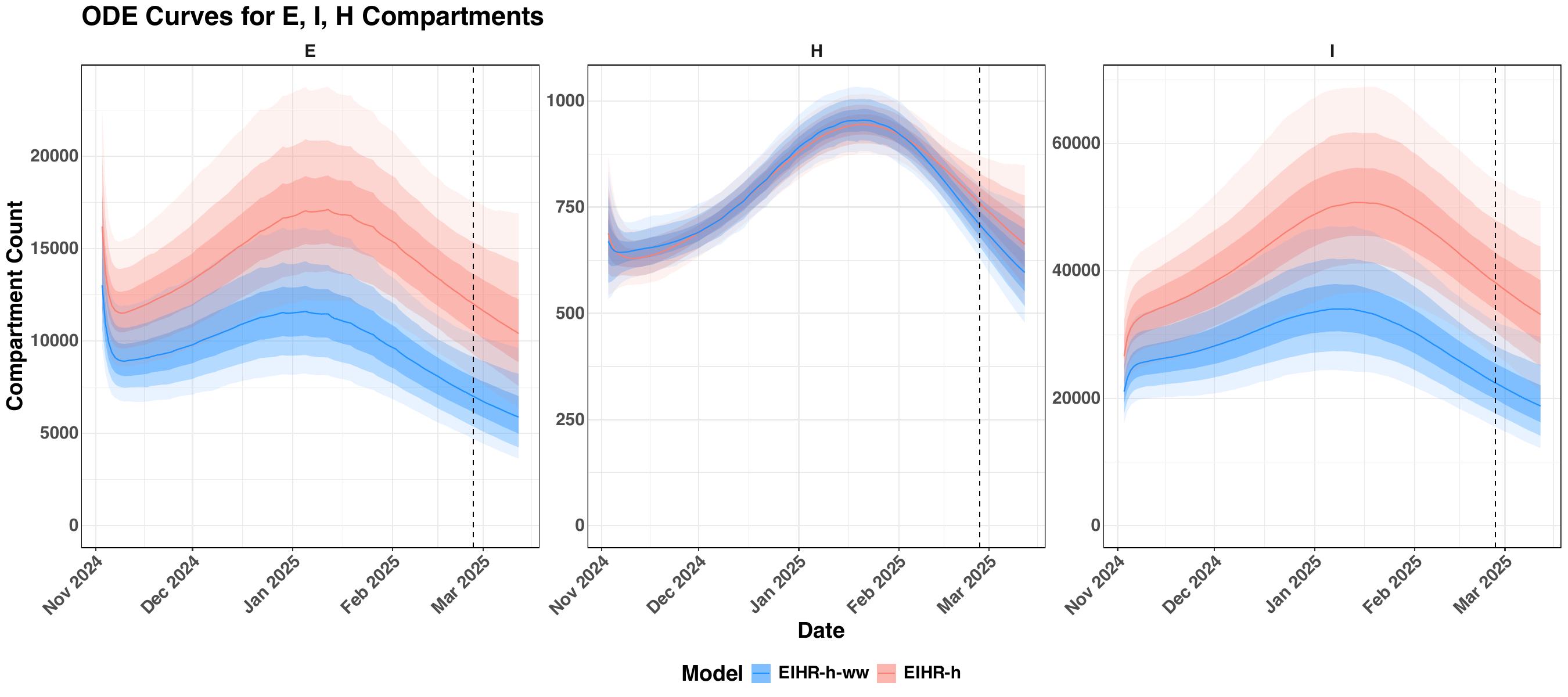}
    \caption{
        Latent compartment trajectories of Ordinary Differential Equation in Section 3.1 from the EIHR-h-ww (blue) and EIHR-h (salmon) model fit to California state illustrative example section 3.1.  
        Solid lines represent medians, and the shaded regions represent the 50th, 80th, and 95th credible intervals for each compartment over time.  
        Compartments shown are Exposed (E), Infectious (I), and Hospitalized (H).  
    }
    \label{fig:ca-ode-model-comp-plot}
\end{figure}
\begin{figure}[H]
    \includegraphics[width=\textwidth]{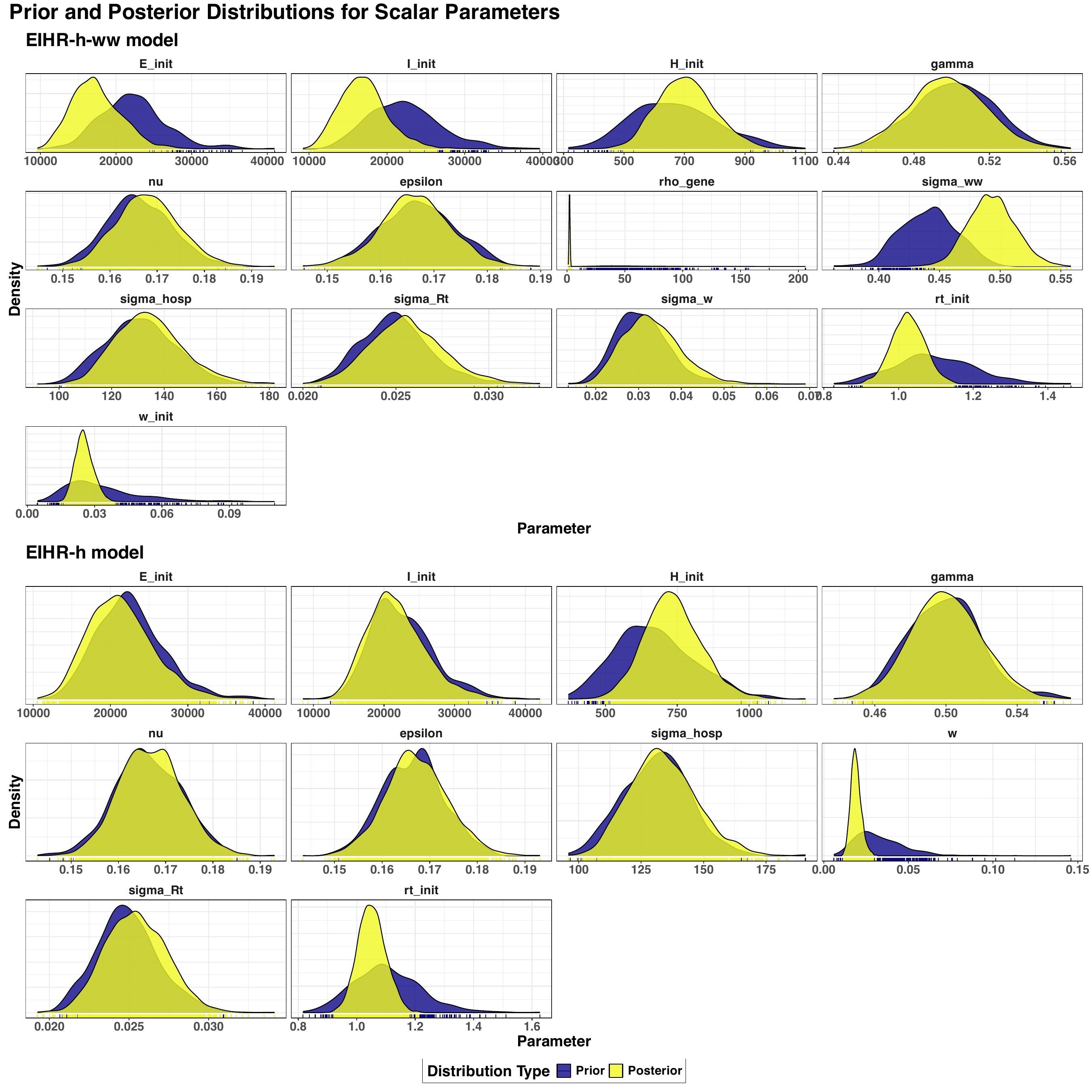}
    \caption{
        Posterior and prior distributions for nontime-varying model parameters in California state illustrative example Section 3.1.  
        Posterior distributions are shown in yellow for the EIHR-h-ww (top) and EIHR-h (bottom) models, with priors shown in blue.  
        For parameter definitions, see Section 2 of the main text.
    }
    \label{fig:ca-nt-params-dist-plot}
\end{figure}

\begin{figure}[H]
    \includegraphics[width=\textwidth]{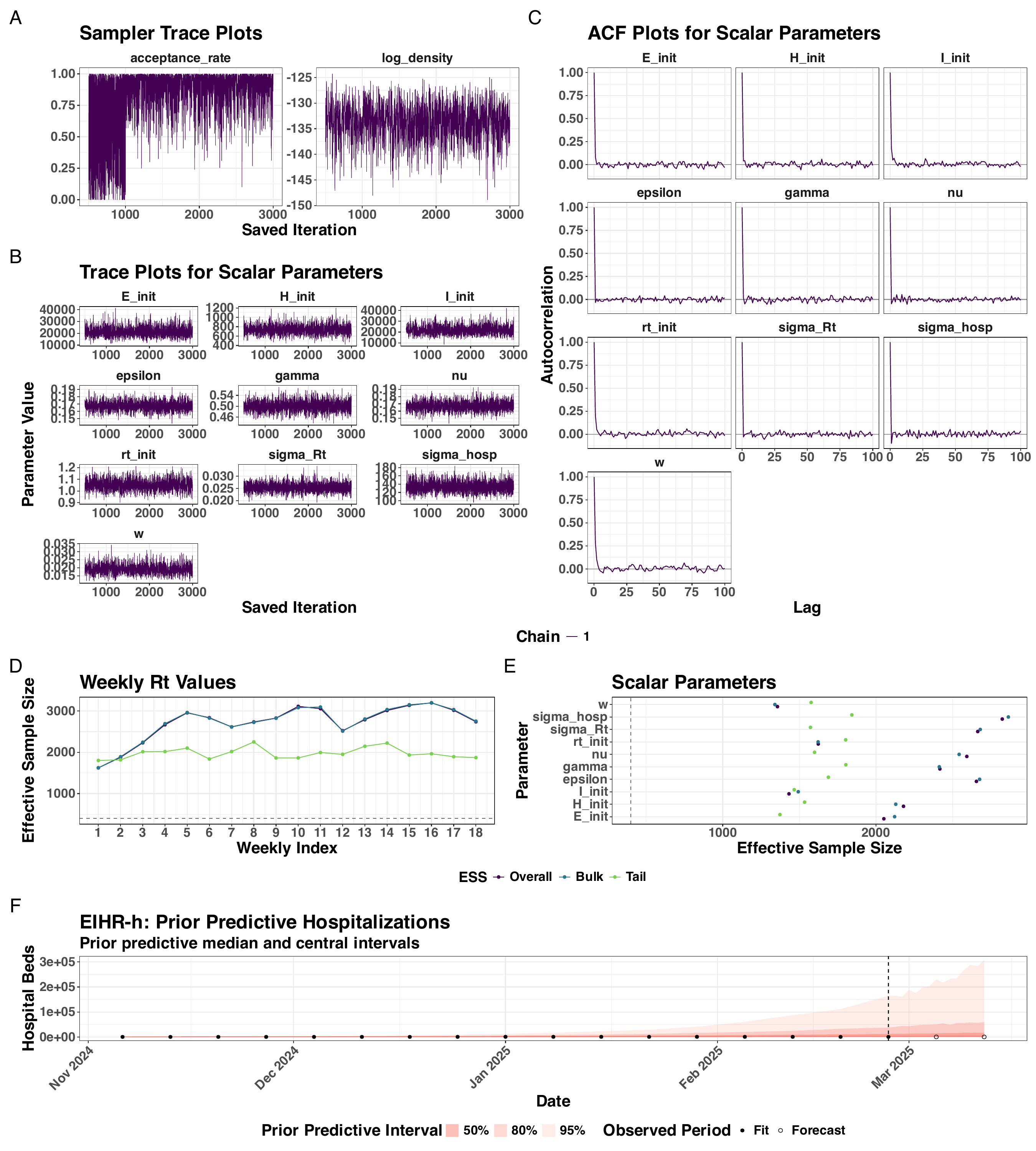}
    \caption{
        \textbf{MCMC Diagnostic Plots for EIHR-h Model.}
        Plot A: trace plots for acceptance rate and log density.  
        Plot B: trace plots for scalar model parameters.
        Plot C: Autocorrelation plots for scalar model parameters.
        Plot D: Effective sample sizes for weekly $R_{eff}(t)$ estimates, including overall, bulk, and tail values.
        A threshold of 400 is indicated with the dashed line.
        Plot E: Effective sample sizes for scalar model parameters.
        Plot F: Prior predictive checks for the model.
    }
\end{figure}

\begin{figure}[H]
    \includegraphics[width=\textwidth]{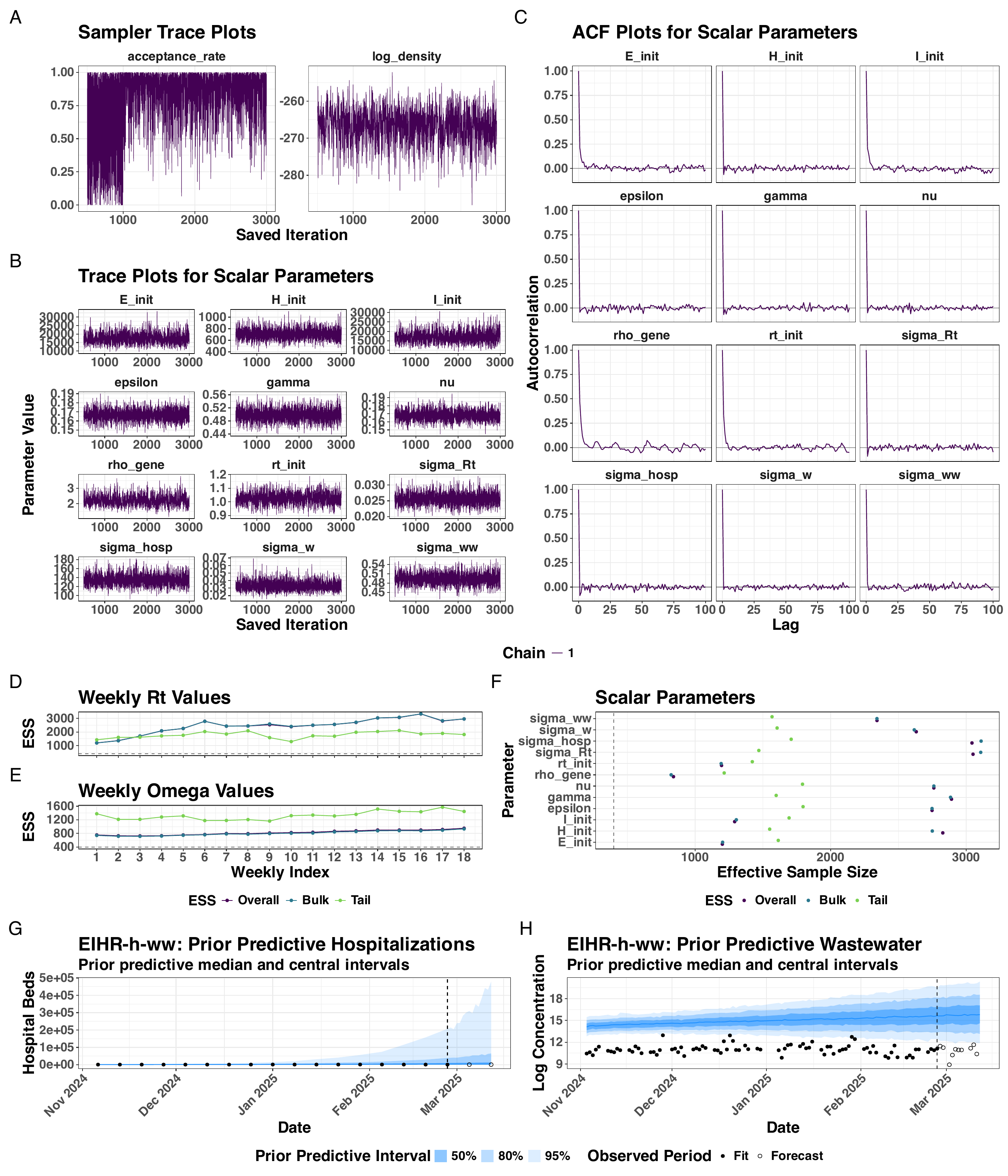}
    \caption{
        \textbf{MCMC Diagnostic Plots for EIHR-h-ww Model.}
        Plot A: trace plots for acceptance rate and log density.  
        Plot B: trace plots for scalar model parameters.
        Plot C: Autocorrelation plots for scalar model parameters.
        Plot D: Effective sample sizes for weekly $R_{eff}(t)$ estimates, including overall, bulk, and tail values.  
        A threshold of 400 is indicated with the dashed line.
        Plot E: Effective sample sizes for weekly $\omega(t)$ estimates.  
        Plot F: Effective sample sizes for scalar model parameters.
        Plot G: Prior predictive check of hospitalizations.
        Plot H: Prior predictive check of wastewater concentrations.
    }
\end{figure}

\newpage
\section{Simulation Engine}
\label{appx:simulation}
We simulate epidemic trajectories by numerically solving a compartmental system of differential equations that extends the classical SEIR framework to include multiple infection and hospitalization stages. 
Let the compartments be defined as $(S, E, I_1, ..., I_7, H_2,..., H_7, H_r, R_1, R_2, R)$.  
Here, $S$ is susceptible, $E$ is exposed, $I_1$ to $I_7$ are seven infectious stages, $H_2$ to $H_7$ are six hospitalized stages, $H_r$ is the recovering hospitalized stage, $R_1$ and $R_2$ are two recovered stages, and $R$ is fully recovered.  
The total infections and hospitalizations populations are given by $I = \sum_{j=1}^{7} I_j$ and $H = \sum_{j=2}^{7} H_j$, respectively.  
The system of differential equations governing the dynamics is given by:
$$
\begin{cases}
    \frac{dS}{dt} = \epsilon R - \lambda(t) S, \\
    \frac{dE}{dt} = \lambda(t) S - \gamma E, \\
    \frac{dI_1}{dt} = \gamma E - \nu_1 I_1, \\
    \frac{dI_k}{dt} = \nu_{k-1}(1 - \rho_{k-1}) I_{k-1} - \nu_k I_k,\\
    \frac{dH_j}{dt} = \nu_{j-1} \rho_{j-1} I_{j-1} + \lambda_{j-1} H_{j-1} - \lambda_j H_j,\\
    \frac{dH_r}{dt} = \nu_7 \rho_7 I_7 + \lambda_7 H_7 - \lambda_R H_r, \\
    \frac{dR_1}{dt} = \nu_7 (1 - \rho_7) I_7 + \lambda_R H_r - \eta_1 R_1, \\
    \frac{dR_2}{dt} = \eta_1 R_1 - \eta_2 R_2, \\
    \frac{dR}{dt} = \eta_2 R_2 - \epsilon R,
\end{cases}
$$
with $k=2,...,7$ and $j=2,...,7$.  
Force of infection is defined as $\lambda(t) = \beta(t)/N \times (I + \rho_{hosp}H)$, where $\beta(t)$ is the time-varying transmission rate and $\rho_{hosp}$ is the relative infectiousness of hospitalized individuals.
\subsection{Reproduction Numbers}
For each time segment, the basic reproduction number $R_0$ is derived using the next-generation matrix method, $R_0$ is the largest eigenvalue of the matrix $\mathbf{F}\mathbf{V}^{-1}$, where $\mathbf{F}$ is the new infection matrix and $\mathbf{V}$ is the transition matrix governing progression and recovery.
The effective reproduction number is then calculated as:$R_t = R_0 \frac{S(t)}{N(t)}$.
\subsection*{Wastewater Concentration Model}
Each compartment contributes to the total measured viral RNA concentration:
$$
C(t) = \frac{1}{N} \left(
\left(\sum_{i=1}^{7} 10^{w_i} I_i\right) +
\left(\sum_{j=2}^{7} 10^{w_j + h_j} H_j\right) +
10^{w_8 + h_8} H_r +
10^{w_8} R_1 +
10^{w_9} R_2 \right),
$$
where $w_i$ and $h_j$ are defined as the shedding weights per infectious stage and hospitalization-specific modifiers for shedding, respectively.  
These parameters can later be calibrated using empirical viral RNA concentration data from wastewater.  
\subsection{Observation Model}
Observed data are generated by adding stochastic noise to the latent wastewater concentration and hospitalization counts:
$$
\log W(t) \sim \text{Normal}(\log C(t) + \log \rho, \sigma^2),
$$
$$
Z(t) \sim \text{Negative-Binomial}(H(t), \psi),
$$
where $\rho$ is the ``detection" rate, $\sigma^2$ is the measurement error variance for wastewater observations, and $\psi$ is the shape parameter for hospitalization counts.

\section{Retrospective forecasting of COVID-19 hospitalizations in California state}
\label{appx:casestudy}

\subsection{Forecasting hospitalization prevalence in three California counties during a period that mandated reporting of hospitalizations was in effect --- August 31, 2022 to September 27, 2023}
\label{subappx:fullforecastresults-hosp-prev-new-period}
\begin{figure}[H]
    \includegraphics[width=\textwidth]{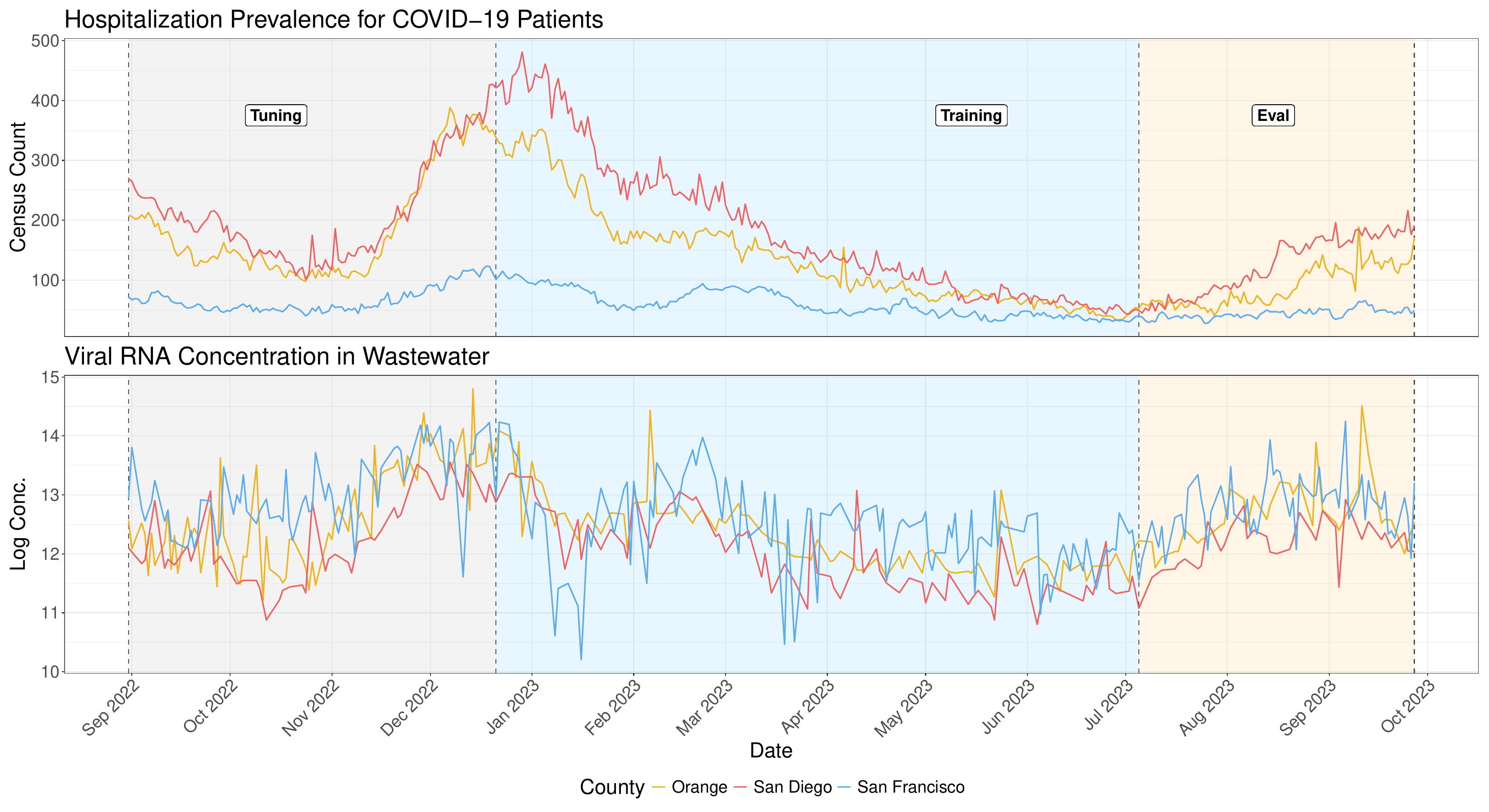}
    \caption{
        Plots of hospitalization and wastewater datasets used for retrospective ``real-time'' forecasting analyses.  
        Panels display the hospitalization and wastewater surveillance data used for evaluating model performance in retrospective ``real-time'' forecasting analysis.  
        County-level hospitalization prevalence data (top) and corresponding wastewater concentrations (bottom) for Orange, San Diego, and San Francisco counties.  
        Vertical dashed lines indicate the tuning, training, and evaluation periods of the analysis.  
    }
    \label{fig:retro-forecast-anal-data-plot-req-rep}
\end{figure}
\newpage
\begin{table}[H]
    \centering
        \label{tab:forecastperformance-new-period}
        \begin{tabular}{llrrr}
            \toprule
            \textbf{County} & \textbf{Model} & \textbf{Avg.} & \textbf{80\%} & \textbf{Avg.} \\
            && \textbf{WIS} & \textbf{Coverage} & \textbf{Relative}\\
            &&&& \textbf{Error}\\
            \midrule
            \multicolumn{5}{l}{\textbf{One-week Ahead Forecast}} \\
            \midrule
            \multirow{5}{*}{Orange}
            & ens-ARIMAX-w-baseline & 10.510 & \textbf{0.750} & -0.059 \\
            & ens-EIHR-h-ww-w-baseline & 10.533 & 0.667 & -0.063 \\
            & ens-all & \textbf{10.374} & 0.667 & -0.044 \\
            & log-scale-ARIMAX-2-week-lag & 11.581 & 0.250 & \textbf{-0.036} \\
            & nat-scale-ARIMAX-2-week-lag & 12.600 & 0.500 & 0.079 \\
            \midrule
            \multirow{5}{*}{San Diego}
            & ens-ARIMAX-w-baseline & 7.202 & \textbf{0.917} & -0.086 \\
            & ens-EIHR-h-ww-w-baseline & 7.200 & \textbf{0.917} & -0.088 \\
            & ens-all & 6.495 & \textbf{0.917} & -0.071 \\
            & log-scale-ARIMAX-2-week-lag & 5.580 & \textbf{0.917} & -0.052 \\
            & nat-scale-ARIMAX-2-week-lag & \textbf{5.545} & 1.000 & \textbf{0.027} \\
            \midrule
            \multirow{5}{*}{San Francisco}
            & ens-ARIMAX-w-baseline & 3.587 & \textbf{0.833} & -0.008 \\
            & ens-EIHR-h-ww-w-baseline & 3.582 & \textbf{0.833} & -0.005 \\
            & ens-all & 3.509 & 0.917 & \textbf{0.001} \\
            & log-scale-ARIMAX-2-week-lag & \textbf{3.123} & 0.750 & -0.005 \\
            & nat-scale-ARIMAX-2-week-lag & 3.990 & 0.750 & 0.036 \\
            \midrule
            \multicolumn{5}{l}{\textbf{Two-week Ahead Forecast}} \\
            \midrule
            \multirow{5}{*}{Orange}
            & ens-ARIMAX-w-baseline & 12.431 & \textbf{0.750} & -0.140 \\
            & ens-EIHR-h-ww-w-baseline & 12.771 & \textbf{0.750} & -0.145 \\
            & ens-all & 11.742 & \textbf{0.750} & -0.109 \\
            & log-scale-ARIMAX-2-week-lag & 11.821 & 0.667 & \textbf{-0.077} \\
            & nat-scale-ARIMAX-2-week-lag & \textbf{11.687} & 0.500 & 0.108 \\
            \midrule
            \multirow{5}{*}{San Diego}
            & ens-ARIMAX-w-baseline & 10.525 & \textbf{0.833} & -0.155 \\
            & ens-EIHR-h-ww-w-baseline & 10.917 & \textbf{0.833} & -0.159 \\
            & ens-all & 9.136 & \textbf{0.833} & -0.124 \\
            & log-scale-ARIMAX-2-week-lag & 8.620 & \textbf{0.833} & -0.059 \\
            & nat-scale-ARIMAX-2-week-lag & \textbf{6.943} & 1.000 & \textbf{0.055} \\
            \midrule
            \multirow{5}{*}{San Francisco}
            & ens-ARIMAX-w-baseline & 4.038 & 1.000 & -0.027 \\
            & ens-EIHR-h-ww-w-baseline & 4.028 & 1.000 & -0.024 \\
            & ens-all & 3.812 & 0.917 & \textbf{-0.012} \\
            & log-scale-ARIMAX-2-week-lag & \textbf{3.316} & \textbf{0.833} & \textbf{0.012} \\
            & nat-scale-ARIMAX-2-week-lag & 4.336 & \textbf{0.833} & 0.053 \\
            \bottomrule
        \end{tabular}
        \caption{
            Models include ens-ARIMAX-w-baseline, ens-EIHR-h-ww-w-baseline, ens-all, log-scale-ARIMAX-2-week-lag, and nat-scale-ARIMAX-2-week-lag.  
            Average weighted interval score (WIS), empirical 80\% coverage, and average relative error are reported for one-week and two-week ahead forecasts across Orange, San Diego, and San Francisco counties.  
            Lower WIS values indicate superior probabilistic accuracy; empirical coverage indicates the proportion of observed values that fall within the 80\% prediction interval; relative error summarizes directional bias in median forecasts.
        }
\end{table}

\begin{table}[H]
    \centering
    \label{tab:forecastperformance-new-period-ours-only}
    \begin{tabular}{llrrr}
        \toprule
        \textbf{County} & \textbf{Model} & \textbf{Average WIS} & \textbf{80\% Coverage} & \textbf{Avg. Relative Error} \\
        \midrule
        \multicolumn{5}{l}{\textbf{One-week Ahead Forecast}} \\
        \midrule
        \multirow{2}{*}{Orange}
        & EIHR-h & 25.0 & \textbf{0.583} & 0.204 \\
        & EIHR-h-ww & \textbf{12.0} & 0.417 & \textbf{-0.007} \\
        \midrule
        \multirow{2}{*}{San Diego}
        & EIHR-h & 25.3 & 0.500 & 0.186 \\
        & EIHR-h-ww & \textbf{6.05} & \textbf{0.833} & \textbf{-0.020} \\
        \midrule
        \multirow{2}{*}{San Francisco}
        & EIHR-h & 5.17 & \textbf{0.750} & 0.059 \\
        & EIHR-h-ww & \textbf{4.03} & \textbf{0.750} & \textbf{0.043} \\
        \midrule
        \multicolumn{5}{l}{\textbf{Two-week Ahead Forecast}} \\
        \midrule
        \multirow{2}{*}{Orange}
        & EIHR-h & 33.1 & 0.500 & 0.171 \\
        & EIHR-h-ww & \textbf{13.9} & \textbf{0.583} & \textbf{-0.023} \\
        \midrule
        \multirow{2}{*}{San Diego}
        & EIHR-h & 35.7 & 0.417 & 0.184 \\
        & EIHR-h-ww & \textbf{12.3} & \textbf{0.583} & \textbf{-0.028} \\
        \midrule
        \multirow{2}{*}{San Francisco}
        & EIHR-h & 5.25 & \textbf{0.833} & \textbf{0.026} \\
        & EIHR-h-ww & \textbf{4.35} & \textbf{0.833} & 0.050 \\
        \bottomrule
    \end{tabular}
    \caption{
            Models include EIHR-h-ww and EIHR-h. 
            Average weighted interval score (WIS), empirical 80\% coverage, and average relative error are reported for one-week and two-week ahead forecasts across Orange, San Diego, and San Francisco counties.  
            Lower WIS values indicate superior probabilistic accuracy; empirical coverage indicates the proportion of observed values that fall within the 80\% prediction interval; relative error summarizes directional bias in median forecasts.
    }
\end{table}
\begin{figure}[H]
    \includegraphics[width=\textwidth]{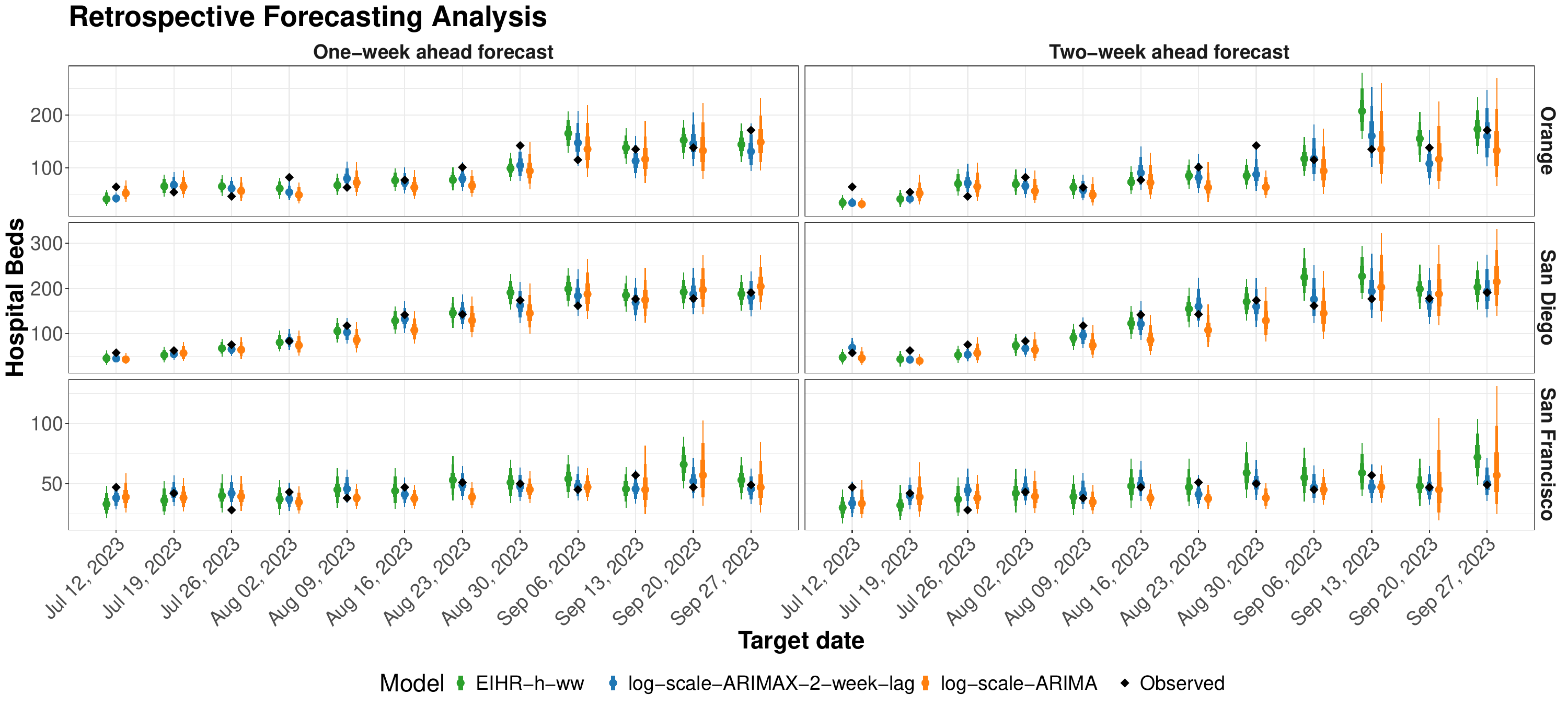}
    \caption{
        Forecasting performance of the three most consistent models across California counties.  
        Panels show one- and two-week ahead hospitalization forecasts for Orange, San Diego and San Francisco counties.  
        Models include EIHR-h-ww, log-scale-ARIMAX-2-week-lag, and log-scale-ARIMA.
        The lengths of the solid vertical segments indicate the 50th, 80th, and 95th prediction intervals, with the median represented by a solid circle.  
        Observed hospitalization prevalence data are shown as black diamonds.
    }
    \label{fig:rtf-main-hosp-prev-plot-new-period}
\end{figure}
\begin{figure}[H]
    \includegraphics[width=\textwidth]{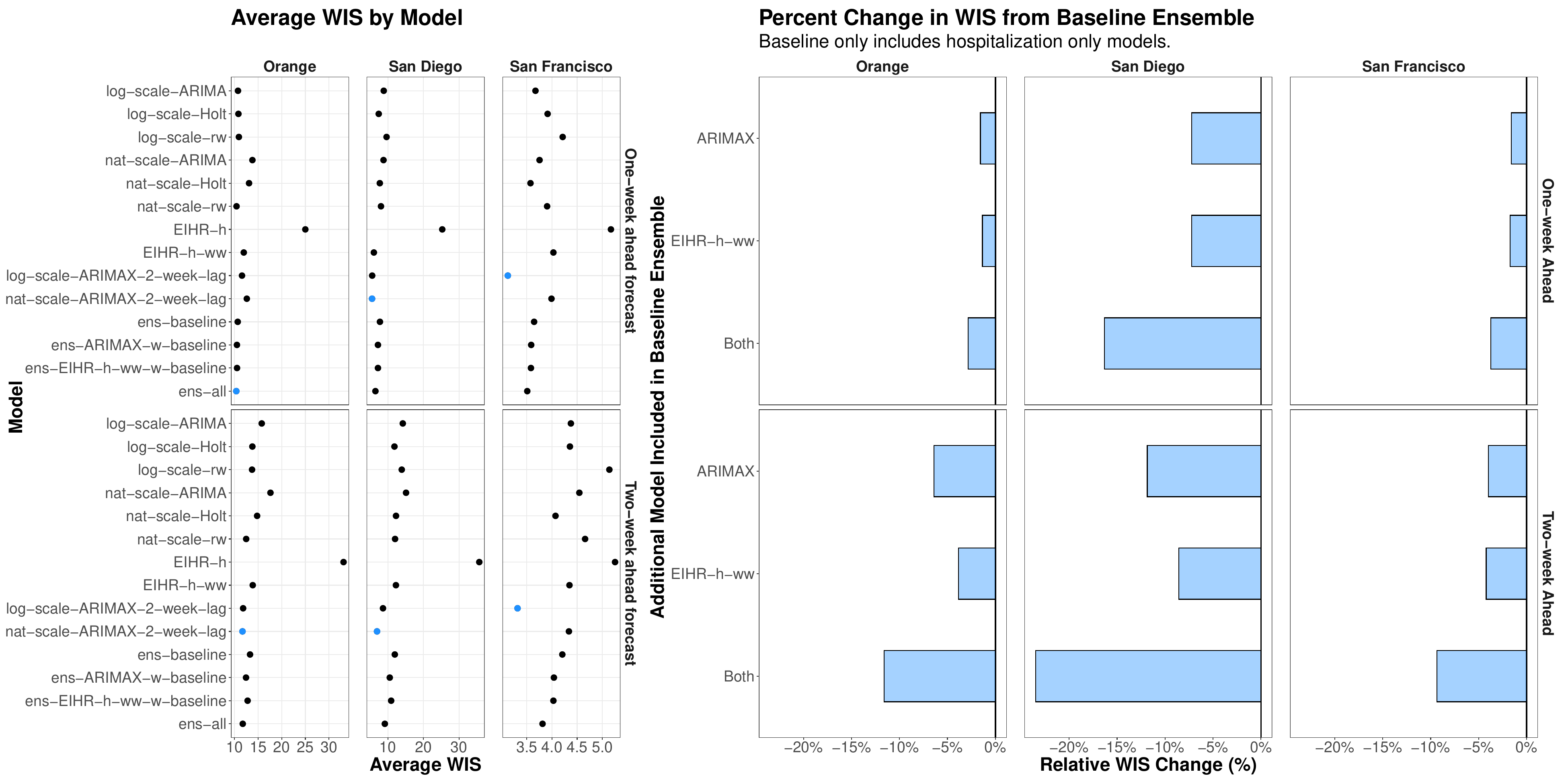}
    \caption{
        The left column shows the average WIS for all models and ensemble specifications across the three counties and two forecast horizons; best performing models have their point in blue.  
        The right column shows the percent change in WIS when compared to a baseline ensemble of hospitalization-only models (ARIMA, Holt, and RW) with the y-axis being which models are then included in the ensemble, and the x-axis being the percent improvement in WIS; negative values indicate improved performance compared to the baseline ensemble; percents are computed as $(\mathrm{WIS}_{\text{baseline~w/~model}} - \mathrm{WIS}_{\text{baseline}}) / \mathrm{WIS}_{\text{baseline}}$.
    }
    \label{fig:rtf-main-avg-wis-plot-new-period}
\end{figure}
\begin{figure}[H]
    \includegraphics[width=\textwidth]{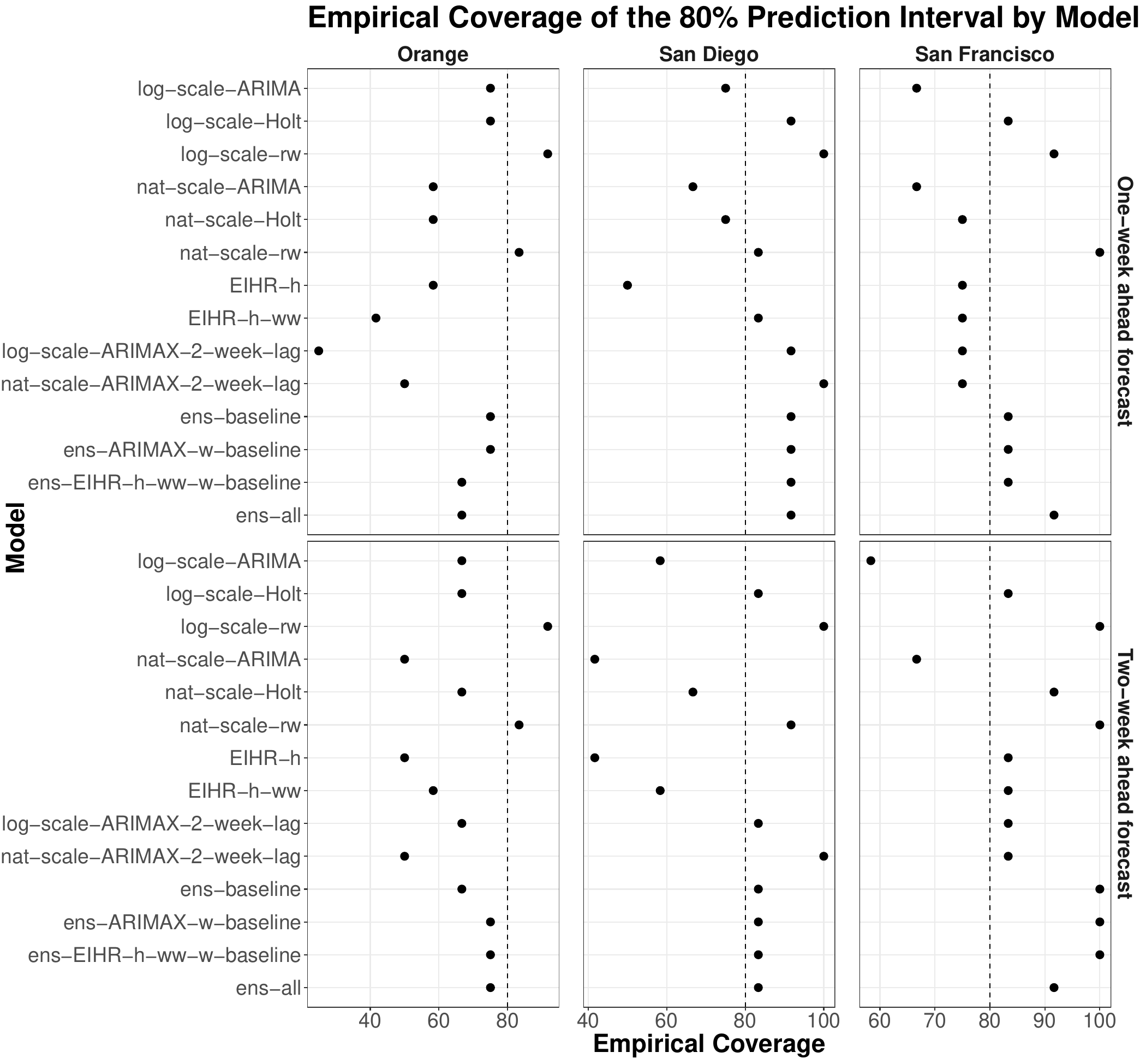}
    \caption{
        Average 80\% interval coverage for all models included in the retrospective ``real-time'' forecasting analysis using hospitalization prevalence data from Orange, San Diego, and San Francisco counties.  
        Coverage is defined as the proportion of observed values that fall within the 80\% prediction interval.  
        Values below 0.8 indicate under-coverage, while values above 0.8 indicate over-coverage.  
    }
    \label{fig:rtf-main-interval-coverage-plot-new-period}
\end{figure}
\begin{figure}[H]
    \includegraphics[width=\textwidth]{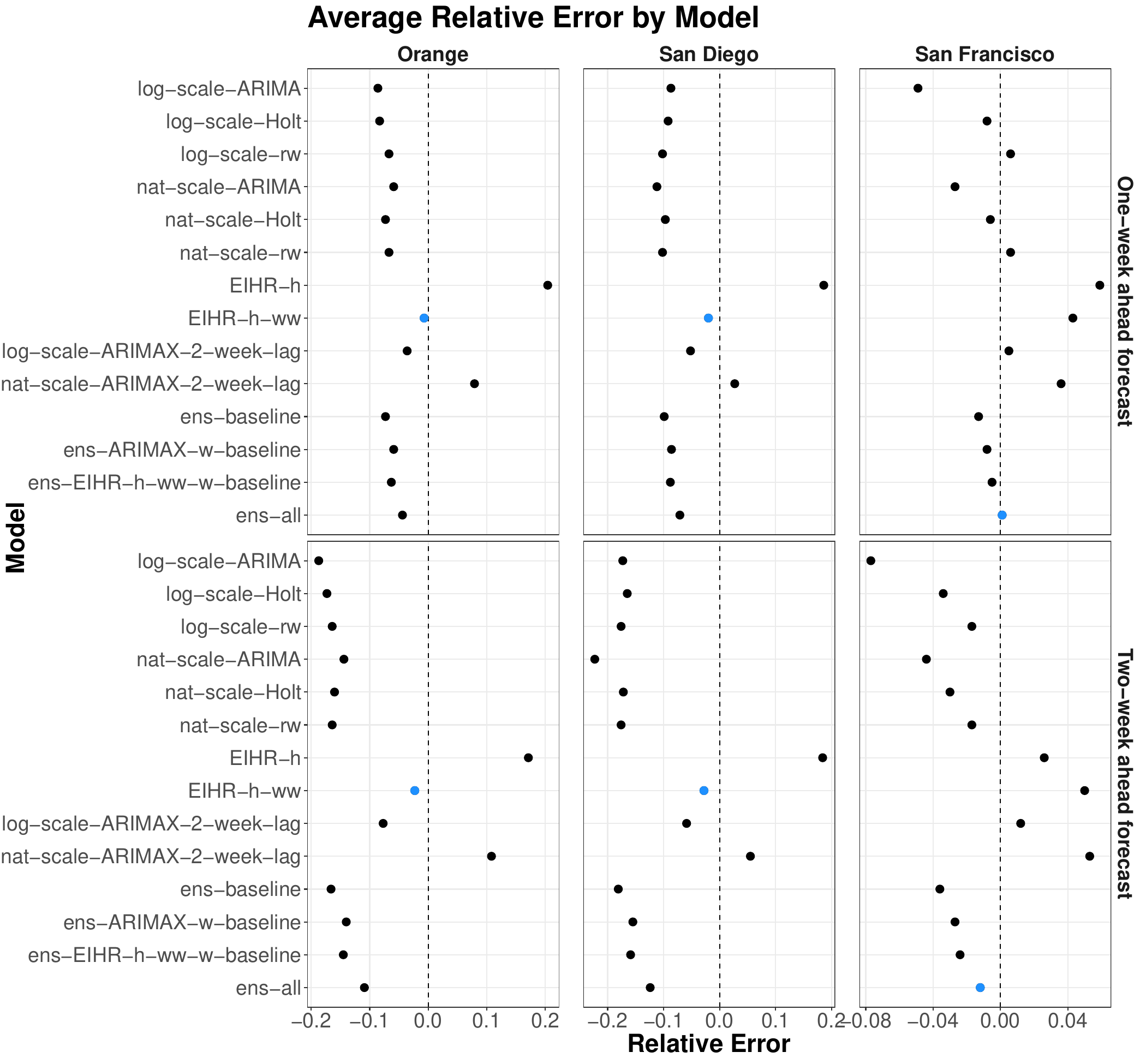}
    \caption{
        Average relative error for all models included in the retrospective ``real-time'' forecasting analysis using hospitalization prevalence data from Orange, San Diego, and San Francisco counties.  
        Relative error is defined as the difference between the median forecast and the observed value, divided by the observed value.  
        Negative values indicate a tendency to under-predict, while positive values indicate a tendency to over-predict.  
    }
    \label{fig:rtf-main-rel-error-plot-new-period}
\end{figure}

\subsection{Weighted and unweighted log wastewater RNA concentrations across all counties for each period}
\label{appx:weightunweightedlogww}
For our wastewater data, as mentioned in Section 2.3 in the main text, we used unweighted average concentrations across all wastewater treatment plants in each county of interest.   
Orange and San Diego counties only contained one wastewater treatment plant, so the average concentration is just the observed concentration at that location.  
San Francisco County had two wastewater treatment plants, and after comparing the weighting and non-weighting approaches, we observed no major differences in the resulting average concentration, so we proceeded with the unweighted average concentration for simplicity.  
\begin{figure}[H]
    \centering
    \includegraphics[width=\textwidth]{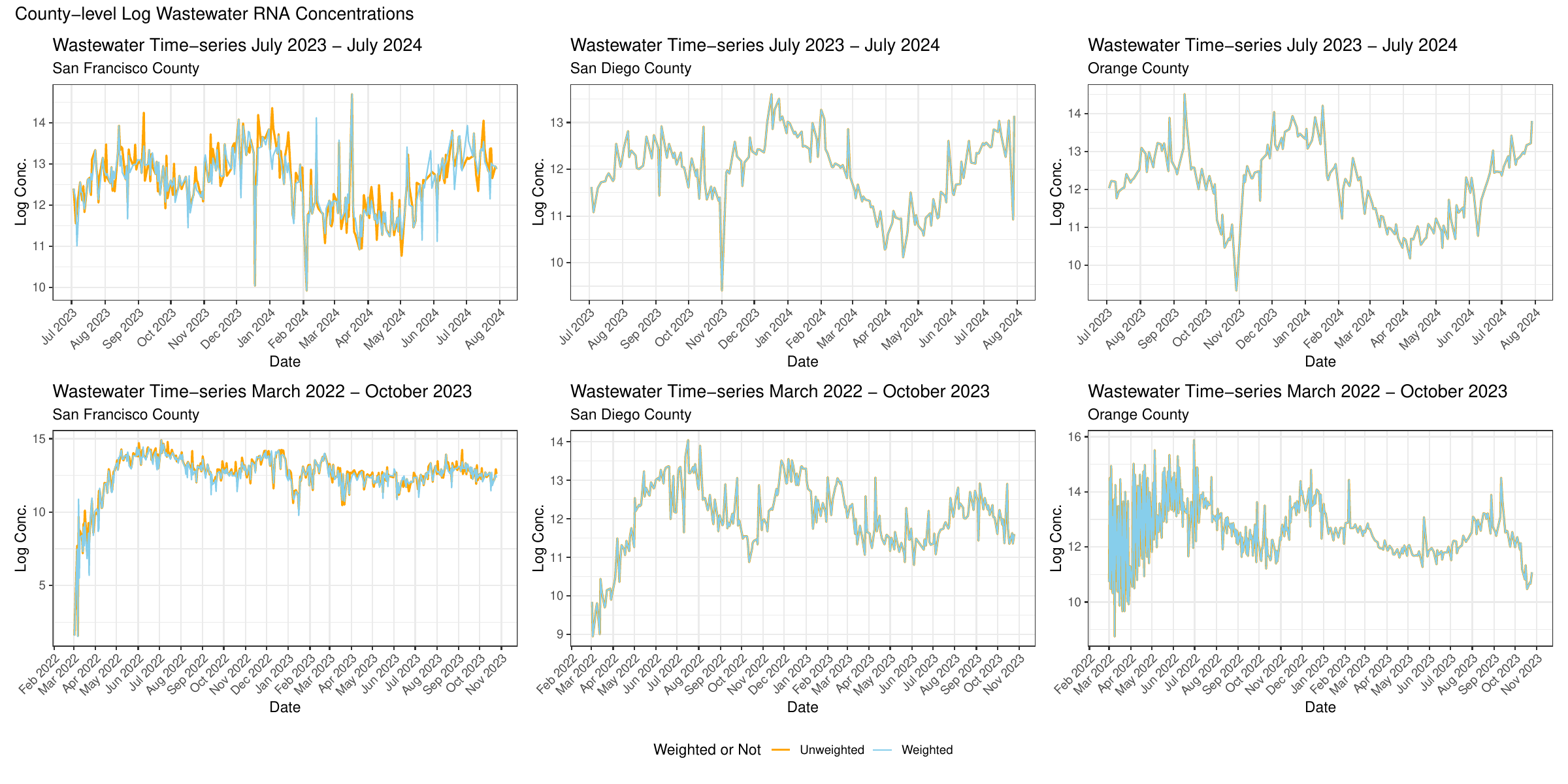}
    \caption{
        Log-transformed wastewater RNA concentrations across all counties for each period.  
        Panels show the log-transformed wastewater RNA concentrations for Orange, San Diego, and San Francisco counties during the tuning, training, and evaluation periods.  
        Both weighted and unweighted log-transformed concentrations are shown for each location and period, with weighted concentrations calculated using the population served by the wastewater treatment plant as weights.
    }
\end{figure}

\subsection{Exploring posterior distributions for noise parameters in the Tuning Period}
\label{subappx:tuningperiodexploration}
\begin{figure}[H]
    \includegraphics[width=\textwidth]{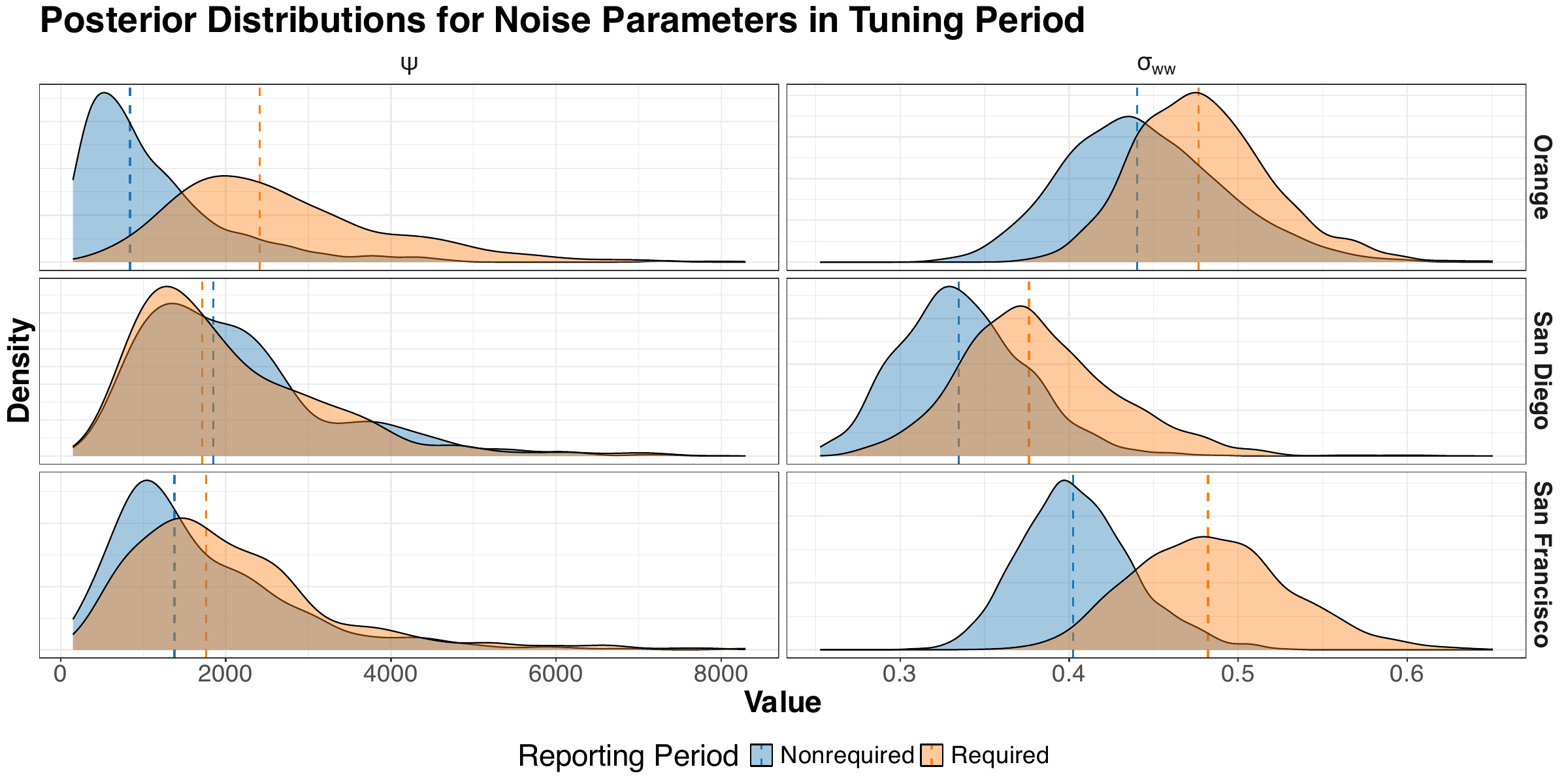}
    \caption{
        Posterior samples of the observation noise parameters $\psi$ and $\sigma_{ww}$ obtained from the Bayesian spline models fit to the tuning period for the hospitalization and wastewater time-series, respectively.  
        These samples are used to define the priors for the observation noise parameters in the full forecasting model.  
        The left panel shows the posterior samples for $\psi$ (hospitalization shape), while the right panel shows the posterior samples for $\sigma_{ww}$ (wastewater observation standard deviation).  
        The vertical dashed lines indicate the median values of the posterior samples, which are used to set the mean of the Normal priors on the log scale for these parameters in the fit period.
    }
\end{figure}

\subsection{Baseline model definitions and implementation}
\label{subappx:baselinemodels}
This supplementary section provides additional details on the baseline time-series models used in CDPH's CalCAT, specifically ARIMA, Holt, and nnetar models.\par
\textbf{ARIMA model.}  
The autoregressive integrated moving average (ARIMA) model represents a univariate time series as a combination of autoregressive and moving average components applied to a differenced version of the series.  
Conceptually, for an ARIMA($p,d,q$) model the differenced series $y_t' = (1 - B)^d y_t$ is modelled as  
$$
y_t' = c + \sum_{i=1}^{p} \phi_i \, y_{t-i}' + \sum_{j=1}^{q} \theta_j \, \epsilon_{t-j} + \epsilon_t,
$$
where the $\phi_i$ are autoregressive coefficients, the $\theta_j$ are moving-average coefficients, and $\epsilon_t$ denotes white noise error.  
Seasonal extensions may include additional seasonal lag polynomials.  
This formulation follows the presentation in Chapters 9.5 of Hyndman \& Athanasopoulos \citep{hyndman2018forecasting}.\par
\textbf{Holt’s exponential smoothing model.}   
In the Holt exponential smoothing framework, a time-series is modelled via a local level component $l_t$ and a local trend component $b_t$, updated recursively:  
$$
\begin{aligned}
l_t &= \alpha y_t + (1 - \alpha)(l_{t-1} + b_{t-1}), \\
b_t &= \beta (l_t - l_{t-1}) + (1 - \beta) b_{t-1},
\end{aligned}
$$
where $\alpha$ and $\beta$ are smoothing parameters in $(0,1)$. Forecasts at horizon $h$ are then  
$$
\hat y_{t+h} = l_t + h b_t,
$$
where $h$ is the forecast horizon.  
This approach is described in Chapter 8.2 of Hyndman \& Athanasopoulos \citep{hyndman2018forecasting}.\par
\textbf{Neural network autoregression (NNETAR) model.}  
The neural network autoregression (NNETAR) model extends autoregressive modelling with a nonlinear function $f(\cdot)$ of lagged observations.  
Here the mapping $f$ is estimated via a feed-forward neural network with only one hidden layer.
More details on the NNETAR model can be found in Chapter 12.4 of Hyndman \& Athanasopoulos \citep{hyndman2018forecasting}.\par  
\textbf{ARIMAX model definitions.}
The autoregressive integrated moving average with exogenous inputs (ARIMAX) model extends the ARIMA framework by incorporating external covariates to explain additional variability in the time-series.  
We can formulate an ARIMAX model as 
$$
y_t' = c + \sum_{i=1}^{p} \phi_i \, y_{t-i}' + \sum_{j=1}^{q} \theta_j \, \epsilon_{t-j} + \sum_{k=n}^{m}\beta_k X_{t-k} + \epsilon_t,
$$
where the $\phi_i$ are autoregressive coefficients, the $\theta_j$ are moving-average coefficients, and $\epsilon_t$ denotes white noise error.  
The terms $X_{t-k}$ represent lagged values of the exogenous covariate (wastewater data in this case) with associated coefficients $\beta_k$.  
So, for example, taking $m=3$ and $n=2$ gives us the lagged covariate terms $X_{t-2}$ and $X_{t-3}$, which allows the model to account for effects of the covariate with 2- and 3-week lags as such used in our analysis for the log-scale-3-and-2-week-lag and nat-scale-3-and-2-week-lag models.  
We can take $m=n=3$ to only include a 3-week lag, or $m=n=2$ to only include a 2-week lag, as done in the other ARIMAX models in our analysis.  
This formulation follows the presentation and examples by Hyndman \& Athanasopoulos \citep{hyndman2018forecasting}.\par
Notice that wastewater and hospitalization data are not observed on the same days. 
Our EIHR-h-ww and EIHR-h-inc-ww models are formulated in continuous time, handling this time-series misalignment naturally. However, this misalignment makes the data unsuitable for the ARIMAX approach.
Therefore, when using the ARIMAX model, we imputed missing wastewater data points using B-Splines fitted to the observed wastewater data up to the forecast date. \par
\textbf{Implementation.}    
All baseline models were implemented in \texttt{R} using the \texttt{forecast} package (compatible with the methodology in Hyndman \& Athanasopoulos) \citep{forecastRpackage,hyndman2008automatic}.  
For each model we fit to the 90 most recent days of hospitalization data before each forecast date, and then generated forecasts at 7-, 14- and 28-day horizons.  
Both natural-scale and log-transformed versions of the series were modelled.  
Prediction intervals at the 50\%, 80\% and 95\% levels were computed, and performance was subsequently evaluated using weighted interval score (WIS).

\subsection{Forecasting hospitalization prevalence in three California counties}
\label{subappx:fullforecastresults-hosp-prev}
\begin{table}[H]
    \footnotesize
    \centering
    \begin{tabular}{llrrr}
        \toprule
        \textbf{County} & \textbf{Model} & \textbf{Avg.} & \textbf{80\%} & \textbf{Avg.} \\
        && \textbf{WIS} & \textbf{Coverage} & \textbf{Relative Error}\\
        \midrule
        \multicolumn{5}{l}{\textbf{One-week Ahead Forecast}} \\
        \midrule
        \multirow{5}{*}{Orange}
        & EIHR-h-ww & \textbf{5.437} & \textbf{0.750} & \textbf{-0.136} \\
        & ens-ARIMAX-w-baseline & 6.283 & 1.000 & -0.216 \\
        & ens-EIHR-h-ww-w-baseline & 6.205 & 0.917 & -0.221 \\
        & ens-all & 5.873 & 1.000 & -0.195 \\
        & log-scale-ARIMAX-3-week-lag & 5.731 & \textbf{0.750} & -0.181 \\
        \midrule
        \multirow{5}{*}{San Diego}
        & EIHR-h-ww & \textbf{5.658} & 0.667 & -0.032 \\
        & ens-ARIMAX-w-baseline & 8.327 & \textbf{0.917} & -0.127 \\
        & ens-EIHR-h-ww-w-baseline & 8.120 & \textbf{0.917} & -0.172 \\
        & ens-all & 7.723 & \textbf{0.917} & -0.070 \\
        & log-scale-ARIMAX-3-week-lag & 8.269 & 0.667 & \textbf{0.007} \\
        \midrule
        \multirow{5}{*}{San Francisco}
        & EIHR-h-ww & 3.329 & 0.667 & 0.160 \\
        & ens-ARIMAX-w-baseline & 3.233 & 1.000 & 0.045 \\
        & ens-EIHR-h-ww-w-baseline & 3.186 & \textbf{0.917} & \textbf{0.027} \\
        & ens-all & \textbf{3.158} & \textbf{0.917} & 0.084 \\
        & log-scale-ARIMAX-3-week-lag & 3.969 & 0.500 & 0.174 \\
        \midrule
        \multicolumn{5}{l}{\textbf{Two-week Ahead Forecast}} \\
        \midrule
        \multirow{5}{*}{Orange}
        & EIHR-h-ww & \textbf{8.323} & 0.667 & \textbf{-0.147} \\
        & ens-ARIMAX-w-baseline & 9.852 & 0.917 & -0.302 \\
        & ens-EIHR-h-ww-w-baseline & 9.713 & \textbf{0.750} & -0.315 \\
        & ens-all & 8.827 & 0.917 & -0.257 \\
        & log-scale-ARIMAX-3-week-lag & 8.563 & 0.583 & -0.170 \\
        \midrule
        \multirow{5}{*}{San Diego}
        & EIHR-h-ww & \textbf{9.673} & 0.667 & \textbf{0.065} \\
        & ens-ARIMAX-w-baseline & 13.187 & \textbf{0.833} & -0.464 \\
        & ens-EIHR-h-ww-w-baseline & 13.155 & \textbf{0.833} & -0.505 \\
        & ens-all & 11.997 & \textbf{0.833} & -0.314 \\
        & log-scale-ARIMAX-3-week-lag & 12.225 & \textbf{0.833} & -0.141 \\
        \midrule
        \multirow{5}{*}{San Francisco}
        & EIHR-h-ww & 3.753 & 0.583 & 0.192 \\
        & ens-ARIMAX-w-baseline & 3.478 & 1.000 & \textbf{-0.001} \\
        & ens-EIHR-h-ww-w-baseline & 3.393 & 1.000 & -0.028 \\
        & ens-all & \textbf{3.239} & 1.000 & 0.064 \\
        & log-scale-ARIMAX-3-week-lag & 4.230 & \textbf{0.750} & 0.255 \\
        \bottomrule
    \end{tabular}
    \caption{
            Selected prevalence forecasts' performance across three California counties and two forecast horizons.  
            Forecasts include the EIHR-h-ww model, ens-ARIMAX-w-baseline (an ensemble of ARIMAX three week lag models and baseline hospitalization only models), ens-EIHR-h-ww-w-baseline (ensemble of EIHR-h-ww model and the baseline hospitalization only models), ens-all (ensemble of EIHR-h-ww and ARIMAX three week lag models with baseline hospitalization only models), and log-scale-ARIMAX-3-week-lag (an ARIMAX model with a three week lag on the log scale).  
            Baseline hospitalization only models include ARIMA, Holt, and persistence RW.  
            Average weighted interval score (WIS), empirical 80\% prediction interval coverage, and average relative error are reported for one-week and two-week ahead forecasts. 
    }
    \label{tab:forecastperformance-wis-re}
\end{table}
\begin{table}[H]
    \centering
    \label{tab:forecastperformance-old-period-ours-only}
    \begin{tabular}{llrr}
        \toprule
        \textbf{County} & \textbf{Model} & \textbf{Average WIS} & \textbf{Avg. Relative Error} \\
        \midrule
        \multicolumn{4}{l}{\textbf{One-week Ahead Forecast}} \\
        \midrule
        \multirow{2}{*}{Orange}
        & EIHR-h & 6.640 & -0.189 \\
        & \textbf{EIHR-h-ww} & \textbf{5.440} & -0.136 \\
        \midrule
        \multirow{2}{*}{San Diego}
        & EIHR-h & 11.500 & -0.107 \\
        & \textbf{EIHR-h-ww} & \textbf{5.660} & -0.032 \\
        \midrule
        \multirow{2}{*}{San Francisco}
        & EIHR-h & 3.480 & 0.014 \\
        & \textbf{EIHR-h-ww} & \textbf{3.330} & 0.160 \\
        \midrule
        \multicolumn{4}{l}{\textbf{Two-week Ahead Forecast}} \\
        \midrule
        \multirow{2}{*}{Orange}
        & EIHR-h & 9.710 & -0.220 \\
        & \textbf{EIHR-h-ww} & \textbf{8.320} & -0.147 \\
        \midrule
        \multirow{2}{*}{San Diego}
        & EIHR-h & 24.100 & 0.024 \\
        & \textbf{EIHR-h-ww} & \textbf{9.670} & 0.065 \\
        \midrule
        \multirow{2}{*}{San Francisco}
        & EIHR-h & 3.800 & 0.002 \\
        & \textbf{EIHR-h-ww} & \textbf{3.750} & 0.192 \\
        \bottomrule
    \end{tabular}
    \caption{
            Models include EIHR-h-ww and EIHR-h.    
            Average weighted interval score (WIS) and average relative error are reported for one-week (Panel A) and two-week (Panel B) ahead forecasts across Orange, San Diego, and San Francisco counties.  
            Lower WIS values indicate superior probabilistic accuracy; relative error summarizes directional bias in median forecasts.
    }
    \label{tab:forecastperformance-ours-only}
\end{table}
\begin{figure}[H]
    \includegraphics[width=\textwidth]{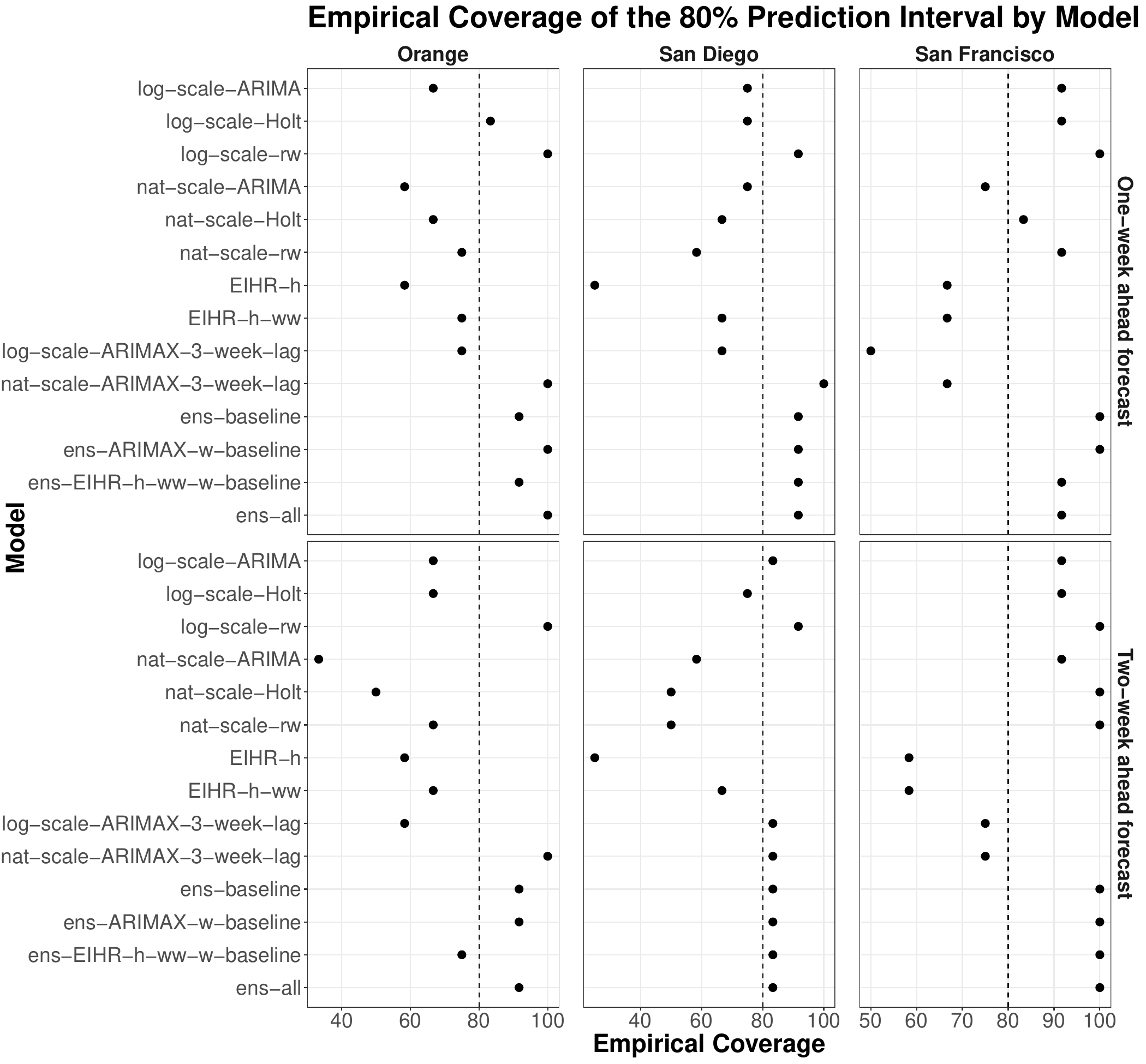}
    \caption{
        Interval coverage for all models included in the retrospective ``real-time'' forecasting analysis using hospitalization prevalence data from Orange, San Diego, and San Francisco counties.  
        Coverage is defined as the proportion of observed values that fall within the 80\% prediction interval of the forecast.  
        Vertical dashed lines indicate the nominal 80\% coverage level.
    }
    \label{fig:rtf-sup-interval-coverage-plot}
\end{figure}
\begin{figure}[H]
    \includegraphics[width=\textwidth]{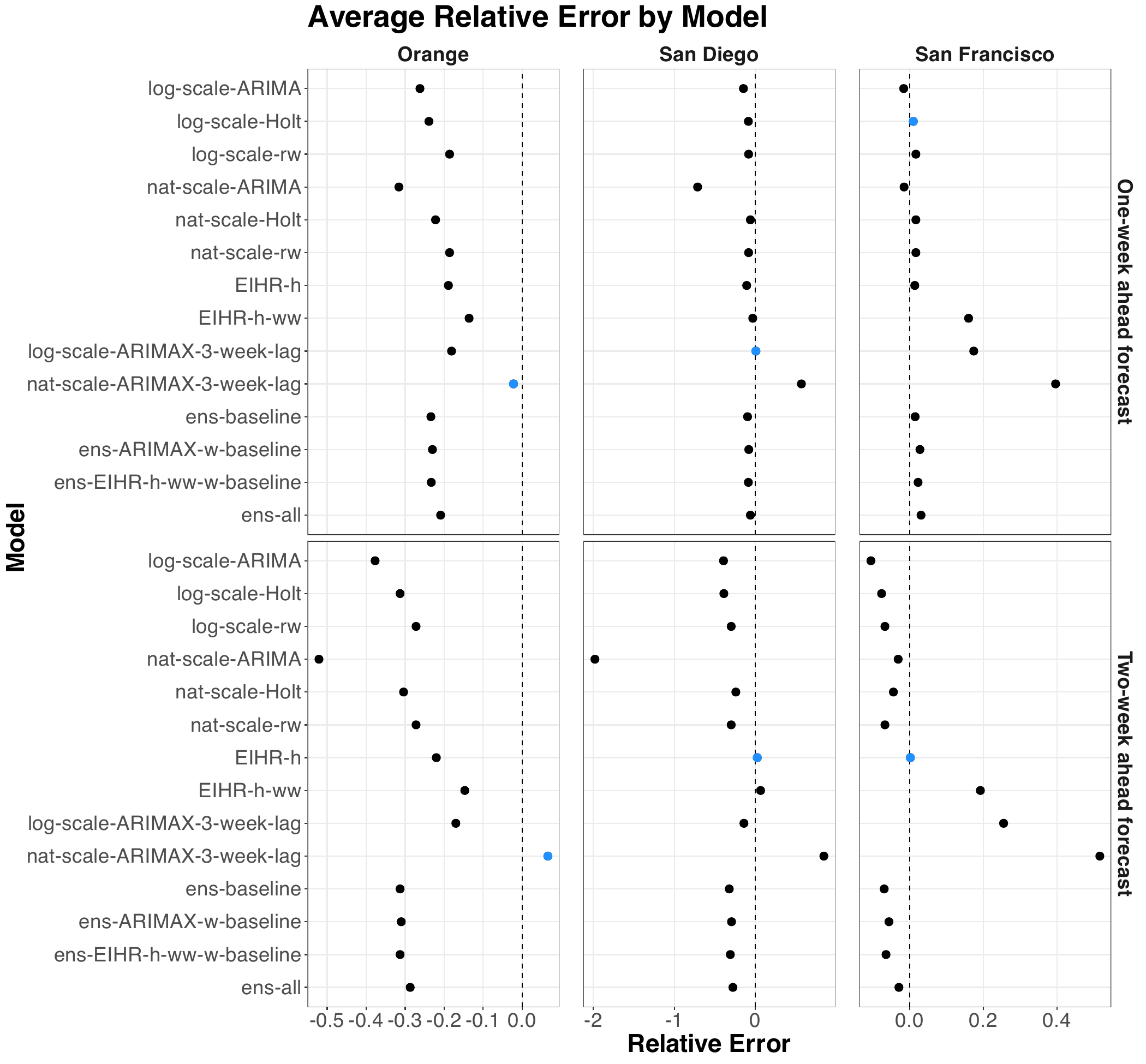}
    \caption{
        Average relative error for all models included in the retrospective ``real-time'' forecasting analysis using hospitalization prevalence data from Orange, San Diego, and San Francisco counties.  
        Relative error is defined as the difference between the median forecast and the observed value, divided by the observed value.  
        Negative values indicate a tendency to under-predict, while positive values indicate a tendency to over-predict.  
        The best performing model, whichever achieves closest to zero average relative error, for each county and forecast horizon is highlighted in blue.
    }
    \label{fig:rtf-sup-rel-error-plot}
\end{figure}
\begin{figure}[H]
    \includegraphics[width=\textwidth]{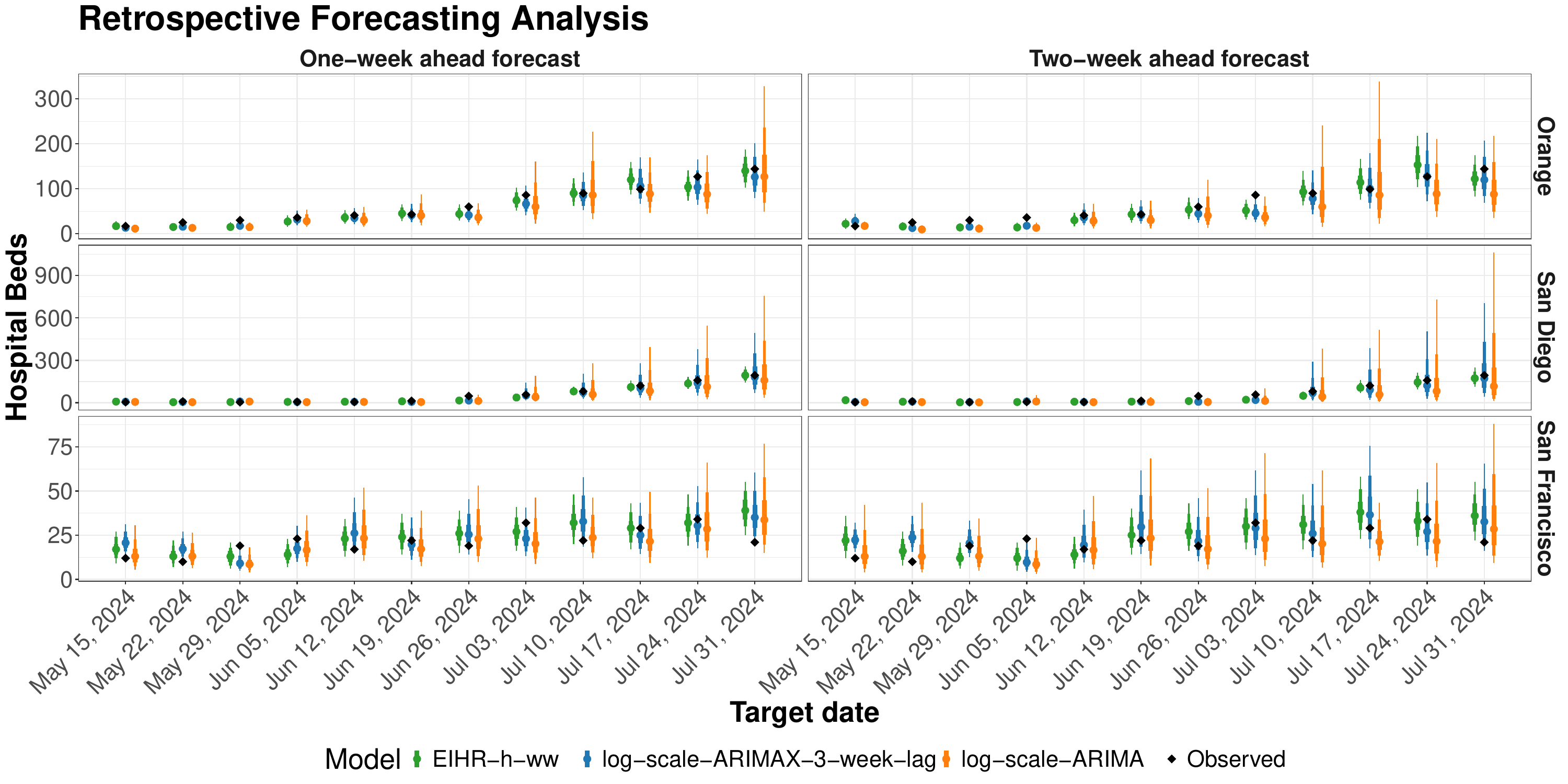}
    \caption{
        Forecasting performance of the three most consistent models across California counties.  
        Panels show one- and two-week ahead hospitalization forecasts for Orange, San Diego and San Francisco counties.  
        Models include EIHR-h-ww, log-scale-ARIMAX-3-week-lag, and log-scale-ARIMA. 
        The lengths of the solid vertical segments indicate the 50th, 80th, and 95th prediction intervals, with the median represented by a solid circle.  
        Observed hospitalization prevalence data are shown as black diamonds.
    }
    \label{fig:rtf-main-hosp-prev-plot}
\end{figure}

\subsection{Forecasting hospitalization incidence in three California counties}
\label{subappx:fullforecastresults-hosp-inc}.
\begin{table}[H]
    \footnotesize
    \centering
    \begin{tabular}{llrrr}
        \toprule
        \textbf{County} & \textbf{Model} & \textbf{Avg.} & \textbf{80\%} & \textbf{Avg.} \\
        && \textbf{WIS} & \textbf{Coverage} & \textbf{Relative Error} \\
        \midrule
        \multicolumn{5}{l}{\textbf{One-week Ahead Forecast}} \\
        \midrule
        \multirow{5}{*}{Orange}
        & EIHR-h-inc-ww & 2.760 & \textbf{0.818} & -0.285 \\
        & ens-all & 3.164 & 1.000 & -0.302 \\
        & log-scale-ARIMAX-2-week-lag & 2.802 & \textbf{0.818} & -0.312 \\
        & log-scale-Holt & 3.471 & 0.909 & -0.403 \\
        & wwinference & \textbf{2.385} & \textbf{0.818} & \textbf{-0.232} \\
        \midrule
        \multirow{5}{*}{San Diego}
        & EIHR-h-inc-ww & 3.636 & 0.636 & \textbf{0.052} \\
        & ens-all & 3.098 & 0.909 & -0.158 \\
        & log-scale-ARIMAX-2-week-lag & 3.504 & 0.364 & -0.195 \\
        & log-scale-Holt & \textbf{2.890} & \textbf{0.727} & -0.294 \\
        & wwinference & 3.203 & 0.545 & 0.201 \\
        \midrule
        \multirow{5}{*}{San Francisco}
        & EIHR-h-inc-ww & 1.045 & \textbf{0.818} & 0.353 \\
        & ens-all & 1.370 & \textbf{0.818} & 0.338 \\
        & log-scale-ARIMAX-2-week-lag & 1.173 & 0.636 & 0.253 \\
        & log-scale-Holt & \textbf{1.033} & 0.727 & \textbf{-0.146} \\
        & wwinference & 3.514 & 0.455 & 1.773 \\
        \midrule
        \multicolumn{5}{l}{\textbf{Two-week Ahead Forecast}} \\
        \midrule
        \multirow{5}{*}{Orange}
        & EIHR-h-inc-ww & 3.732 & 0.545 & -0.321 \\
        & ens-all & 4.162 & 1.000 & -0.393 \\
        & log-scale-ARIMAX-2-week-lag & \textbf{3.149} & 0.727 & -0.296 \\
        & log-scale-Holt & 4.557 & 0.727 & -0.522 \\
        & wwinference & 3.172 & \textbf{0.818} & \textbf{-0.270} \\
        \midrule
        \multirow{5}{*}{San Diego}
        & EIHR-h-inc-ww & 4.274 & \textbf{0.727} & \textbf{-0.054} \\
        & ens-all & 4.709 & 0.909 & -0.217 \\
        & log-scale-ARIMAX-2-week-lag & 4.591 & 0.364 & -0.138 \\
        & log-scale-Holt & \textbf{3.978} & 0.545 & -0.308 \\
        & wwinference & 4.214 & 0.545 & 0.249 \\
        \midrule
        \multirow{5}{*}{San Francisco}
        & EIHR-h-inc-ww & \textbf{1.079} & \textbf{0.818} & 0.356 \\
        & ens-all & 1.712 & 1.000 & \textbf{0.164} \\
        & log-scale-ARIMAX-2-week-lag & 1.123 & 0.636 & 0.254 \\
        & log-scale-Holt & 1.165 & 0.727 & -0.202 \\
        & wwinference & 2.499 & \textbf{0.818} & 1.232 \\
        \bottomrule
    \end{tabular}
    \caption{
    Selected incidence forecasts' performance across three California counties and two forecast horizons.
    Forecasts include the EIHR-h-inc-ww model, ens-all, log-scale-ARIMAX-2-week-lag, log-scale-Holt, and wwinference.
    Average weighted interval score (WIS), empirical 80\% prediction interval coverage, and average relative error are reported for one-week and two-week ahead forecasts.
    }
    \label{tab:forecastperformance-comparison-inc}
\end{table}

\begin{table}[H]
    \footnotesize
    \centering
    \begin{tabular}{llrrr}
        \toprule
        \textbf{County} & \textbf{Model} & \textbf{Avg. WIS} & \textbf{80\% Coverage} & \textbf{Avg. Relative Error} \\
        \midrule
        \multicolumn{5}{l}{\textbf{One-week Ahead Forecast}} \\
        \midrule
        \multirow{2}{*}{Orange}
        & EIHR-h-inc & 3.52 & 0.545 & -0.381 \\
        & EIHR-h-inc-ww & \textbf{2.76} & \textbf{0.818} & \textbf{-0.285} \\
        \midrule
        \multirow{2}{*}{San Diego}
        & EIHR-h-inc & 3.68 & 0.545 & -0.442 \\
        & EIHR-h-inc-ww & \textbf{3.64} & \textbf{0.636} & \textbf{0.052} \\
        \midrule
        \multirow{2}{*}{San Francisco}
        & EIHR-h-inc & 1.08 & 0.636 & \textbf{-0.287} \\
        & EIHR-h-inc-ww & \textbf{1.04} & \textbf{0.818} & 0.353 \\
        \midrule
        \multicolumn{5}{l}{\textbf{Two-week Ahead Forecast}} \\
        \midrule
        \multirow{2}{*}{Orange}
        & EIHR-h-inc & 4.53 & \textbf{0.545} & -0.455 \\
        & EIHR-h-inc-ww & \textbf{3.73} & \textbf{0.545} & \textbf{-0.321} \\
        \midrule
        \multirow{2}{*}{San Diego}
        & EIHR-h-inc & 5.29 & 0.545 & -0.412 \\
        & EIHR-h-inc-ww & \textbf{4.27} & \textbf{0.727} & \textbf{-0.054} \\
        \midrule
        \multirow{2}{*}{San Francisco}
        & EIHR-h-inc & 1.12 & 0.727 & -0.370 \\
        & EIHR-h-inc-ww & \textbf{1.08} & \textbf{0.818} & \textbf{0.356} \\
        \bottomrule
    \end{tabular}
    \caption{
    Comparison of EIHR-h-inc forecasts with and without wastewater data across three California counties and two forecast horizons.
    Average weighted interval score (WIS), empirical 80\% prediction interval coverage, and average relative error are reported for one-week and two-week ahead forecasts.
    }
    \label{tab:eihr-wastewater-comparison-inc}
\end{table}
\begin{figure}[H]
    \includegraphics[width=\textwidth]{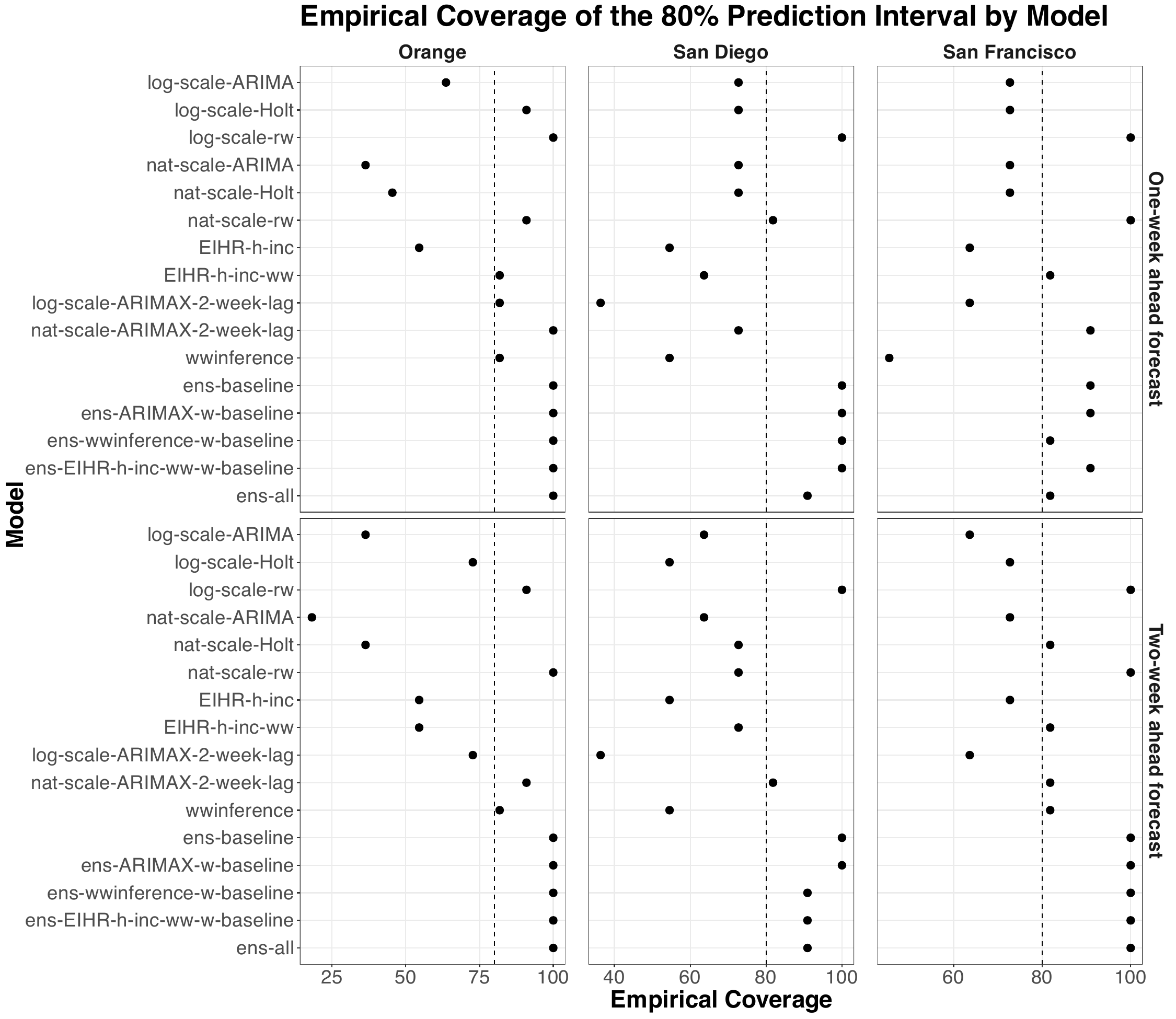}
    \caption{
        Average 80\% interval coverage for all models included in the retrospective ``real-time'' forecasting analysis using hospitalization incidence data from Orange, San Diego, and San Francisco counties.  
        Coverage is defined as the proportion of observed values that fall within the 80\% prediction interval.  
        Values below 0.8 indicate under-coverage, while values above 0.8 indicate over-coverage.  
    }
    \label{fig:rtf-inc-main-interval-coverage-plot-new-period}
\end{figure}
\begin{figure}[H]
    \includegraphics[width=\textwidth]{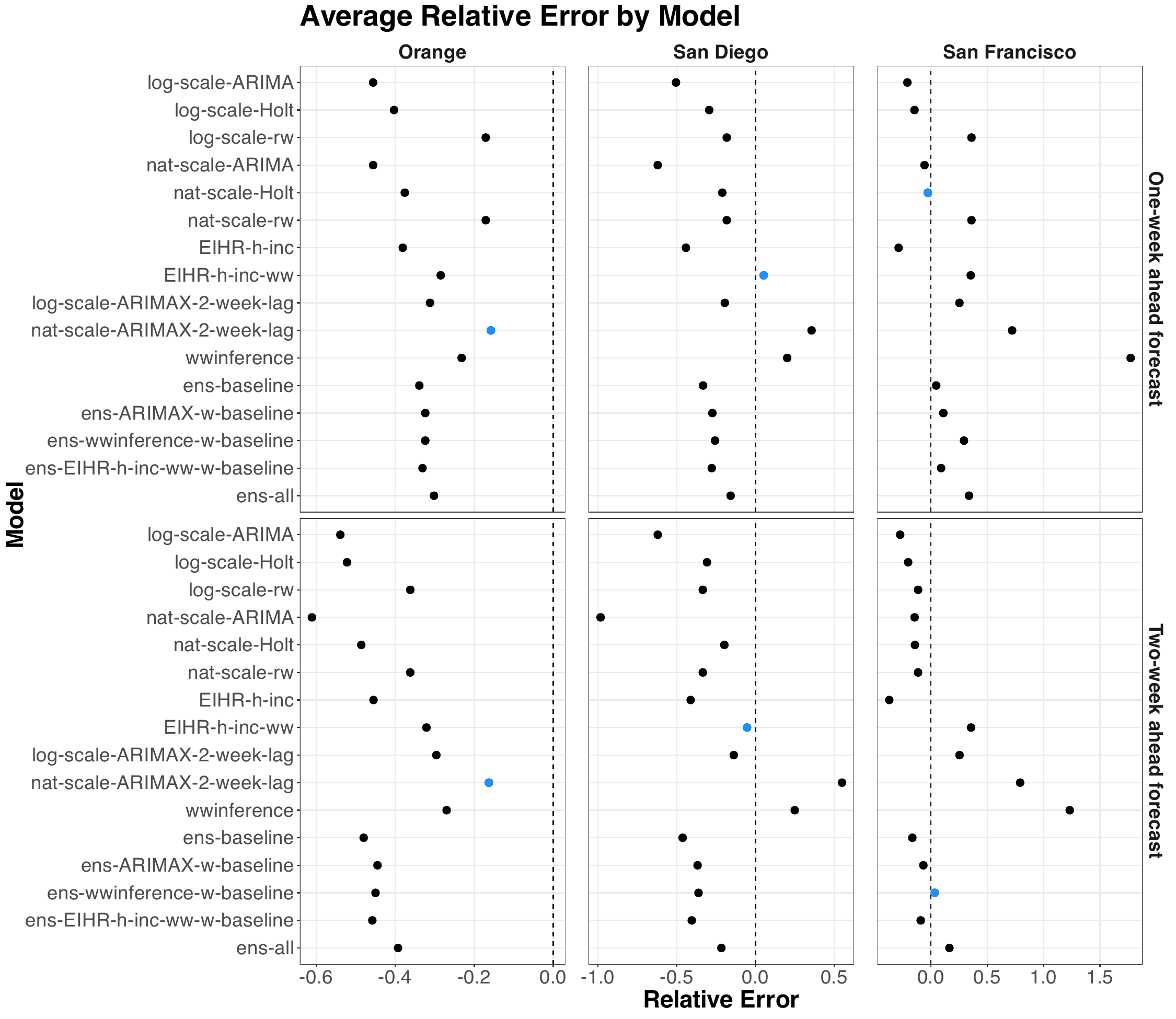}
    \caption{
        Average relative error for all models included in the ``real-time'' forecasting analysis using hospitalization incidence data from Orange, San Diego, and San Francisco counties.  
        Relative error is defined as the difference between the median forecast and the observed value, divided by the observed value.  
        Negative values indicate a tendency to under-predict, while positive values indicate a tendency to over-predict.  
    }
    \label{fig:rtf-inc-main-rel-error-plot-new-period}
\end{figure}

\begin{figure}[H]
    \includegraphics[width=\textwidth]{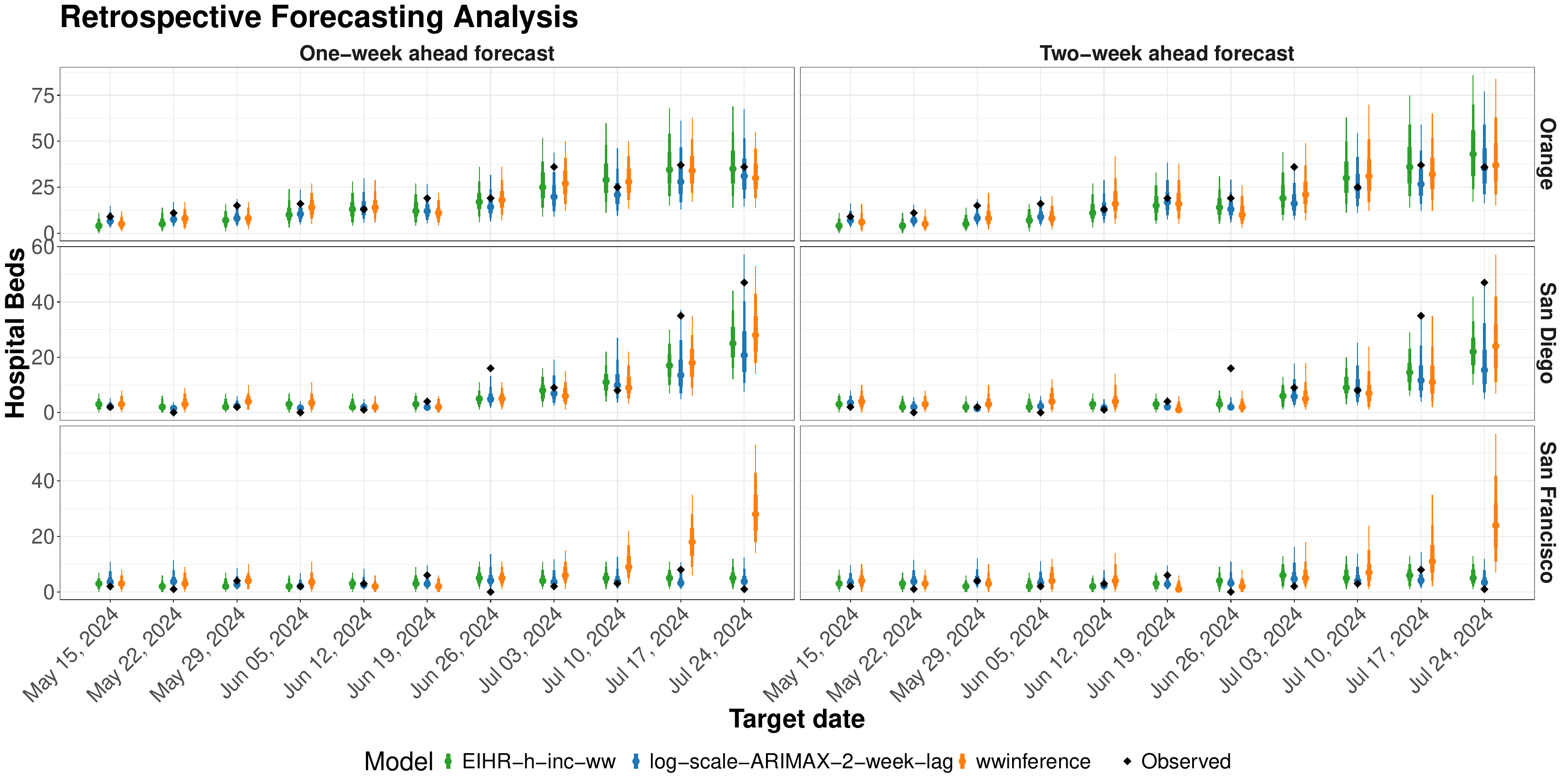}
    \caption{
        Forecasting performance of the three most consistent models across California counties.  
        Panels show one- and two-week ahead hospitalization forecasts for Orange, San Diego and San Francisco counties.  
        Models include EIHR-h-inc-ww, log-scale-ARIMAX-2-week-lag, and log-scale-ARIMA. 
        The lengths of the solid vertical segments indicate the 50th, 80th, and 95th prediction intervals, with the median represented by a solid circle.  
        Observed hospitalization incidence data are shown as black diamonds.
    }
    \label{fig:rtf-main-hosp-inc-plot}
\end{figure}

\end{document}